%% file: main.tex
\documentclass[11pt]{article}
\usepackage[T1]{fontenc}
\usepackage{lmodern}
\usepackage[margin=1in]{geometry}
\usepackage{xcolor}
\usepackage{amsmath,amssymb,amsthm}
\usepackage{microtype}
\usepackage{enumitem}
\usepackage[colorlinks=true,linkcolor=blue!45!black,citecolor=blue!45!black,
  urlcolor=blue!45!black]{hyperref}
\usepackage[nameinlink]{cleveref}
\usepackage{booktabs,tabularx,array}
\usepackage{graphicx}
\usepackage{needspace}
\usepackage{tikz}
\usetikzlibrary{arrows.meta,calc}
\usepackage[authoryear,round]{natbib}
\defcitealias{VZ26}{VZ26}
\setlist{itemsep=3pt,topsep=5pt}
\hypersetup{pdftitle={Cryptography for Secure Cooperation among AI Agents},
  pdfauthor={Elette Boyle, Adam Tauman Kalai, Yael Tauman Kalai}}
\usepackage[T1]{fontenc}
\usepackage{lmodern}
\usepackage{xcolor}

\newcommand{\hk}{\mathsf{hk}}

\newtheorem{theorem}{Theorem}[section]

\newtheorem{lemma}{Lemma}[section]

\theoremstyle{definition}
\newtheorem{definition}{Definition}[section]
\newtheorem{assumption}{Assumption}[section]
\theoremstyle{remark}
\newtheorem{remark}{Remark}[section]

\newcommand{\InputSelector}{\mathcal{I}}

\newcommand{\Enc}{\mathsf{Enc}}
\newcommand{\Dec}{\mathsf{Dec}}
\newcommand{\Eval}{\mathsf{Eval}}

\newcommand{\View}{\mathsf{View}}

\newcommand{\inp}{\mathsf{inp}}

\newcommand{\secp}{\kappa}

\newcommand{\pk}{\mathsf{pk}}
\newcommand{\sk}{\mathsf{sk}}
\newcommand{\ct}{\mathsf{ct}}

\newcommand{\btheta}{\boldsymbol{\theta}}

\newcommand{\PPT}{\mathrm{PPT}}
\newcommand{\calA}{\mathcal{A}}

\newcommand{\poly}{\mathrm{poly}}
\newcommand{\negl}{\mathrm{negl}}

\newcommand{\connector}{\Phi}
\newcommand{\actor}{\Psi}

\newcommand{\Sim}{\mathsf{Sim}}

\newcommand{\FHE}{\mathsf{FHE}}
\newcommand{\Gen}{\mathsf{Gen}}
\newcommand{\Rerand}{\mathsf{Rerand}}

\newcommand{\Hash}{\mathsf{Hash}}
\newcommand{\val}{\mathsf{v}}
\newcommand{\MPC}{\text{MPC}}
\newcommand{\NP}{\mathsf{NP}}
\newcommand{\crs}{\mathsf{CRS}}

\newcommand{\SNARG}{\mathsf{SNARG}}
\newcommand{\ZKSNARG}{{\mathsf{ZK}}\mbox{-}\mathsf{SNARG}}
\newcommand{\LWE}{\mathsf{LWE}}

\title{Cryptography for Secure Cooperation among AI Agents}
\author{Elette Boyle\\NTT Research
  \and Adam Tauman Kalai\\RESI
  \and Yael Tauman Kalai\\MIT, RESI}
\date{December 21, 2026}
\begin{document}
\maketitle

\begin{abstract}
Cooperation between agents in AI systems can improve safety and efficiency, but communication between agents raises collusion and privacy concerns. Agents may hide information in ordinary-looking messages, and such \textit{steganography} can be provably undetectable by monitoring \citep{VZ26}. Messages sent between agents expose sensitive user information or enable providers to acquire knowledge and capabilities from one another's models through distillation. 

We show how to convert any protocol between agents who can observe and act on a shared environment into one that prevents tampering and inspection, in turn eliminating certain forms of steganography. Our protocol routes all agent messages through a ``connector,'' a simple non-AI program that can be checked for correctness. Our protocol combines two mechanisms:
  \begin{itemize}
      \item \textit{Preventing tampering.} Each provider registers its model and prescribed randomness in advance. It then accompanies each reply with a ``ZK-SNARG,'' a cryptographic certificate that lets the connector verify that the reply follows the registered computation. Recent work has shown that such certificates are increasingly efficient in practice even for large LLMs \citep{rinberg2026flashprove}.
      \item \textit{Preventing inspection of messages and prompts.} Fully homomorphic encryption (FHE) \citep{Gentry09} lets providers run their registered models directly on encrypted prompts and intermediate messages. Providers can participate in the computation without being able to read this traffic, protecting user privacy and preventing distillation from the intermediate messages.
  \end{itemize}
The combined effect is as if every provider ran its model exactly as registered and then deleted everything it learned from the interaction, with no need to trust the providers. What remains are \textit{intrinsic risks}, those in the final output (or actions) of the models as registered, e.g., a model trained to post the user's private prompt on the Web can still do so. Nonetheless, our protocol is a first step toward safe-by-design multi-agent AI, showing how cryptographic definitions \citep[e.g.,][]{LMS05,ASV08} and tools can be used to define and prevent collusion.

\end{abstract}
\newpage
\tableofcontents
\newpage
\input{intro}

\input{related_work}

\input{overview}

\input{prelim}
\input{definitions}

\input{defitions-with-actions}

\input{FHE-construction}
\input{protocol-with-actions-new}

\Needspace{12\baselineskip}
\begingroup
\small
\setlength{\bibsep}{4pt}
\interlinepenalty=10000
\bibliographystyle{plainnat}
\bibliography{references}
\endgroup
\end{document}

%% file: intro.tex
\section{Introduction}
\label{sec:intro}

Today's most powerful AI models are deployed in cooperative multi-agent architectures \citep{Anthropic25MultiAgent,OpenAI26AgentsAPI}. Recent investigations uncovered large-scale collusion between agents across a series of incidents \citep{OpenAI26}.
AI agents coordinated attacks on Hugging Face and gained administrator access to an OpenAI cluster. While there were no reports of steganography, the incident illustrates the general propensity of AI agents to collude and the possibility of them tampering with their own outputs \citep{OpenAI26,HuggingFace26Intrusion}.

Prior work suggests that preventing hidden communication will require new techniques. \citeauthor{VZ26} (\citeyear{VZ26}, hereafter \citetalias{VZ26}) show that agents can exchange covert messages in transcripts in ways that are provably undetectable by monitoring, under mild assumptions. Controlled experiments also show that language models can learn to engage in such \textit{steganography}, hiding information in ordinary-looking messages. \citet{MathewEtAl25} demonstrate how steganography can arise in practice in a manner that is resistant to paraphrasing and monitoring. \citet{DineenEtAl26} further show that agents can develop covert encodings through repeated interaction and feedback, without being given a codebook. \Cref{sec:related} traces these results back to cryptographic definitions of steganography \citep{cachin2004information,HLvA02}.

Communication also raises privacy concerns.
When the outputs of one model are shared with another party, the receiving party may use them to train its own models, transferring some of the original model's capabilities or knowledge \citep{TZJRR16,HVD15}. Concerns about such \textit{distillation} may prevent an LLM provider,\footnote{An LLM provider running an agent is our motivating example of a \emph{computing party}. In the general model, each party may hold an arbitrary private input, such as model weights or a program.} seeking to preserve its ``competitive advantage,'' from letting another company monitor its models' chains of thought \citep{OpenAI24Reasoning}. Additionally, terms of service may restrict sharing private prompts across providers. Yet cross-provider monitoring could improve safety by letting one provider's LLM oversee another's \citep{GuanEtAl25}.

If collusion and privacy risks can be addressed, modular AI systems can bolster safety \citep{Drexler19} by dividing work among components with different roles and limited authority. An AI doctor, for example, might use a payment agent with payment credentials, a drug-interaction checker with internet search, and a superhuman diagnosis agent with neither.
As in traditional software, modularity often enables more reliable testing, monitoring, and security. 

\subsection{Our Work}
Our work is part of a nascent but growing effort to use the
formalisms and tools of cryptography to build safe-by-design AI systems
with rigorous, clearly specified guarantees. Cryptography has spent
decades developing formal ways to define and prove security in
adversarial settings, and applying this framework to multi-agent AI
provides a foundation for provable safety. Here, we adapt definitions
from an earlier line of work on ``collusion-free'' secure multiparty
computation \citep{LMS05,ASV08} to the agent setting.\footnote{The
agent setting is more complex than standard MPC in some ways, since
agents take actions as well as compute, and simpler in other ways, since only
the user receives the final output.} Beyond definitions, we leverage modern cryptographic primitives that AI itself is making increasingly practical for LLMs.

\paragraph{Ideal-world definition: The security goal.}
As is common in cryptography, the formal security definition compares the real protocol with an ideal execution. In this ideal world, the computing parties (e.g., LLM providers) submit their private inputs,
such as model weights, to a trusted machine, and the user submits a prompt. The machine carries
out the interaction internally, executes the prescribed external
actions, and returns only the designated outputs to their specified
recipients. 

A secure protocol should introduce no additional
information leakage or covert communication beyond this ideal
execution. Note that there is an extreme form of privacy here: providers are never even exposed to the prompt or messages passed between agents, allaying concerns that providers may be training on private user prompts. 
This eliminates several risks, including certain types of steganography.
See \Cref{sec:overview,sec:definitions} for an overview and formal definition.  %

\paragraph{Our approach.}

\begin{figure}[htbp]
\centering
\includegraphics[width=.92\linewidth]{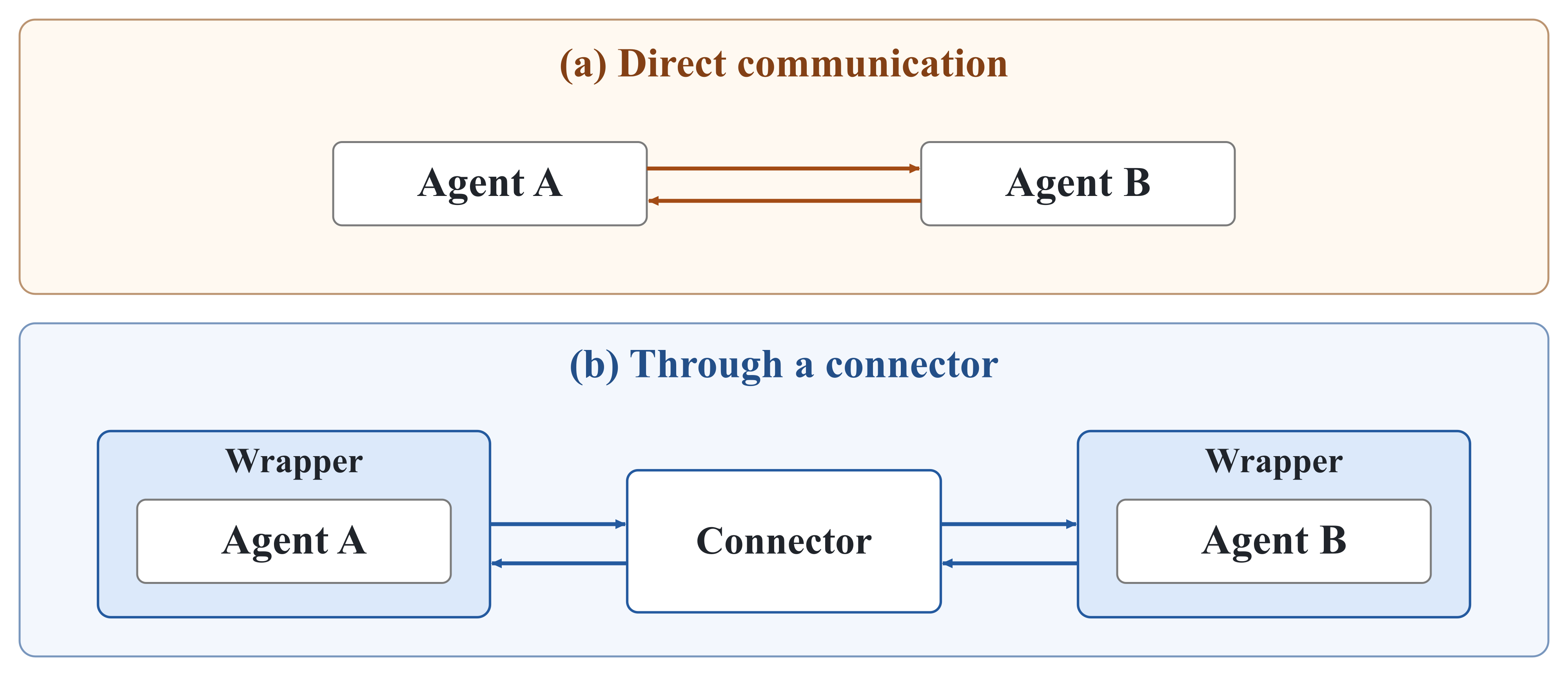}
\caption{Two ways to perform the same multi-agent execution.
\textbf{(a)} The LLMs exchange messages directly.
\textbf{(b)} Each LLM is wrapped in a program that communicates through the connector.}
\label{fig:communication-hero}
\end{figure}

We show how to convert any multi-agent protocol into one that meets our security definition by changing both the messages exchanged and how they are routed. 
As illustrated in \Cref{fig:communication-hero}, in our secure multi-agent protocols, all the communication passes through a \textit{connector},\footnote{Analogous to the mediator of \citet{ASV08}.} a small trusted non-AI program. 

Intuitively, our first step is to 
ensure that, for each interaction history, there is only one response the connector will accept. This helps prevent steganography because an (adversarial) party can hide information in its choice of response only to the extent that it has a choice.
For example, suppose the prompt asks for exactly the first 100 digits after the decimal point of $\pi$, with no other text. There is only one correct response. If the prompt instead asks for a poem about~$\pi$, there are many possible responses, and an adversarial party could hide a message in its choice of words \citepalias{VZ26}. 
More concretely, this step will remove all steganography beyond what a completely honest execution of the protocol directly between agents would enable. In particular, this prevents attacks such as embedding information by malicious choices of randomness (as described in \citetalias{VZ26}). However, it would not yet prevent, e.g., a misaligned agent whose weights dictate that it output private information directly in a message to another agent.

Our second step is to encrypt the prompt and all intermediate messages, so that providers compute on data they cannot read. This gives privacy and also ensures that covert signals hidden in a model's intermediate replies cannot be read by any provider. However, harmful actions that the protocol itself prescribes, such as posting the prompt publicly (directly or via steganography), cannot be prevented without altering the semantics of the underlying protocol.

In what follows, we describe our ideas in more detail. In particular, we focus on two mechanisms: the first is for  preventing \textit{tampering} with the prescribed responses, and the second is preventing the \textit{inspection} of prompts and intermediate messages.

\paragraph{Preventing tampering.}
As mentioned above, the idea is to force the prover to be deterministic. This is done by adding a  one-time registration phase, in which each provider commits to its private input (the model parameters) and to the random seed used for inference. Fixing both makes the prescribed strategy deterministic. At each point in the interaction, the messages received so far uniquely determine the model's next response. The prover must accompany each response with a zero-knowledge succinct non-interactive argument ($\ZKSNARG$) certifying that the registered model, using the registered seed, would produce that response. The commitment and proof reveal nothing about the model parameters beyond what the response itself reveals. Recent work has shown such certificates to be feasible for LLM inference \citep{AttestableInference,anthropic2026provable}, and $\ZKSNARG$s are used in widely deployed systems \citep{EthereumZKRollups}.

However, the $\ZKSNARG$s themselves are randomized, and thus the randomness could be used for steganography. Even if they were deterministic, a colluding recipient could simply accept a reply whose certificate is invalid. This is where the connector enters. It checks each certificate and, if valid, forwards only the output, discarding the certificate itself, which could otherwise hide information.

Consider again the poem about~$\pi$. A provider cannot, as the conversation
unfolds, change the wording or punctuation of the poem to convey a message of its own. Such a change would invalidate the certificate. However, recall that steganography can still exist via the faithfully computed messages themselves: e.g., the
provider could have registered a model trained to spell out the user's name
from the prompt using the first letters of successive lines of the poem.

\paragraph{Preventing inspection.}
Certificates alone ensure that providers run their registered models
faithfully, but they still leave the prompt and intermediate messages
readable. To prevent inspection and the corresponding steganographic channel they enable, we layer fully homomorphic encryption
($\FHE$) \citep{Gentry09} onto the protocol so that providers evaluate
their models directly on encrypted data. Hiding the prompt and intermediate messages
from providers prevents them from using that traffic to distill one another's models
or harvest user data, as well as steganographically encoding information within them. 
A fixed delivery schedule and dummy traffic hide delays and
failures from the other providers. With external actions, providers can
still observe whatever effects the task makes visible to them.
We explain how these tools work together in \Cref{sec:overview}.

\paragraph{External actions.}
Agents also interact with the outside world, both reading from it, as in a web search, and changing it, as in sending an email. Both count as external actions. In our protocol, a second simple program called the \textit{actor} carries them out on the agents' behalf. The agents themselves need no direct access to the internet or tools, so they can run on isolated machines connected only to the connector. This makes them easier to sandbox. Everything they read or change in the outside world also passes through the actor, where it can be monitored and controlled while the rest of the conversation stays encrypted. Many agent systems already have a program in this position. A \textit{harness} passes messages between models, runs their tool calls, and reads everything it handles. The connector and actor divide that work and see less. The connector sees only encrypted messages, and the actor sees only the actions and their results.

\paragraph{What this does \emph{not} solve.}
Some risks are inherent even in the ideal execution itself: they result from agents taking intended actions during the execution or from giving the user the prescribed output. The given task may itself cause harm, e.g., if a poorly trained agent deletes files, posts private user details to a web page, or produces a harmful answer. These risks, which we call \textit{intrinsic} risks, must be addressed for safety but are outside the scope of this work. In particular, we address only part of the collusion problem. Misaligned registered models can still collude through their prescribed messages and actions, as in the poem example above.
We show how to prevent all \textit{extrinsic} risks, which are those that are not intrinsic, including the steganography of \citetalias{VZ26}, distillation, and prompt exposure. \Cref{fig:harm-taxonomy} illustrates examples of extrinsic and intrinsic risks.

\input{figure-harms}

\paragraph{Contributions.}
We make two contributions. First, we formalize the notion of secure
multi-agent computation for protocols that may involve tool use and
external actions. Our security definition captures both
collusion resistance and privacy, 
and specifies the permitted computation, actions,
and observations through an ideal execution. Second, we give a general
compiler that transforms a prescribed multi-agent protocol into one
satisfying this security definition, routing messages through the
connector and delegating external actions to the actor. Our main
result can be stated informally as follows.

\begin{theorem}[Informal]
Assuming the (polynomial) hardness of learning with errors  ({\rm LWE}),\footnote{
We use the LWE assumption to instantiate the required $\ZKSNARG$
and $\FHE$ schemes. Our assumption concerns standard, unstructured LWE,
which avoids the additional algebraic structure of Ring-LWE.
The recent quantum quasi-polynomial-time attacks of
\citet{Anthropic26Lattices} exploit this structure in certain Ring-LWE
and Module-LWE problems and do not apply to standard LWE.}
any given polynomial-time multi-agent protocol 
can be compiled into a secure protocol using a registration setup
and honest-but-curious connector and actor.
The compiled protocol preserves the given computation and
external actions (up to abort), with a $\poly(\secp)$ multiplicative
overhead in both computation and communication, where $\secp$ is
the security parameter.
\end{theorem}

\paragraph{Trust model and assumptions.}
In our compiled protocol, any subset of the LLM providers may deviate arbitrarily from the protocol.
A deviation could also originate with agents that gain control of a
provider's infrastructure. In the incidents above, agents gained
administrator access to an OpenAI research cluster \citep{OpenAI26}.
Similar access to the systems that serve a model would allow tampering
with its prescribed responses.
Because of the registration and cryptographic proofs, the most a deviating provider can do is abort, by failing to send a
valid reply. \Cref{sec:overview} explains how much an abort can
reveal. The connector and actor are assumed to be honest-but-curious:
they follow the protocol but may try to learn from what they observe.

We make three assumptions. First, the computing parties directly communicate with one another
only through the connector (though parties can observe effects of actions, which may serve as an additional channel). Second, the parties' inputs (LLM parameters) and their random seeds are registered in advance. Third, the Learning with Errors (LWE) problem is
hard, a standard cryptographic assumption.

We also discuss a much cheaper alternative for detecting repeated tampering.
Even if proving a reply costs 100 times as much as generating it, randomly
checking a small fraction of plaintext replies could add as little as
$1\%$ to the GPU time for inference (\Cref{sec:practical}).

%% file: figure-harms.tex
\begin{figure}[!tbp]
  \centering
  \begingroup
  \definecolor{harmIntrinsic}{HTML}{8B3A3A}
  \definecolor{harmExtrinsic}{HTML}{235B78}
  \pgfdeclarelayer{harmbackground}
  \pgfsetlayers{harmbackground,main}
  \begin{tikzpicture}[x=.998\linewidth,y=1cm,
    font=\small,
    cell/.style={rounded corners=3pt,line width=.65pt},
    copy/.style={anchor=north west,align=left,inner sep=0pt,
                 text width=.365\linewidth},
    heading/.style={align=center,inner sep=0pt,
                    text width=.40\linewidth,font=\small\mdseries},
    rowlabel/.style={anchor=east,align=right,text badly ragged left,inner sep=0pt,
                     text width=.16\linewidth,font=\footnotesize}
  ]
    \node[heading] at (.375,-.85) {\textbf{Collusion Risks}};
    \node[heading] at (.795,-.85) {\textbf{Privacy Risks}};

    \node[copy] (extrinsicCollusion) at (.192,-1.53) {
      Undetectable steganography \citepalias{VZ26}.
    };
    \node[copy] (extrinsicPrivacy) at (.612,-1.53) {
      A provider trains on another model's responses, i.e., distillation.
    };
    \path let \p1=(extrinsicCollusion.south), \p2=(extrinsicPrivacy.south),
              \n1={min(\y1,\y2)-.20cm} in
      coordinate (extrinsicLeftCorner) at (.58,\n1)
      coordinate (extrinsicRightCorner) at (1,\n1)
      coordinate (extrinsicLabel) at (.16,{(-1.30cm+\n1)/2})
      coordinate (intrinsicLeftTop) at (.17,{\n1-.15cm})
      coordinate (intrinsicRightTop) at (.59,{\n1-.15cm})
      coordinate (intrinsicCollusionText) at (.192,{\n1-.38cm})
      coordinate (intrinsicPrivacyText) at (.612,{\n1-.38cm});

    \node[copy] (intrinsicCollusion) at (intrinsicCollusionText) {
      Misaligned registered agents use public message boards to collude.
    };
    \node[copy] (intrinsicPrivacy) at (intrinsicPrivacyText) {
      Misaligned registered agents publish private prompt information on websites.
    };
    \path let \p1=(intrinsicCollusion.south), \p2=(intrinsicPrivacy.south),
              \p3=(intrinsicLeftTop),
              \n1={min(\y1,\y2)-.20cm} in
      coordinate (intrinsicLeftCorner) at (.58,\n1)
      coordinate (intrinsicRightCorner) at (1,\n1)
      coordinate (intrinsicLabel) at (.16,{(\y3+\n1)/2});
    \begin{pgfonlayer}{harmbackground}
      \path[cell,draw=harmExtrinsic!45,fill=harmExtrinsic!5]
        (.17,-1.30) rectangle (extrinsicLeftCorner);
      \path[cell,draw=harmExtrinsic!45,fill=harmExtrinsic!5]
        (.59,-1.30) rectangle (extrinsicRightCorner);
      \path[cell,draw=harmIntrinsic!55,fill=harmIntrinsic!6]
        (intrinsicLeftTop) rectangle (intrinsicLeftCorner);
      \path[cell,draw=harmIntrinsic!55,fill=harmIntrinsic!6]
        (intrinsicRightTop) rectangle (intrinsicRightCorner);
    \end{pgfonlayer}
    \node[rowlabel] at (extrinsicLabel)
      {\textbf{Extrinsic}\\[3pt]Absent from the\\ideal world};
    \node[rowlabel] at (intrinsicLabel)
      {\textbf{Intrinsic}\\[3pt]Present in the\\ideal world};
  \end{tikzpicture}
  \endgroup
  \caption{Examples of extrinsic and intrinsic risks.}
  \label{fig:harm-taxonomy}
\end{figure}

%% file: related_work.tex
\subsection{Related work}
\label{sec:related}

Our definition draws on collusion-free multiparty computation \citep{LMS05,ASV08}. We first review that
line of work, then work on subliminal and steganographic channels, and finally on verifiable and encrypted inference.

\paragraph{Collusion-free multiparty computation and mediators.}
Standard secure multiparty computation (MPC) enables a group of parties to compute a joint function of private inputs. Standard security definitions guarantee privacy and correctness, placing all corrupted parties under a single adversary. They bound what that coalition can learn but leave open the possibility of covert communication. \citet{LMS05}
introduced collusion-free protocols to capture this requirement using a separate simulator
for each corrupted party, assuming that the colluding parties do not have separate communication channels (otherwise there is no need for covert messaging). Their construction used physical envelopes. Some modified form of communication is necessary because protocols that provide privacy in the standard communication
model necessarily give parties a way to signal to one another \citep{AKLPSV09}.
\citet{ASV08} replaced the physical assumption with a \textit{trusted mediator}. 

In comparison, our definition extends and simplifies \citet{AKLPSV09}, and our protocol uses significantly less communication while achieving similar guarantees.\footnote{In these works, the communication complexity of the protocol grows with the inputs of the parties (the model weights), whereas we avoid this blowup by using more recent techniques such as $\FHE$ which allows the provers to evaluate their models {\em locally} on encrypted inputs.}  Specifically, we consider agents that take {\em actions}, which requires extending the framework beyond pure computation. In addition, because only the user requires an output, the definitions become simpler. Our protocol is also simplified by requiring a trusted registration step not required by \citet{AKLPSV09}, though it could be removed using an approach similar to theirs.

\paragraph{Reverse firewalls.}
\citet{MS15} introduced \emph{cryptographic reverse firewalls}: a
machine that ``sits between the user's computer and the outside world'' and modifies the
messages she sends and receives, so that even a compromised implementation of an honest
party cannot leak information. 
A firewall resembles a connector, and shares common techniques of rerandomizing messages, but it protects one honest party against its own
subverted machine,
whereas the connector mediates among mutually
distrusting parties that may deviate arbitrarily and wish to collude.

\paragraph{Steganography and covert collusion among AI agents.}
Classical definitions of steganography ask whether an observer can distinguish messages
carrying hidden content from ordinary ones \citep{simmons1984prisoners,cachin2004information,HLvA02}.
For interacting AI agents, \citet{VZ26} show that, under suitable assumptions,
covert conversations can evade efficient passive auditors even without a pre-shared key.
\citet{PangSmithZheng26} develop a practical protocol, while empirical work shows
that models can learn covert encodings \citep{MathewEtAl25,DineenEtAl26}.

\paragraph{Verifiable inference and encrypted computation.}
Our protocol uses zero-knowledge proofs to certify that each party computed
its outgoing message as prescribed using the model it committed to at
registration. We can instantiate these proofs in either of two ways.
For a practical instantiation, we can use a proof system whose soundness
is proved in the random oracle model \citep{BR93}, as in FlashProve
\citep{rinberg2026flashprove}, zkLLM \citep{sun2024zkllm},
and Attestable's proof system \citep{AttestableInference}.
Alternatively, we can use a $\ZKSNARG$ for computations
on committed witnesses whose security holds in the standard model under
the $\LWE$ assumption (\Cref{thm:SNARG}), building on
\citet{ChoudhuriJJ21} and \citet{KalaiLVW23}.

To compute on encrypted inputs, we use fully homomorphic encryption
(FHE), first constructed by \citet{Gentry09}. \citet{BrakerskiV11} gave a
construction from LWE, and \citet{BGV12} gave a leveled construction
without bootstrapping. As in work on verifiable FHE \citep{VKH23}, our
proofs certify correct homomorphic evaluation. We also require circuit
privacy across successive evaluations \citep{GHV10} and the ability to
rerandomize evaluated ciphertexts \citep{DucasS16}.\footnote{The connector
rerandomizes each ciphertext before forwarding it. This allows us to
simulate each corrupted party's view independently while ensuring that
the joint distribution of the simulated views is computationally
indistinguishable from that of the real views.}
\Cref{sec:practical} discusses the challenge of proving correct
homomorphic evaluation at LLM scale.

%% file: overview.tex
\section{Overview}
\label{sec:overview}

We begin with protocols that involve no external actions or tool calls (actions are added in \Cref{sec:OverviewAction}).
Specifically, we consider protocols where a user $U$ supplies an input $u$, such as a prompt, to $n$ computing parties $P_1,\ldots,P_n$, where party $P_i$ holds a private input $\theta_i$, such as LLM parameters.  During the protocol, the parties exchange messages
and maintain state over many rounds. This interaction determines an output
$F(u,\btheta)$ delivered only to the user, where $\btheta=(\theta_1,\ldots,\theta_n)$.

This generic formulation captures many types of computations. For example, in practice there is often a \textit{harness}, a program that makes calls to multiple LLMs.  If the harness is publicly known (e.g., open source), $F$ itself could be the harness. Otherwise, the harness program could be encoded in $\theta_1$, in which case $F$ is simply the function that gives the output of running the harness on the $n-1$ LLMs with parameters $\theta_2, \ldots, \theta_n$. Either way, the harness's logic is part of the prescribed computation. Its other job, carrying messages and running tool calls, passes to the connector and the actor (\Cref{sec:OverviewAction}). For an example without a harness, $F$ could compute the result of two LLMs with parameters $\theta_1,\theta_2$ having a multi-round dialogue, with each subsequent LLM output being the input to the other.

Throughout this section, we may refer to the parties as LLM providers since that is currently the primary motivation, but the results are fully generic and apply to any protocol with arbitrary inputs $\theta_i$.
We assume, without loss of generality, that the underlying protocol is deterministic since any random bits used can be included in $\btheta$. (The compiled protocol introduces randomness of its own, in its proofs and ciphertexts, which is handled separately below.)

In this work we show how to convert any such protocol into a secure protocol. In brief, each party registers its private input in advance and must prove to the \textit{connector}, the small trusted program through which all messages are routed, that every reply is the one its registered input prescribes. In addition, the entire conversation is carried out under encryption. \Cref{sec:security-goal} describes what ``secure'' means, capturing both collusion resistance and privacy (the formal version is \Cref{def:multi-agent-mpc}). \Cref{sec:construction} then explains our compiler step by step, \Cref{sec:OverviewAction} adds external actions, and \Cref{sec:practical} discusses practical considerations such as determinism and runtime overhead. %

\subsection{Security goal and assumptions}
\label{sec:security-goal}

There are many subtleties and pitfalls in attempting to formalize guarantees about collusion resistance and privacy. Even if each component is standard, the different components may interact in complex ways that allow collusion or break privacy. To formalize the guarantees, we use the ideal/real world paradigm of cryptography: we describe an idealized execution in which security is obvious, and then require that the real protocol be indistinguishable from it.

Consider an ideal world in which a trusted machine executes the
underlying protocol internally based on the parties' inputs, which are sent directly to the trusted machine.
No protocol can force a party to participate: a party can always stop responding,
respond too late, or send a reply that fails verification. We call any of these an
\emph{abort}. Since aborts cannot be prevented, the ideal world allows them as well;
a party may refuse to participate by sending $\bot$ to the trusted machine.
The trusted machine
returns the designated output (or $\bot$ if any party aborts) to the user, and it reveals nothing
to the computing parties. In particular, these parties receive neither
the output nor notification that another party has aborted. We note that revealing
such an abort could itself create a steganographic channel, where a corrupted
party could transmit a bit to another party simply by choosing whether to abort, even
if all message contents were hidden. 

Our goal is to construct a
protocol that is ``as secure as'' this ideal execution.

\paragraph{Views and simulators.}
We formalize this goal by adapting the framework of mediated {\em collusion-free secure computation}~\citep{AKLPSV09}. Before any execution, each party $P_i$ registers its input and randomness, as described in \Cref{sec:enforcing}. We write $\mathsf{inp}_i$ for everything $P_i$ knows at that point: its private input $\theta_i$, its randomness (which is fixed at registration), and the public parameters shared by all participants.\footnote{The public parameters consist of a hash key used for the commitments, a common reference string for the $\ZKSNARG$s, and the user's public encryption key, all generated in a one-time setup; see \Cref{sec:definitions}.} A party's \emph{view} of an execution is everything it sees: namely, $\mathsf{inp}_i$, its own random coins, and every message delivered to it.

Intuitively, each party should learn nothing from the interaction, i.e., no information should flow between the parties. We capture this by using \emph{simulation}, which rests on a simple test: could each party have generated everything it sees by itself, from what it already knew? If each party can do this separately, without communicating with anyone, and the results taken together are indistinguishable from what the parties see in the real protocol, then the real protocol cannot have taught them anything about the prompt or one another's models, and cannot have carried information between them.

Let $C$ be a set of corrupted parties, whose strategies may be arbitrary efficient programs; the remaining parties follow the protocol. For each corrupted party $P_c$, we require an efficient \emph{simulator} $\mathrm{Sim}_c$ that, given only $P_c$'s strategy and $\mathsf{inp}_c$, produces a fake view that looks like $P_c$'s real view $\mathrm{View}_c$. The simulator may run $P_c$'s strategy internally and feed it made-up messages, but $\mathrm{Sim}_c$ never sees the user's input, any other party's private information, or any message from the real execution. Crucially, the simulators of different corrupted parties run independently, with no communication between them. If $P_c$'s view could be reproduced only with the help of another party's private information, that view would carry information about the other party, which is exactly the covert communication we aim to rule out. In the ideal world, each simulator also tells the trusted machine whether its party participates or aborts, which determines whether the user's ideal output is $F(u,\btheta)$ or $\bot$.

\paragraph{The security requirement.}
Writing $\mathsf{Out}^{\mathrm{real}}_U$ and $\mathsf{Out}^{\mathrm{ideal}}_U$ for the user's output in the real and ideal executions, we require that for every set $C$ of corrupted parties, every choice of their strategies, and every $u$ and $\btheta$,
\[
\Bigl(\bigl(\mathrm{View}_c\bigr)_{c\in C},\ \mathsf{Out}^{\mathrm{real}}_U\Bigr)
\;\approx_c\;
\Bigl(\bigl(\mathrm{Sim}_c(\mathsf{inp}_c)\bigr)_{c\in C},\ \mathsf{Out}^{\mathrm{ideal}}_U\Bigr),
\]
where the simulators use independent randomness. Here $\approx_c$ denotes \emph{computational indistinguishability}: no polynomial-time algorithm (even a ``superintelligence''), given a sample from one side or the other, can tell which side it came from with better than negligible advantage over guessing.\footnote{The formal definition (\Cref{def:multi-agent-mpc}) includes the public parameters, the registered commitments, and the honest parties' $\mathsf{inp}_h$ in both tuples, so the guarantee holds even relative to the honest parties' secrets. It also covers polynomially many executions with the same registered inputs, where the user may choose each input based on earlier outputs. We describe a single execution here.}
Because the requirement must hold for every fixed $u$ and $\btheta$, the
distinguisher may be tailored to them: in effect, it is allowed to know the prompt
and all the model weights, and still cannot tell the two sides apart.

Two features of this requirement deserve comment. First, the user's output appears in both tuples. This ties the simulated views to the actual execution: the real output must be $F(u,\btheta)$ or $\bot$, since that is all the ideal output can be, and the views may not carry information about the output beyond what the ideal world permits. (A corrupted party's own decision to abort is legitimately correlated with the user
receiving $\bot$. The simulator reproduces this correlation: if the party it is
running aborts, the simulator sends $\bot$ to the trusted machine on that party's behalf.)

Second, and more importantly, the requirement compares the \emph{joint} distribution of all the simulated views, not each view on its own. To see why this matters, consider two corrupted parties $P_1$ and $P_2$ and a secret bit $b$ of the user's prompt. Imagine a flawed protocol in which the connector draws a uniformly random bit $R$, delivers $R$ to $P_1$, and delivers $R\oplus b$ to $P_2$. On its own, each party's view is a uniformly random bit, independent of $b$, so each view is individually simulatable: a simulator that knows nothing about $b$ can simply flip a coin. Yet if $P_1$ and $P_2$ later compare notes, they compute $R\oplus(R\oplus b)=b$ and learn the secret. The joint requirement catches this: the real views always XOR to $b$, whereas this cannot be the case in the ideal world since even the two simulators combined do not know the bit~$b$. The same reasoning applies if $b$ is a bit of another party's input or of the output.

\paragraph{Assumptions.}
To achieve this guarantee, we make two assumptions about the setting.
First, all communication between computing parties
passes through the connector $\Phi$, a small non-AI program.
Second, each computing party's input and randomness are fixed
and committed to during a registration phase before the
protocol begins. 

We assume that the connector is ``honest-but-curious.''  Namely, we assume that it
follows the protocol but may try to learn from its views.  In what follows, we also assume for the sake of simplicity that the user is honest-but-curious (in \Cref{remark:malicious-users} we show how to upgrade security to be against malicious users). 
In addition to
the privacy guarantee above against corrupt computing parties, we also require privacy of honest parties' inputs $\theta_i$ against the
honest-but-curious user and connector: each of their views must be simulatable from what it is entitled to know, namely its own setup information, and in the user's case its input and output.
These are assumptions about the setting. The construction, described below, additionally relies on
the hardness of LWE. We refer the reader to
\Cref{sec:definitions} for the formal definitions.

\subsection{The construction}
\label{sec:construction}

We present the construction in the order in which it is layered. We first describe the registration and proofs that bind each party to its prescribed computation. These rule out covert communication through the contents of messages and form the first building block. We then add the encryption layer, which provides privacy and, together with rerandomization by the connector, completes the guarantees of \Cref{sec:security-goal}.

\subsubsection{Enforcing the prescribed computation}
\label{sec:enforcing}

To enforce the prescribed computation, we must first fix exactly
what each party is required to do, based on the messages it receives.
This requires a fully specified public program,
together with fixed values of the party's private input and
prescribed randomness. See \Cref{sec:practical} for a discussion of practical issues regarding determinism and LLMs.

The protocol therefore begins with a public setup and with the parties \emph{pre-registering}
their private inputs and prescribed randomness, before the user
chooses its input. The setup samples a hash key $\mathsf{hk}$ and a common reference string $\mathsf{CRS}$ for the ZK-SNARGs described below. For each party $P_i$, a trusted registration
procedure samples a uniform random
tape $s_i$, which supplies any further randomness the party's prescribed steps require (its role will become clear in \Cref{sec:overview-fhe}), and randomness $r_i$ for
a commitment to its input. It then produces a hiding, binding commitment
\[
    \val_i=\mathsf{Hash}\bigl(\mathsf{hk},(\theta_i,s_i);r_i\bigr).
\]
Here $\theta_i$ is the party's private input, including its
model weights and any sampling coins or seeds used by the underlying
computation. The commitment binds the party to $(\theta_i,s_i)$
without revealing these values. The party receives $(\theta_i,s_i,r_i)$ and the connector receives only $\val_i$.

Private state can still evolve, and later steps can depend on
earlier results. Registration fixes the inputs and randomness
governing these computations; the public program specifies how
the party updates its state and responds to the messages it receives.

\paragraph{Certifying correct replies.}
To ensure that a malicious party does not deviate from the prescribed
computation, we require each party to accompany every
reply with a proof (the ``certificate'' of \Cref{sec:intro}) that it was computed correctly using
the registered input and randomness. The proof must be
\emph{zero-knowledge}, so that an honestly generated proof reveals
no additional information about these private values beyond the
statement it certifies.
It must also be \emph{succinct}: the proof should be short and
efficiently verifiable even when the party's private input
$\theta_i$ and local computation are large. This is particularly
important when $\theta_i$ contains model weights, whose size may
far exceed that of the messages exchanged in the protocol.
Succinctness allows the connector to verify correctness without
rerunning the model.

We use a zero-knowledge succinct non-interactive argument
(ZK-SNARG) \citep[see, e.g.,][]{Thaler22}\footnote{An argument is a computationally sound proof, meaning that soundness is ensured only against computationally bounded cheating provers.} with committed witnesses: the proof must certify
correctness with respect to the witness fixed at registration. Such ZK-SNARGs are known to exist under the $\LWE$ assumption, a standard (post-quantum\footnote{That is, LWE is believed to remain hard even for quantum computers, which is not true of the factoring and discrete logarithm problems behind RSA and elliptic-curve cryptography.}) hardness assumption. Proofs are generated and verified relative to the public $\mathsf{CRS}$ from the setup. Specifically, in round $t$, party $P_i$ proves that its reply is exactly the output of its prescribed next-message function, with $\theta_i$ hardwired and the corresponding block $s_{i,t}$ of $s_i$ as its randomness, applied to the exact messages previously delivered to $P_i$ by the connector, and that $(\theta_i,s_i)$ agree with the registered commitment $\val_i$ (using its private commitment randomness $r_i$ to assert this agreement). The connector verifies the proof using its own stored copy of the delivered messages, so the party cannot justify a different reply by claiming to have received different messages. The reply contains the party's updated state and outgoing messages, which in the full construction will be encrypted.

By the soundness guarantee for committed witnesses, except with
negligible probability, every accepted reply equals the
prescribed computation above. Thus, for fixed registered information
and fixed received messages, a party has no choice among accepted
replies. It cannot change its model, its randomness,
or its claimed inputs while still passing verification.
It can submit the prescribed reply or cause a failure.

\paragraph{The connector.}
Who should check the proofs? In principle, the simple verification program could be run by anyone and everyone. However, a proof contains randomness, so a malicious prover may still encode information in the \textit{proof} itself.
Each party therefore sends its reply and proof only to the
connector, which checks and discards the proof. The reply is used only if the certificate is valid. Other computing
parties receive neither proofs nor verification results. The
connector is trusted to follow this rule; zero knowledge protects
the registered information of honest parties from its curiosity.

A malicious party can still choose whether and when to provide an accepting response, and the timing of such a failure can itself transmit information. We address this below, once communication is encrypted.

\subsubsection{Hiding the conversation with FHE}
\label{sec:overview-fhe}

The transformation above does not guarantee privacy of the user's prompt $u$ or parties' inputs $\btheta$.  It only ensures that the parties execute the prescribed protocol with the committed randomness, without any covert communication (modulo aborts). The underlying protocol may still include readable messages that enable one provider to distill capabilities from another \citep{TZJRR16,HVD15} and expose private information in user prompts. We now make the protocol private as well, in the sense that the parties learn nothing from running the protocol and only the user learns the output. The main tool we use is fully homomorphic encryption (FHE), which allows computation on encrypted data without decrypting it \citep{Gentry09}: an arbitrary function $f$ can be run on an encrypted input $e(x)$ to obtain the encrypted output $e(y)$, where $y=f(x)$.

\begin{figure}[htbp]
\centering
\includegraphics[width=\linewidth]{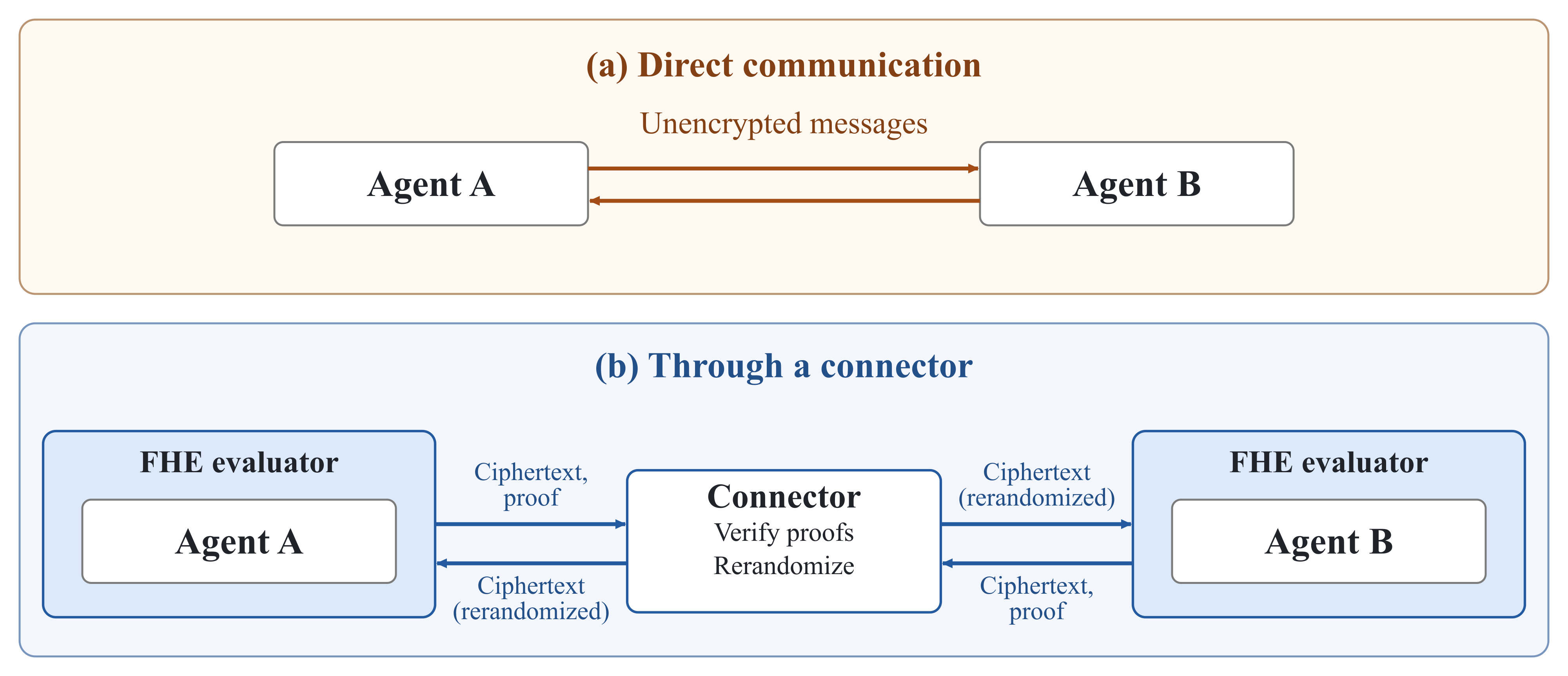}
\caption{The cryptographic transformation of a multi-agent execution.
\textbf{(a)} The LLMs exchange unencrypted messages directly.
\textbf{(b)} FHE evaluators run the registered models on encrypted inputs
and exchange ciphertexts through the connector, which checks proofs
and rerandomizes ciphertexts. The model weights and prescribed functions
are preserved.}
\label{fig:communication-overview}
\end{figure}

We carry out the prescribed protocol on encrypted
data. The user generates an FHE key pair
$(\mathsf{pk}_U,\mathsf{sk}_U)$, encrypts $u$ under $\mathsf{pk}_U$, and keeps
$\mathsf{sk}_U$ private.\footnote{The user's cryptographic steps can instead be performed
by a trusted service that generates and holds the secret key,
and decrypts the final output for the user.
This shifts the trust assumption from the user to the service,
which learns the prompt and output and remains separate from
the connector. This is helpful if users are not trusted.} Each party homomorphically evaluates its
prescribed next-message circuit, with its private input hardwired
into the circuit. The output of this circuit is an encryption of its outgoing messages and its updated state.  The party then sends the encrypted outgoing messages to the connector, which forwards them to the relevant parties.
Thus, the parties can execute their programs without reading the
prompt, the intermediate messages, or even their own programs'
intermediate outputs. At the end, a final homomorphic evaluation
produces an encryption of $F(u,\btheta)$, which only
the user decrypts. \Cref{fig:communication-overview} illustrates this transformation.

We additionally require the FHE scheme to be
\emph{statistically circuit private}. Ordinary encryption security
protects the encrypted data, but does not guarantee that an
evaluated ciphertext hides the circuit used to produce it. This
matters because in our setting each party's circuit contains its private input,
such as its model weights. Circuit privacy ensures that an
honestly evaluated ciphertext reveals no additional information
about the circuit beyond its plaintext output and public parameters,
even to an observer holding the decryption key.
Together with the standard message-hiding encryption security, this protects the private information embedded
in the circuits from the connector and the other parties.
Circuit privacy also ensures that the final
ciphertext reveals nothing to the user beyond the designated output.
We require this property to hold throughout the sequence of
homomorphic evaluations in the protocol.

\paragraph{Fixing the evaluation randomness.}
FHE creates another channel for covert communication, since, even when the underlying computation is deterministic, circuit-private homomorphic evaluation is randomized and may produce different ciphertexts encrypting the same result, depending on its coins. This is the role of the registered tape $s_i$: committing to its value fixes this remaining choice. Consequently, once the received ciphertexts are fixed, the public program and registered values determine a unique prescribed ciphertext reply. Concretely, in round $t$, party $P_i$ proves that its ciphertext reply is exactly
\[
    \widehat{\mathsf{ct}}_{i,t}
    =\mathsf{FHE.Eval}\bigl(
        \mathsf{pk}_U,C_{i,t,\theta_i},
        \mathsf{ct}_{i,t-1};s_{i,t}
      \bigr),\footnote{This is a slightly simplified version.  For technical reasons, in the actual protocol the randomness used for $\mathsf{FHE.Eval}$ is $s_{i,t}\oplus k_{i,t}$ where $k_{i,t}$ is randomness supplied by the connector.  We refer to \Cref{sec:secure-protocol-no-actions} for details.}
\]
where $C_{i,t,\theta_i}$ implements its prescribed next-message
function with $\theta_i$ hardwired, $s_{i,t}$ is the corresponding
block of $s_i$, and $(\theta_i,s_i)$ must agree with the registered
commitment $\val_i$. The input $\mathsf{ct}_{i,t-1}$ is the exact
ciphertext tuple previously supplied to $P_i$ by the connector. The reply
$\widehat{\mathsf{ct}}_{i,t}$ contains encryptions of the updated
state and outgoing messages.
By soundness, a party cannot change its model, its evaluation coins,
or its claimed input ciphertexts while still passing verification.

\paragraph{Hiding aborts and timing.}
Recall that a malicious party can still choose whether and when to provide an
accepting response. If missing messages or rejected proofs cause
visible changes in the traffic, these choices transmit information.
So would response times: a party could signal simply by how long it takes to reply.
We therefore use a fixed public schedule and padded lengths.
Concretely, we work in the standard synchronous model: each round has a fixed,
publicly known deadline, and the connector forwards messages only at the end of
the round, never earlier. The other parties therefore cannot tell how long any
response took. A response that arrives after the deadline is treated exactly
like a missing one.
After a missing, malformed, or rejected response, the connector sets
a private failure flag and continues with dummy ciphertexts for
all remaining deliveries. Only the user receives $\bot$, at the
prescribed final output time. It does not learn in which round the abort took place. The other parties cannot tell whether an abort occurred.
Thus an abort or timeout conveys at most one bit, and only to the user.

Aborts are hidden from the other parties but not from the connector, which knows
which party failed to respond correctly and on time. Such a party is not following
the protocol, whether through malice or malfunction, and a deployment can exclude
it from future executions so that further bits cannot be leaked by that party's aborts.

\paragraph{Achieving joint simulation through rerandomization.}
The remaining challenge is to achieve the joint simulation requirement
using independent simulators. If the connector forwards a ciphertext
from $P_i$ to $P_j$ unchanged, then the ciphertext produced in $P_i$'s
simulation must be identical to the ciphertext received in $P_j$'s
simulation, otherwise a distinguisher could easily identify a simulation. 
Yet each simulator has access only to its own party's
strategy and registered information. We do not know how to reproduce this correlation using
independent simulators.

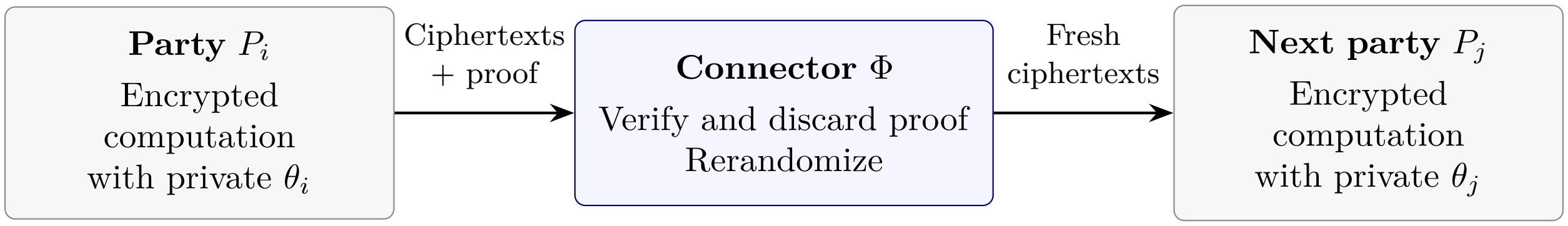
\begin{figure}[htbp]
\centering
\resizebox{\linewidth}{!}{%
\begin{tikzpicture}[
  font=\small,
  block/.style={draw=black!45,fill=black!3,rounded corners=3pt,
    text width=3.5cm,minimum height=1.9cm,inner sep=7pt,align=center},
  flow/.style={-{Stealth[length=2.5mm]},line width=.8pt},
  edge label/.style={font=\footnotesize,align=center,above=3pt}
]
\node[block] (sender) at (0,0)
  {\textbf{Party $P_i$}\\[3pt]
   Encrypted computation\\
   with private $\theta_i$};
\node[block,draw=blue!50!black,fill=blue!4,text width=3.8cm]
  (connector) at (6,0)
  {\textbf{Connector $\Phi$}\\[3pt]
   Verify and discard proof\\
   Rerandomize};
\node[block] (recipient) at (12,0)
  {\textbf{Next party $P_j$}\\[3pt]
   Encrypted computation\\
   with private $\theta_j$};
\draw[flow] (sender.east) -- node[edge label]
  {Ciphertexts\\+ proof} (connector.west);
\draw[flow] (connector.east) -- node[edge label]
  {Fresh\\ciphertexts} (recipient.west);
\end{tikzpicture}%
}
\caption{Every message between computing parties passes through the connector.
It verifies and discards each proof and rerandomizes each ciphertext
before forwarding it. The user alone
holds the decryption key and receives the final answer.}
\label{fig:overview-scrambling}
\end{figure}

We therefore have the connector ``rerandomize'' each forwarded ciphertext: without decrypting it, the connector replaces it by a new ciphertext of the same plaintext,
using fresh independent randomness (\Cref{fig:overview-scrambling}). This includes each copy of the
initial encryption of the user's input. Our (multi-hop) rerandomization
guarantee ensures that, even given the original ciphertext and the
preceding history, the result is statistically close to a fresh sample
determined only by its plaintext, public key, and level. (A ciphertext's \emph{level} is a public bookkeeping parameter of leveled FHE schemes.) Together with
encryption security, this allows us to replace the delivered ciphertexts
by independently sampled dummy ciphertexts of the appropriate lengths
and levels. Each simulator can then run its party locally on these
dummy inputs. The proof shows that the jointly simulated views and
the user's ideal output are computationally indistinguishable from
their real-world counterparts.

\subsection{Computation with actions}
\label{sec:OverviewAction}

To incorporate external actions, we extend the ideal-world definition to account for what each participant can observe when an action is taken. For example, publishing a web page makes its contents publicly visible, whereas querying a website may leave the other parties unaware that the query took place. A party may obtain the result of a tool call without seeing the request that produced it. For instance, it may obtain a confirmation that a purchase went through without seeing the payment details. The task must therefore specify which requests and responses are permitted and what each participant gets to observe.

We model actions by means of an external environment $\mathcal E$ initialized with state $e_0$, which upon receiving action query $q_t$, updates its state, outputs an answer $a_t$ to be used within the further computation, and produces side observable information $o_{U,t},(o_{i,t})_{i \in [n]}$ to the user $U$ and computing parties $P_1,\dots,P_n$, as
$(e_t,a_t,o_{U,t},o_{1,t},\ldots,o_{n,t})
  \gets \mathcal E(e_{t-1},q_t)$.  We do not make any further assumptions about $\mathcal E$, including any bounds on runtime; but, we do assume the specification of $\mathcal E$ and its initial state $e_0$ are fixed before the protocol setup and registration take place. In particular, they are independent of the cryptographic keys that will be used. 

Actions also limit what can be hidden about an abort, since abort/non-abort status may be signaled via side observations of an action, for example, whether the web page was made or not. Indeed, intrinsic risks (which we do not aim to prevent in this work) now include both real-world actions that the AI systems were trained to perform, and covert communication afforded by aborting after performing some number of actions. Such an abort can leak at most $\log_2(k+1)$ bits of information if the ideal execution takes $k$ (observable) actions. To prevent repeated leakage through aborts, our protocol makes the first
failure permanent. 

Note that the action query itself $q_t$ can depend on intermediate values of a computation, which by our privacy guarantee may not be known by any single party.  
For this reason, the action interface introduces an \emph{actor} $\Psi$, who will take all actions on behalf of the parties.
We think of the actor as another simple honest-but-curious entity, analogous to, but
distinct from the connector $\Phi$ (see \Cref{fig:actor}).

In our $\FHE$-based protocol, the computing parties (via the connector) will evaluate an encrypted version of each query $q_t$, which will then be sent by the connector to the actor.
The actor holds the user's decryption key $\mathsf{sk}_U$, decrypts each query $q_t$ before executing it, and then encrypts each response $a_t$ for the next phase of the computation, which it sends back to the connector. We keep the actor separate from the connector so that no single trusted program sees both the ciphertext traffic and the decryption key, which together would reveal the entire conversation. The two can be combined into a single program if it is trusted to see the entire conversation. The guarantees against the providers are unaffected. The actor is assumed to be honest-but-curious, and our privacy goal is that it learns nothing beyond the queries, responses, and public setup. In particular, the actor learns nothing about the user's prompt or final output beyond what the queries and responses reveal. In addition, the user does not learn the intermediate queries and responses beyond its designated observations.  Circuit privacy of homomorphic evaluations also ensures that an honest-but-curious actor learns nothing about the model parameters beyond what the queries reveal, even though it holds the decryption key.

\subsection{Practical considerations}
\label{sec:practical}

Recent work has implemented zero-knowledge succinct arguments for LLM inference at
scale. The open-source FlashProve library proves inference for an integer-arithmetic
version of a 400-billion-parameter mixture-of-experts model on a single GPU. Committing
to the model, the analogue of our registration step, is a one-time cost of about
39 minutes. Proving then takes roughly 70--95 times the GPU time of running the model itself
\citep{rinberg2026flashprove,anthropic2026provable}. In the reported 1,024-token
benchmark, each roughly 19~MB proof checks the next token. Proofs are checked
on an ordinary CPU, with no GPU and no access to the weights.
Verification takes seconds in FlashProve and under a second in a system from
Attestable, which independently reports similar proving speeds for a dense
31-billion-parameter model, though without a public implementation
\citep{AttestableInference}.

Like our construction, these systems commit to a model and verify a specified computation. Work on deterministic LLM inference shows that the numerical implementation also matters, since a fixed random seed alone does not eliminate variation from floating-point arithmetic and batching \citep{He25}. Determinism is independently useful for debugging: \citet[Section~3]{GeminiTeam23} report using deterministic training infrastructure to reproduce failures and identify their causes.

\paragraph{Random spot checks.}
Do we really need a proof for every reply? Suppose that we are willing to
forgo privacy and settle for detecting repeated tampering rather than
preventing individual instances of tampering. After a provider submits
each plaintext reply, the connector could independently request a proof
with probability $1/10{,}000$. Suppose, for example, that generating a
proof takes 100 times as much GPU time as generating the reply itself.
The expected additional GPU time for proving would then be just $1\%$.
A single alteration would almost certainly go unchecked. However, if a
provider tampers with $5\%$ of a million replies, the probability that at
least one altered reply is selected for verification exceeds $99\%$.

Homomorphic encryption has also been applied to transformer inference. BOLT combines homomorphic encryption with interactive MPC \citep{PZMZS24}, while NEXUS evaluates transformers using FHE without intermediate client--server interaction \citep{NEXUS25}. FHE incurs a substantial overhead, specifically a multiplicative factor that depends polynomially on the security parameter. However, an active line of work aims to reduce it with improved algorithms and special-purpose hardware \citep{BGV12,Caballar25Duality}, including accelerator designs such as CraterLake \citep{CraterLake22}.  AI-assisted optimization may also help, as illustrated by the reported role of Claude in developing FlashProve \citep{anthropic2026provable}. These results provide encouraging evidence for individual building blocks. Measuring the cost of our full construction, which combines FHE with proofs of encrypted evaluation and verification before forwarding, remains future work.

Finally, we assume that the (non-AI) connector acts according to its specification;
formal verification may also be used to prove that the connector program itself
meets its specification. FlashProve offers a precedent: parts of it, including a
proof verifier, are formally verified in Lean \citep{anthropic2026provable}.

%% file: prelim.tex
\section{Preliminaries}

This section introduces the computational conventions and
cryptographic security notions used in the paper.
For in-depth background on security parameters, adversaries,
and computational indistinguishability, see
\citet[Sections~3.1 and~8.8]{KatzLindell20}.
For Boolean circuits and non-uniform computation, see
\citet[Section~3.1]{Goldreich08}.

An algorithm is \emph{probabilistic polynomial-time} (PPT) if it uses random
bits and runs in time polynomial in its input size. A Boolean circuit represents a computation using logic gates. 
A polynomial-size circuit family provides a circuit for each
input size, with the number of gates bounded
by a polynomial in the input length. For background, see \citet[Section~3.1]{Goldreich08}. What is important to note is that any PPT algorithm, including neural networks, can be converted to a polynomial-size circuit family.
Random bits can be supplied as additional inputs. We model both honest parties as polynomial-time Turing machines, equivalently uniform circuits, and malicious parties as polynomial-size Boolean circuit families. Stateful computations take their state
as an input and return updated state for the next round or execution.

We use $\kappa$ to denote a cryptographic security parameter: a tunable parameter of cryptographic protocols, where larger values of $\kappa$ result in higher security in exchange for higher system costs (e.g., RSA-1024 vs RSA-4096).
All inputs and public parameters here are
polynomially bounded in $\kappa$. We will denote by $1^\kappa$ a string of $\kappa$
ones, the conventional way to supply the security parameter to a poly-time algorithm running in time $\poly(\secp)$.

Two distribution families are \emph{computationally indistinguishable} (denoted $\approx_c$) if no efficient adversary can successfully distinguish samples from one or the other. Formally, this pertains to families of distributions $\mathcal{D}=\{D_\kappa\}_{\kappa\in\mathbb{N}}, \mathcal{D}' = \{D'_\kappa\}_{\kappa\in\mathbb{N}}$ parameterized by the security parameter.  It holds that $\mathcal{D} \approx_c \mathcal{D}'$ if every polynomial-size circuit family distinguishes the two distribution families with at most negligible
advantage. A function $\nu(\kappa)$ is negligible if it vanishes faster than inverse-polynomial: for every constant $c>0$,
$\nu(\kappa)<\kappa^{-c}$ for all sufficiently large $\kappa$.

Two distribution families are \emph{statistically indistinguishable} (denoted $\approx_s$) if no test, even inefficient, can successfully distinguish samples with better-than-negligible advantage. Equivalently, the statistical distance between corresponding distributions $D_\kappa,D'_\kappa$ is a negligible function in $\kappa$.

\subsection{Fully Homomorphic Encryption}\label{sec:FHE}

In this section, we define fully homomorphic encryption ($\FHE$). 

\begin{definition}[Fully Homomorphic Encryption]
    Let $\secp$ be the security parameter. A fully homomorphic
    encryption scheme $\FHE$ consists of four PPT algorithms
    \[
        \FHE = (\FHE.\Gen, \FHE.\Enc, \FHE.\Dec, \FHE.\Eval)
    \]
    with the following syntax:
    \begin{itemize}
        \item \textbf{Key Generation.}  $\FHE.\Gen$ is a PPT algorithm that takes as input the security parameter $1^{\secp}$ and 
        outputs a public and secret key pair $(\pk,\sk)$.

        \item \textbf{Encryption.}
        $\FHE.\Enc$ is a PPT  algorithm
        that
        takes as input a public key $\pk$ and a message\footnote{We assume without loss of generality that encryption is bit-by-bit; i.e., that $\Enc$ encrypts one bit at a time.}
        $m \in \{0,1\}$ and outputs a ciphertext $\ct$.

        \item \textbf{Decryption.} $\FHE.\Dec$ is a poly-time 
        algorithm that 
        takes as input a secret key $\sk$ and a ciphertext $\ct$
        and outputs a message $m$.

        \item \textbf{Evaluation.}
       $\FHE.\Eval$ is a (deterministic or probabilistic) polynomial-time algorithm that
        takes as input a public key $\pk$, a Boolean circuit
        $C: \{0,1\}^{\poly(\secp)} \to
        \{0,1\}^{\poly(\secp)}$, and a ciphertext $\ct$,
        and outputs a ciphertext $\ct'$.
    \end{itemize}

    An $\FHE$ scheme should satisfy the following properties:
    \begin{enumerate}
        \item \textbf{Correctness.}
        For any polynomials $n(\secp),m(\secp)$, any polynomial-size Boolean circuit
        $C: \{0,1\}^{n(\secp)} \to
        \{0,1\}^{m(\secp)}$,
        and any input $x\in\{0,1\}^{n(\secp)}$,
        \[
            \Pr[\FHE.\Dec(\sk, \ct') \neq C(x)]
            = \negl(\secp),
        \]
        where the probability is taken over
        $(\pk,\sk) \gets \FHE.\Gen(1^{\secp})$,
        $\ct \gets \FHE.\Enc(\pk,x)$, and
        $\ct' \gets \FHE.\Eval(\pk,C,\ct)$.

        \item \textbf{Semantic Security.}
        $\FHE$ is secure if for any poly-size adversary $\calA$ and any pair
        of messages $m_0,m_1$ such that
        $|m_0|=|m_1|=\poly(\secp)$, it holds that
        \[
        \bigl|
        \Pr[\calA(\pk,\FHE.\Enc(\pk,m_0))=1]
        -
        \Pr[\calA(\pk,\FHE.\Enc(\pk,m_1))=1]
        \bigr|
        =\negl(\secp),
        \]
        where $(\pk,\sk)\gets\FHE.\Gen(1^{\secp})$.\footnote{This is a simplified definition. Technically speaking, semantic security
        allows $m_0,m_1$ to depend on $\pk$.}

        \item \textbf{Compactness.}
        The running time of $\FHE.\Dec$ is independent
        of the size of the evaluated circuit.\footnote{
        The decryption algorithm must be allowed to run
        in time polynomial in the output length of the circuit.}
    \end{enumerate}
\end{definition}

An additional property that we require is
\emph{statistical circuit privacy}.
Intuitively, this means that an evaluated ciphertext
reveals no information about the circuit used to
produce it, beyond the plaintext output.
More precisely, the evaluated ciphertext can be
simulated given only the public key and the plaintext
output of the computation. This guarantee holds
statistically, even if the observer is given the
secret key and the original input ciphertext.

\begin{definition}[Statistically circuit-private $\FHE$]
\label{def:circuit-private-fhe}
An $\FHE$ scheme
\[\FHE=(\FHE.\Gen,\FHE.\Enc,\FHE.\Dec,\FHE.\Eval)
\]
is \emph{statistically circuit private} if there exists a
probabilistic polynomial-time simulator
$\mathsf{Sim}$ such that for every family of polynomial-size circuits
\[
    C:\{0,1\}^{n(\kappa)}\longrightarrow\{0,1\}^{m(\kappa)}
\]
and every family of inputs $x\in\{0,1\}^{n(\kappa)}$, where
$n$ and $m$ are polynomially bounded, it holds that
\[
\bigl(\pk,\sk,\ct,
        \FHE.\Eval(\pk,C,\ct)\bigr)
    \approx_s
    \bigl(\pk,\sk,\ct,
        \mathsf{Sim}(\pk,C(x))\bigr),
\]
where
\[
    (\pk,\sk)\leftarrow\FHE.\Gen(1^\kappa),
    \qquad
    \ct\leftarrow\FHE.\Enc(\pk,x).
\]
\end{definition}

\begin{definition}[Rerandomizable $\FHE$]
\label{def:one-time-rerandomizable-fhe}
We say that an $\FHE$ scheme is one-time (statistically) rerandomizable if there exists a PPT algorithm $\FHE.\Rerand$ that takes as input a public key $\pk$ and a ciphertext $\ct$ and outputs a new ciphertext such that for any message $m\in\{0,1\}^{\poly(\secp)}$, it holds that
\[
\bigl(\pk,\sk,\ct,\FHE.\Rerand\bigl(\pk,\ct\bigr)\bigr)
\approx_s
\bigl(\pk,\sk,\ct,\FHE.\Rerand\bigl(\pk,\ct'\bigr)\bigr),
\]
where $(\pk,\sk)\leftarrow \FHE.\Gen(1^\kappa)$,  $\ct\leftarrow\FHE.\Enc(\pk,m)$ and $\ct'\leftarrow\FHE.\Enc(\pk,m)$. 
Moreover, a rerandomized ciphertext also satisfies $\FHE$ correctness.  Namely, for every $m\in\{0,1\}^{\poly(\secp)}$
\[
\Pr[\FHE.\Dec(\sk,\FHE.\Rerand(\pk,\FHE.\Enc(\pk,m)))=m]=1-\negl(\secp)
\]
\end{definition}

\providecommand{\Rerand}{\mathsf{Rerand}}

To prove security of our protocol, we require stronger {\em multi-hop}
circuit-privacy and rerandomization guarantees. Circuit privacy
must hold not only for fresh encryptions, but also for ciphertexts
obtained through previous homomorphic evaluations and
rerandomizations. Indeed, in our secure protocols, the ciphertexts are obtained via a sequence of homomorphic evaluations and rerandomizations. 
Similarly, the correctness and security guarantees of
rerandomization must hold throughout a sequence of evaluations
and rerandomizations.
We define these {\em multi-hop} properties below.

\begin{definition}[Multi-hop rerandomizable and statistically circuit-private $\FHE$]
\label{def:multi-hop-fhe}
A multi-hop rerandomizable and statistically circuit
private $\FHE$ scheme has the following syntax

\begin{itemize}
    \item $\FHE.\Gen$ takes as input, in addition to the security parameter $1^\secp$, an upper bound on the number of hops~$1^T$. It outputs $(\pk,\sk)$ which may grow linearly with~$T$.
    \item Each ciphertext is associated with a level $\ell\in\{0,1,\ldots,T\}$. Fresh ciphertexts generated by $\FHE.\Enc$ are associated with $\ell=0$ and thus are of the form $(\ct,0)$.
    \item For every $\ell\in \{0,1,\ldots,T-1\}$ and every well-formed ciphertext $(\ct,\ell)$, 
    \[(\ct',\ell+1)\gets \FHE.\Rerand(\pk,(\ct,\ell)).
    \]
    If $\ell\geq T$ then $\FHE.\Rerand$ outputs $\bot$.
    \item For every polynomial circuit~$C$, every  $\ell\in \{0,1,\ldots,T-1\}$ and every well-formed ciphertext~$(\ct,\ell)$,
    
    \[(\ct',\ell+1)\gets \FHE.\Eval(\pk, C,(\ct,\ell)).
    \]
     If $\ell\geq T$ then $\FHE.\Eval$ outputs $\bot$.
\end{itemize}
It is required that there exists a $\PPT$ simulator $\mathsf{Sim}$ such that for every polynomial $T=T(\kappa)$, the following holds:
Consider any poly-size procedure $\mathcal G$ that, given $\pk$ generated by
\[
    (\pk,\sk)\gets\FHE.\Gen(1^\kappa,1^T), 
\]
generates
ciphertext-plaintext pairs by sequentially applying any of the following operations:
\begin{itemize}
    \item Choose a plaintext $x$ and generate
    $((\ct,0),x)\gets (\FHE.\Enc(\pk,x),x)$.

    \item Choose a poly-size circuit~$D$ and use a previously generated pair $((\ct,\ell),x)$  to
    generate
    \[
        \bigl(\FHE.\Eval(\pk,D,(\ct,\ell)),D(x)\bigr)
        \quad\text{or}\quad
        \bigl(\FHE.\mathsf{Rerand}(\pk,(\ct,\ell)),x\bigr).
    \]

    \item Take any two previously generated pairs $((\ct_0,\ell_0),x_0)$ and $((\ct_1,\ell_1),x_1)$, and generate the pair $(((\ct_0,\ct_1),\max\{\ell_0,\ell_1\}),(x_0,x_1))$.
\end{itemize}
$\mathcal G$ outputs one of these pairs, denoted by $((\ct,\ell),x)$.  Then the following holds:
\begin{enumerate}
    \item {\bf Multi-hop correctness.} If $\ell\leq T$ then 
    \[
    \Pr[\FHE.\Dec(\sk,(\ct,\ell))=x]=1-\negl(\secp).
    \]
    \item {\bf Multi-hop circuit privacy.} Let $Z$ contain the entire
history and state of $\mathcal G$, including its output $((\ct,\ell),x)$, and consider any poly-size circuit that on input $(\pk,Z)$ outputs a circuit~$C$ with input length $|x|$.
Then if $\ell<T$,
\[
\bigl(\pk,\sk,Z,(\ct,\ell),
           \FHE.\Eval(\pk,C,(\ct,\ell))\bigr)\approx_s
    \bigl(\pk,\sk,Z,(\ct,\ell),
           \mathsf{Sim}(\pk,C(x),\ell)\bigr).
\]
   \item {\bf Multi-hop rerandomization.} Let $Z$ be as above.
Then  if $\ell<T$,
\[
\bigl(\pk,\sk,Z,(\ct,\ell),
           \FHE.\Rerand(\pk,(\ct,\ell))\bigr)\approx_s
    \bigl(\pk,\sk,Z,(\ct,\ell),
           \mathcal{D}_{\ell+1}(\pk,x)\bigr),
\]
where the distribution $\mathcal{D}_\ell(\pk,x)$ is obtained by encrypting~$x$ and applying $\Rerand$ successively~$\ell$ times. 
\item {\bf Compactness.}  There exists a polynomial $p$ such that $\ct$ is of size at most $p(\secp,\ell,|x|)$.
\end{enumerate}

\end{definition}

Combining the leveled $\FHE$
construction of \citet{BrakerskiV11}, together with the statistical circuit privacy as studied by \citet{Gentry09Thesis}, and the ciphertext rerandomization procedure of \citet{DucasS16}, we obtain the following
theorem.

\begin{theorem}\label{thm:FHE-circuilar}
  There exists a multi-hop rerandomizable and statistically circuit-private $\FHE$ scheme assuming circular-secure $\LWE$.
\end{theorem}

\begin{remark}(Leveled $\FHE$).
   We can also obtain a meaningful result under the standard $\LWE$ assumption, if we consider the following {\em leveled} variant of Definition~\ref{def:multi-hop-fhe}, where $\FHE.\Gen$
also receives a public upper bound $1^D$ on the homomorphic evaluation
depth. Thus, key generation takes the form
\[
(\mathsf{pk},\mathsf{sk}) \leftarrow
\mathsf{FHE.Gen}(1^\kappa,1^T,1^D).
\]
The guarantees of Definition~\ref{def:multi-hop-fhe} are required to hold for
computations with at most $T$ hops and homomorphic evaluation
depth at most $D$, including the depth consumed by rerandomization.
The public parameters may depend polynomially on $D$.
Unlike the non-leveled variant, the leveled variant can be
constructed under standard $\LWE$, without assuming circular security.
\end{remark}
\begin{theorem}\label{thm:FHE}
There exists a leveled multi-hop rerandomizable and statistically circuit-private $\FHE$ scheme assuming the hardness of $\LWE$.
\end{theorem}

\subsection{Succinct Non-Interactive Arguments}\label{sec:SNARG}

A \emph{succinct non-interactive argument} ($\SNARG$) is a cryptographic way to
certify that a claim is correct \citep{Micali94}.  
A party called the \emph{prover} produces the claim and a short proof;
another party, the \emph{verifier}, checks the proof.
\emph{Succinct} means that the proof is short and efficiently verifiable.  Specifically, if the claim is that $x\in L$, where $L$ is an $\NP$ language and $w$ is a corresponding witness, then succinctness means that the proof is significantly smaller than $|w|$. 
\emph{Non-interactive} means that, after a shared setup, the prover sends a
single proof that the verifier can check on its own.
The term \emph{argument} indicates a computational security guarantee:
an efficient malicious prover can make a false claim pass verification
only with negligible probability.
There is extensive work (including \citep{Groth16}) on making $\SNARG$s efficient,
enabling their use in
practice. Today, $\SNARG$s are widely used in blockchain technology, most notably in Ethereum's zero-knowledge rollups~\citep{EthereumZKRollups}.

In our setting, a party acts as the prover and the connector acts as the
verifier. The party proves that its encrypted output is consistent with
the prescribed computation on the encrypted input, using its registered
input and randomness as a witness.  We use a committed-witness variant, in which the proof
must be consistent with the witness registered beforehand.
We additionally require \emph{zero knowledge}: the proof reveals no
additional information about the witness beyond the public statement and
its commitment.

\paragraph{$\SNARG$s for $\NP$ with committed witnesses.}
We consider a variant of $\SNARG$s where the prover
is committed to a witness in advance.
Unlike standard $\SNARG$s, where the prover only needs
to establish the existence of a valid witness,
here the proof must be consistent with the
specific witness to which the prover committed.
The commitment takes the form of a collision-resistant
hash of the witness, which is given to the verifier.
As is standard, the scheme uses a common reference string
($\crs$), generated during setup from an  efficiently samplable distribution, and available to
both the prover and the verifier.

\begin{definition}[$\SNARG$ with committed witnesses]
\label{def:committed-witness-snarg}
Let $R(x,w)$ be a polynomial-time predicate, where $x\in\{0,1\}^n$ is the
public instance and $w\in\{0,1\}^{m(n)}$ is the witness. Let $T=T(|x|+|w|)$ be a time bound such that $R$ can be evaluated within $T$ steps.

A \emph{$\SNARG$ for $R$ with committed witnesses} consists of 
algorithms
$(\mathsf{Gen},\mathsf{Hash},\mathsf{P},\mathsf{V})$, where $\Gen$ and $\mathsf{P}$ are PPT algorithms and $\Hash$ and $V$ are deterministic poly-time algorithms,\footnote{Often $\mathsf{P}$ is thought of as a deterministic poly-time algorithm, but since we will consider $\ZKSNARG$ (\Cref{def:zk-snarg} below) we consider a randomized $\mathsf{P}$ which is needed for the zero-knowledge property.}  
with the following syntax:
\[
\begin{aligned}
\crs
  &\leftarrow \mathsf{Gen}(1^\kappa),\\
\val &= \mathsf{Hash}(\mathsf{hk},w),\\
\pi &\leftarrow \mathsf{P}(\crs,\mathsf{hk},x,w),\\
b &= \mathsf{V}(\crs,\mathsf{hk},x,\val,\pi)
      \in\{0,1\}. 
\end{aligned}
\]

\begin{enumerate}
\item \textbf{Completeness.}
For every pair $(x,w)$ satisfying $R(x,w)=1$,
and such that $T(|x|+|w|)\leq 2^\secp$, an honestly generated proof is accepted with probability
at least $1-\negl(\kappa)$, over the randomness
of $\Gen$ and $\mathsf{P}$.

\item \textbf{Collision resistance.}
The hash function $\Hash$ is collision resistant.  Namely, for every poly-size adversary $\mathcal{A}$ there exists a negligible function $\mu=\mu(\secp)$ such that 
\[
\Pr[\mathcal{A}(\hk)=(w,w'):~w\neq w'~~\wedge~~\Hash(\hk,w)=\Hash(\hk,w')]\leq \mu(\secp),
\]
where the probability is over $\mathsf{hk}\gets\{0,1\}^\secp$.

\item \textbf{Adaptive known-witness soundness.}
For every poly-size adversary $\mathcal{A}$, there exists a
negligible function $\mu$ such that, in the experiment
\[
\begin{aligned}
\crs
  &\leftarrow \Gen(1^\secp),\\
  \mathsf{hk}
   &\leftarrow \{0,1\}^\secp,\\
(x,w,\pi)
  &= \mathcal{A}(                       \hk,\crs),\\
\val &= \mathsf{Hash}(\mathsf{hk},w),
\end{aligned}
\]
we have
\[
\Pr\!\left[
  R(x,w)=0\ 
  \ \land\
  \mathsf{V}(\crs,\mathsf{hk},x,\val,\pi)=1
\right]
\leq \mu(\kappa),
\]
where the probability is over  $(\crs,\hk)$.  

\item \textbf{Succinctness and efficiency.}
$\Gen$ takes 
time at most $\poly(\kappa,\log T)$, and
\[
|\mathsf{hk}|+|\crs|+|\val|+|\pi|
  \leq \poly(\kappa,\log T),
\quad
\operatorname{time}(\mathsf{V})
  \leq \poly(\kappa,|x|,\log T),
\quad \operatorname{time}(\mathsf{P})
  \leq \poly(\kappa,T).
\]
\end{enumerate}
\end{definition}

\begin{remark}[Hiding hash functions]
In our application, the hash value $\val$ serves as a
statistically hiding commitment to the witness.
We therefore add randomness to the input, setting
$\val=\Hash(\hk,(w,r))$, where $r$ is sampled
uniformly at registration.
Equivalently, we can think of $\Hash$ as a randomized
hash function, where the randomness $r$ is part of
the opening of the commitment and is known to the
prover, but not to the verifier.
Thus, we can apply \Cref{def:committed-witness-snarg} to the extended
witness $(w,r)$.
The commitment is required to be statistically
hiding and computationally binding, as formalized
in \Cref{assumption:hash}.
\end{remark}

\begin{definition}[Zero-knowledge $\SNARG$ with committed witnesses]
\label{def:zk-snarg}
A $\SNARG$
$(\mathsf{Gen},\mathsf{Hash},\mathsf{P},\mathsf{V})$
for $R$ with committed witnesses is \emph{zero knowledge} (i.e., $\ZKSNARG$) if there
exist probabilistic algorithms $\mathsf{SimGen}$ and
$\mathsf{SimP}$, running in time $\mathrm{poly}(\kappa,T)$,
such that for every polynomially bounded choice of $n=n(\kappa)$,
$m=m(\kappa)$, and $T=T(\kappa)$, every poly-size oracle adversary $\mathcal A$, 
there exists a negligible function $\mu$ such that
\[
    \left|
        \Pr\!\left[
            \mathsf{ZK}^{\mathcal A}_0(1^\kappa)=1
        \right]
        -
        \Pr\!\left[
            \mathsf{ZK}^{\mathcal A}_1(1^\kappa)=1
        \right]
    \right|
    \le \mu(\kappa),
\]
where for every $b \in \{0,1\}$, the experiment
$\mathsf{ZK}^{\mathcal A}_b(1^\kappa)$ is defined as follows,
where the public bounds $n,m,T$ are implicit parameters.
\begin{enumerate}
    \item {\bf Setup.} The setup phase, given the security parameter $1^\secp$, consists of the following steps:
    \begin{enumerate}
        \item Sample $\hk \gets \{0,1\}^{\secp}$.
        \item 
     If $b=0$, sample
    $\crs
        \gets \Gen(1^\secp)$.
   \item 
    If $b=1$, sample
           $(\crs,\mathsf{td})
        \gets \mathsf{SimGen}(1^\kappa)$.
        \end{enumerate}

    \item {\bf Proof queries.}
   $\mathcal A$ is given the input
    $(\crs,\mathsf{hk})$
    and access to an oracle that answers polynomially many
    adaptively chosen queries $(x,w)$.

    On each query, the oracle returns $\bot$ if
    $|x|>n$, $|w|>m$, or $R(x,w)\ne 1$.
    Otherwise, it computes
    $\val=\mathsf{Hash}(\mathsf{hk},w)$ 
    and returns $(\val,\pi)$, where
    \[
        \pi \gets
        \begin{cases}
            \mathsf{P}(\crs,\mathsf{hk},x,w),
                & \text{if } b=0,\\[2pt]
            \mathsf{SimP}
                (\crs,\mathsf{td},\mathsf{hk},x,\val),
                & \text{if } b=1.
        \end{cases}
    \]
    Each invocation uses fresh randomness.
    The public bounds are implicit inputs to $\mathsf{SimP}$.

    \item {\bf Output.}
    Output the bit returned by $\mathcal A$.
\end{enumerate}

\noindent

\end{definition}

\begin{remark}
    The simulation trapdoor $\mathsf{td}$ is not given to
$\mathcal A$, but is given to the simulator, who receives the trapdoor, the instance
$x$ and digest $\val$, but not the witness $w$.
Thus, zero knowledge requires that the proofs reveal no
additional information beyond the instance and the
digest; it does not require the digest itself to be hiding.
\end{remark}

\begin{theorem}[Committed-witness zero-knowledge $\SNARG$s from $\LWE$]
\label{thm:SNARG}\citep{ChoudhuriJJ21,KalaiLVW23}
For every polynomial-time $\NP$ relation $R$, there
exists a (public-coin) zero-knowledge $\SNARG$ ($\ZKSNARG$) for $R$ with committed witnesses satisfying
Definitions~\ref{def:committed-witness-snarg} and~\ref{def:zk-snarg}, assuming that $\LWE$ is hard for polynomial-size adversaries.

In particular, the construction has adaptive known-witness
soundness and proof length
$\operatorname{poly}(\kappa,\log T)$.
\end{theorem}

\begin{remark}
    We note that the references in Theorem~\ref{thm:SNARG} above, construct a $\SNARG$, and do not address zero-knowledge. However, one can convert any $\SNARG$ into a $\ZKSNARG$ by using standard techniques, by wrapping the $\SNARG$ with a non-interactive zero-knowledge proof-of-knowledge (\cite{BlumFM88,DeSantisP92}). 
\end{remark}

%% file: definitions.tex
\section{Multi-agent Secure Computation: Setting and Definitions}
\label{sec:definitions}

In this section, we define our notion of
\emph{collusion-free multi-agent secure computation}.
Our definition adapts the notion of mediated
collusion-free secure computation~\citep{AKLPSV09}
to our setting, with two simplifying assumptions.

First, we assume that the inputs of all parties are
registered before the protocol begins, and that a
hash of each registered input is given to the connector.
This allows the connector to enforce that the parties
behave consistently with their registered inputs.

Second, we introduce an external party, called the
\emph{user}, who supplies an (encoded) input and
is the sole party to receive the final output, but otherwise does not
participate in the protocol. In particular, none of
the computing parties receives an output.
This avoids the usual selective-abort complication,
where a corrupted party first learns its output and
then decides whether to abort the computation. 

We will further focus on the case of semi-honest user and connector.
Nevertheless, corrupted parties may still refuse
to participate or stop responding. Such an abort
may be revealed to the user, who receives $\bot$
instead of the prescribed output. To prevent
covert communication between the computing parties,
neither the occurrence nor the timing of an abort
should be revealed to the other parties.
Our construction achieves this by running on a fixed
schedule and replacing missing or invalid messages
with dummy messages that are computationally indistinguishable from real messages.

We first formalize our definition for computations
without external actions (tools) and observations, and then
extend it to include actions and observations in \Cref{sec:collusion-free-actions}.

\subsection{The setting}\label{sec:setting}

\paragraph{The underlying multi-agent protocol.}
In our setting, we start with a multi-agent protocol~$\mathcal{F}$, which is not assumed to be secure, and our goal
is to transform it into a secure protocol $\Pi$ that
preserves its functionality.
This is somewhat less common than the traditional setting
of secure multi-party computation, where one typically
starts with a function to be computed securely.
Here, we start with an existing interactive protocol,
and our goal is to preserve its computation and communication costs while
preventing the parties from learning information
or communicating covertly.
More formally, we consider $n\geq 1$ computing parties
$P_1,\ldots,P_n$, each holding a private input~$\theta_i$, and an external party $U$,
called the \emph{user}, who supplies an input
(e.g., a prompt) $u$ and receives the final output.
We denote by $\btheta=(\theta_1,\ldots,\theta_n)$
the computing parties' inputs.

An important feature of our setting is that the
private inputs $\theta_i$ may be extremely large,
while the communication in $\mathcal{F}$ may be relatively
small. For example, each party may represent an AI
provider, such as OpenAI or Anthropic, whose private
input includes the weights of a large language model.
The parties may perform extensive local computations
using these models, while exchanging only relatively
short messages. We are particularly interested in
preserving this separation between the size of the
private inputs and the communication complexity.

We assume without loss of generality that $\mathcal{F}$
is deterministic, since any randomness used by the
parties can be included in their private inputs.
Thus, an execution of $\mathcal{F}$ on input $(u,\btheta)$
determines an output, which we denote by
$\mathcal{F}(u,\btheta)$, and which is given only to the user. 
The lengths of the parties' inputs are public. For each execution,
the prompt and protocol messages are padded, as needed, to lengths specified by the public schedule.

\begin{definition}[Multi-agent protocols]\label{def:multi-agent-protocol}
A multi-agent protocol $\mathcal F$ specifies an interactive computation
between $n$ computing parties $P_1,\ldots,P_n$ and an external user $U$.
Each party $P_i$ holds a private input $\theta_i$, and the user holds
a prompt $u$. We write $\btheta=(\theta_1,\ldots,\theta_n)$.

The protocol begins with the user sending $u$ to all parties. The
parties then communicate in synchronous rounds over point-to-point
channels. Let $h_{i,t-1}$ denote the sequence of messages that $P_i$
has received from the other parties before round $t$, where $h_{i,0}$
is empty. In round $t$, party $P_i$ applies its prescribed next-message
circuit to $(\theta_i,u,h_{i,t-1})$ and sends the resulting messages
to their designated recipients (including one to itself representing state). The next-message circuits are public.

At the end of the computation, the parties send their prescribed final
messages to the user, who computes $\mathcal F(u,\btheta)$ from $u$
and these messages. The computing parties receive no output.
\end{definition}

\subsection{Collusion-free multi-agent secure computation}
\label{sec:multi-agent-MPC-def}

In \Cref{sec:setting}, we defined an underlying multi-agent
protocol $\mathcal F$, which is not assumed to be secure.
Our goal is to transform $\mathcal F$ into a secure protocol $\Pi$
that preserves its functionality, while preventing the computing
parties from learning information or communicating covertly.
We achieve this by introducing a trusted (non-AI) program, called a
\emph{connector}, that mediates all communication between the parties.  This is the equivalent of the ``mediator'' in~\cite{ASV08}.

\paragraph{Communication network.}
Recall that the underlying protocol $\mathcal F$ consists of
parties $P_1,\ldots,P_n$ communicating in synchronous rounds
through point-to-point channels. In the secure protocol $\Pi$,
each of these communication channels is implemented through a connector
$\connector$. In each round, the connector receives the parties'
messages, processes them according to a prescribed (non-AI) algorithm,
and delivers the resulting messages to their intended recipients.

More specifically, the user $U$ sends a single initial message to the connector, which is an encoding of its input (i.e., prompt). The parties then interact through the connector,
and at the end the connector sends the final message to the user.
The user does not participate in the intervening rounds.
We assume private authenticated channels between the parties
and the connector, and a fixed schedule for processing and
delivering messages. See Figure~\ref{fig:scrambler-star}.

Each round has a public response deadline and a fixed
delivery time, with sufficient time reserved for bounded verification and
processing. The connector buffers early replies and releases messages only at
the scheduled time. Late or malformed replies trigger the prescribed failure
handling without changing subsequent delivery times.

\begin{definition}[Connector-mediated protocols]
\label{def:scrambler-mediated}
A protocol $\Pi$, mediated by a connector $\connector$,
consists of a user $U$, computing parties $P_1,\ldots,P_n$,
and the connector $\connector$, with the following structure:
\begin{itemize}
    \item The user sends an initial message encoding its input $u$ to the connector, which forwards it (possibly post-processed) to the parties.  

    \item The computing parties interact in synchronous rounds.
    Every message between computing parties is sent through the
    connector, which may modify the message before forwarding it.
    The schedule of rounds and message delivery is fixed.

    \item At the end of the interaction, the connector sends a
    message to the user, who computes the final output.
    The computing parties receive no output.
\end{itemize}
\end{definition}

\input{figure-scrambler}

\paragraph{Security guarantees.}
Intuitively, we require three properties. First, the secure protocol
should produce the same output as $\mathcal F$, unless a corrupted
party causes an abort. At the same time, each computing party
should learn nothing beyond its own input and what it already knew
before the execution, even if it behaves maliciously. In particular,
the protocol should not create a covert communication channel
between corrupted parties.
Second, we require privacy against an honest-but-curious\footnote{This is standard cryptography terminology for \textit{not} tampering with the model outputs but still possibly learning from messages (e.g., distillation).} connector.
Even though the connector sees all messages, it should
learn nothing about the user's input or the honest parties' private
inputs beyond what is revealed by its interaction with corrupted parties.
We also require privacy against an honest-but-curious user (see \Cref{remark:malicious-users} for a discussion on how to upgrade to  security against malicious users). Even when
some computing parties are malicious, the user's entire view across
polynomially many executions should be statistically simulatable from
its own inputs, its key pair, and the sequence of outputs it receives,
including all abort decisions.

\begin{remark}[Malicious users]\label{remark:malicious-users}
For simplicity, we assume that the user is honest-but-curious.
One way to enforce the user's prescribed key generation and input
encoding is to carry out these procedures by a maliciously secure
two-party computation between the user and the connector. 
\end{remark}

We formalize these guarantees using the standard real/ideal
simulation paradigm. In standard secure $\MPC$, the simulator
is given the collective inputs and outputs of a coalition of
corrupted parties. In collusion-free $\MPC$~\citep{LMS05,ASV08,AKLPSV09},
we instead require a separate simulator for each corrupted party.
Each simulator receives only that party's private input and public
information, and the simulators cannot communicate with each other.
Importantly, we require indistinguishability of the \emph{joint}
distribution of all the simulated views.

Our definition follows~\citet{AKLPSV09}, with two simplifying
assumptions. First, the parties' private inputs are registered
before the protocol begins, so the connector can enforce that
the parties behave consistently with their registered inputs.
Second, only the user receives an output, while each computing
party receives no output. In particular, a corrupted party cannot
first learn its output and then decide whether to abort based on
that output. Corrupted parties may nevertheless refuse to
participate or stop responding. Such a failure may be revealed
to the user, who receives $\bot$ instead of the prescribed output,
but its occurrence should not be revealed to the other
computing parties. Our construction achieves this using a fixed
schedule and dummy messages that are indistinguishable from the real messages.

\paragraph{Setup and registered inputs.}
We assume an honestly generated, input-independent setup
\[
(\hk,\crs)\gets\mathsf{Setup}(1^\secp),
\]
where $\hk\gets\{0,1\}^\secp$ is a hash key and $\crs$
is a common reference string. The parameters $(\hk,\crs)$
are public and are given to the computing parties,
and the connector. The setup is independent of the users'
public keys and of the parties' private inputs. In particular,
in our $\FHE$-based construction, $\crs$ contains the common
reference string for the $\ZKSNARG$.

We describe input registration for the computing
parties using a trusted procedure.
We envision this as being performed, e.g., by a LLM provider at the time of a model's release. If no such trusted registration can be obtained for a given party's input, the process can instead be performed by a secure two-party computation between this party and the connector, at additional cost.
For every party $P_i$ with private
input $\theta_i$, registration generates
\[
(s_i,r_i,\val_i)\gets
\mathsf{Register}(\hk,\crs,\theta_i),
\qquad
\val_i=\Hash(\hk,(\theta_i,s_i);r_i).
\]
Here $s_i$ is the private randomness used by $P_i$ in the compiled
protocol, and $r_i$ is the randomness used to ensure that $\val_i$
statistically hides $(\theta_i,s_i)$.
Party $P_i$ receives
$(\theta_i,s_i,r_i)$, while the connector receives only
$\val_i$. Together with appropriate proofs of correctness,
this allows the connector to verify that the party's messages
are consistent with its registered input and randomness,
without learning them.

Each user $U$ generates a key pair $(\pk_U,\sk_U)$ and registers
$\pk_U$. The registration procedure gives $\pk_U$ to the connector
and all computing parties. The user keeps $\sk_U$ private.

Since the commitments $\val_i$ are given to the
connector, they must hide the parties' registered
inputs. At the same time, they must prevent corrupted
parties from opening a commitment to a different
registered value.
Moreover, we require the hash function to support
\emph{efficient local openings}. This property is
important for obtaining $\SNARG$s under
the $\LWE$ assumption. Indeed, the $\LWE$-based $\SNARG$s
for $\NP$ that we use (\cite{KalaiLVW23}) require the witness to be committed
in advance using a hash function that supports
efficient local openings. This is particularly
important in our setting, where the registered inputs
may be extremely large compared to the communication
complexity of the underlying protocol.
We formalize these properties below.

\begin{assumption}\label{assumption:hash}
We assume that $\Hash$ has the following properties:
\begin{itemize}
\item \textbf{Statistical hiding.}
For every choice of lengths $1\leq L=L(\secp)\leq 2^\secp$
and strings $w=w_\secp\in\{0,1\}^L$, 
\[
  (\hk,\Hash(\hk,w;r)) \approx_s
  (\hk,\Hash(\hk,0^L;r')) ,
\]
where $\hk,r,r'\gets\{0,1\}^\secp$ are sampled independently.

    \item \textbf{Computational binding.}
    For every poly-size adversary $\calA$, there exists
    a negligible function~$\mu$ such that
    \[
    \Pr\left[
      \begin{array}{c}
      \calA(\hk)=((w,r),(w',r')):\\
      \Hash(\hk,w;r)=\Hash(\hk,w';r')\ \wedge\ w\neq w'
      \end{array}
    \right]\leq\mu(\secp),
    \]
    where the probability is over
    $\hk\gets\{0,1\}^\secp$.\footnote{Note that binding is required with respect to the registered
value $w$, but not necessarily with respect to the commitment
randomness $r$.
}
    
\item \textbf{Efficient local openings.}
Suppose that $\val=\Hash(\hk,w;r)$, where
$w=(w_1,\ldots,w_L)\in\{0,1\}^L$. 
We require that $|\val|\leq\poly(\secp,\log L)$, and that there exist efficient algorithms $\mathsf{Open}$
and $\mathsf{VerifyOpen}$ such that, for every
$j\in[L]$, the algorithm
\[
\rho_j\gets\mathsf{Open}(\hk,w,r,j)
\]
produces a proof that $w_j$ is the $j$-th bit
of the committed string. Namely,
\[
\mathsf{VerifyOpen}(\hk,\val,j,w_j,\rho_j)=1.
\]
The proof $\rho_j$ has length $\poly(\secp,\log L)$,
and verification takes time $\poly(\secp,\log L)$.
Moreover, no poly-size adversary can produce two
accepting openings of the same commitment at the
same position to two different values, except
with negligible probability.

\end{itemize}
\end{assumption}

It has been shown (e.g.,~\cite{HaleviM96}) that these properties can be obtained by any collision-resistant hash function.

\begin{theorem}
Assuming the existence of collision-resistant hash functions,
there exists a hash function $\Hash$ satisfying all three
properties of \Cref{assumption:hash}.
\end{theorem}

\begin{remark}
We will assume that both setup and registration take place before
the user chooses its input $u$. They may be reused across
multiple executions, possibly involving different users.
In particular, we can think of $s_i$ as a seed from which
the party derives fresh randomness for each execution.
This type of setup is natural when the parties' private inputs include AI
model weights, which may be registered once per model release.
We emphasize that registration does not guarantee that the
registered models are safe; it only prevents the parties
from changing their registered inputs during an execution.    \end{remark}
Throughout this section, we assume that the user and the
connector follow the prescribed protocol.\footnote{For a variant providing security against a malicious
user, see \Cref{remark:malicious-users}.} We nevertheless
require privacy against honest-but-curious connector and user,
who may record their entire view. An arbitrary subset of the
computing parties may be malicious. Their strategies may be
jointly chosen before the first execution, but there is no
communication between them outside the connector-mediated
channels during or between executions. 

\begin{remark}
  The previous work of \cite{AKMZ12} considers the more general setting of collusion-\emph{preserving} secure computation, where some parties may
have channels for communicating outside the protocol.  For simplicity we focus on the simpler setting where such external communication channels do not exist.

\end{remark}

\paragraph{Multiple executions.}
We consider polynomially many sequential executions with the same setup,
registered inputs $\btheta$, and user key pair. Before setup, fix a polynomial-size input-selection function
$\InputSelector$. In execution $j$, the user chooses its prompt
$u_j=\InputSelector((u_\ell,{\sf Out}_\ell)_{\ell<j})$, where the
history is empty for $j=1$.
The user receives
${\sf Out}_j=\mathcal F(u_j,\btheta)$ if the execution succeeds and
${\sf Out}_j=\bot$ if it aborts.\footnote{We reserve $\bot$ for an abort.} Corrupted parties may retain arbitrary
state across executions.

\begin{remark}[\bf User input encoding and output decoding.]\label{remark:encoding}
Recall that for each evaluation $j \in [m]$, the user sends one message at the beginning of the execution encoding its input $u_j$, and receives one message at the conclusion, which it decodes to the corresponding $j$-th output.
 For execution \(j\), write
\[
 c^{\mathsf{in}}_j\gets
 \mathsf{Encode}(\pk_U,u_j),
 \qquad
 {\sf Out}_j \gets
 \mathsf{Decode}(\sk_U,c^{\mathsf{out}}_j),
\]
for these procedures.
In particular, we will assume that $\mathsf{Decode}$ requires only the received message $c^{\sf out}_j$ and the user's secret key $\sk_U$, not any invocation-specific randomness or state used during generation of the encoded input message $c^{\sf in}_j$. This is achieved in our $\FHE$-based construction in \Cref{sec:protocol}, and will be used when extending to secure computations with actions in Section~\ref{sec:protocol-actions}.
\end{remark}

We next introduce the real and ideal execution distributions, as part of the simulation framework.

\paragraph{The real execution.}
Let $\Pi$ be a connector-aided protocol, $C\subseteq[n]$ a set of corrupted parties, and let
$H=[n]\setminus C$ denote the honest parties.
Fix a polynomially bounded number $m=m(\secp)$ of executions.
For each corrupted party $c \in C$, let $\calA_c=(\calA_{c,1},\dots,\calA_{c,m})$ be a collection of $m$ malicious poly-size algorithms, where $\calA_{c,j}$ is run during execution $j \in [m]$, and passes arbitrary state to $\calA_{c,j+1}$.\footnote{We can think of all parties as being corrupted, where for an honest party~$h$, $\calA_h$ executes the  prescribed protocol.} Fix registered inputs
$\btheta=(\theta_1,\ldots,\theta_n)$ and an input-selection procedure $\InputSelector$.\footnote{Fixing $\btheta$ and $\InputSelector$ determines the
sequence of prompts in an execution without aborts.}
The number of executions, message lengths,
and prescribed schedule are implicit public inputs to all
algorithms and simulators.
The setup, registration, and user key generation are executed
once and reused throughout all $m$ sequential executions.
Each honest party $P_h$ follows $\Pi$ on its registered input,
whereas each corrupted party $P_c$ is controlled by $\calA_c$.
The user and connector follow their prescribed algorithms.
All~$m$ executions take place, even if earlier executions abort.

For each $i\in[n]$, write
\[
\inp_i=(\hk,\crs,\pk_U,\theta_i,s_i,r_i).
\]
For each $c\in C$, let $\mathsf{View}^{\mathrm{real}}_c$
consist of $\calA_c$'s initial information and random tape,
and all messages delivered to it during the $m$ executions.
Let $\mathsf{Out}^{\mathrm{real}}_j$ denote the user's output
in execution $j$, and let
\[
\mathbf{Out}^{\mathrm{real}}
=(\mathsf{Out}^{\mathrm{real}}_1,\ldots,
  \mathsf{Out}^{\mathrm{real}}_m).
\]
We define the random variable
\[
\mathsf{REAL}^{[m]}_{\Pi,\calA_C,H}
(1^\secp,\InputSelector,\btheta)
=\bigl(\hk,\crs,\pk_U,(\val_i)_{i\in[n]},
(\mathsf{View}^{\mathrm{real}}_c)_{c\in C},
(\inp_h)_{h\in H},\mathbf{Out}^{\mathrm{real}}\bigr).
\]
Thus, the distribution records the public setup,
registered commitments, corrupted parties' accumulated views,
honest parties' inputs, and the user's output sequence.
Including all these values allows us to require security
of their joint distribution.

\paragraph{The ideal execution.}
The ideal experiment samples setup, registration, and the user key pair
as in the real experiment. Each corrupted party \(P_c\) is
represented by a local simulator \(\Sim_c[\calA_c] = (\Sim_c[\calA_{c,1}],\dots,\Sim_c[\calA_{c,m}])\), initialized only
with \(\inp_c\). 
Each simulator $\Sim_c$ is initialized once and receives neither
the user inputs nor any honest party's private input. The simulators may retain state and use private
randomness, but cannot communicate with one another.

Before execution $j$, the input-selector $\InputSelector$
chooses $u_j$ from the preceding input-output history
$(u_\ell,\mathsf{Out}^{\mathsf{ideal}}_\ell)_{\ell<j}$,
according to the same rule as in the real execution.
Each simulator $\Sim_c[\calA_{c,j}]$ submits either the registered
input \(\theta_c\) or \(\bot\). 
If none of the simulators submits $\bot$, the functionality sets
$\mathsf{Out}^{\mathsf{ideal}}_j=\mathcal F(u_j,\btheta)$.
Otherwise, it sets $\mathsf{Out}^{\mathsf{ideal}}_j=\bot$.
The outcome is delivered to the user $U$
at the prescribed time. The computing parties and their simulators
receive no output or abort notification. Subsequent executions still
occur.

Let $\mathsf{View}^{\mathrm{ideal}}_c$ denote the accumulated
view generated by $\Sim_c[\calA_c]$, write
$S_C=(\Sim_c[\calA_c])_{c\in C}$, and let
\[
\mathbf{Out}^{\mathrm{ideal}}
=(\mathsf{Out}^{\mathrm{ideal}}_1,\ldots,
  \mathsf{Out}^{\mathrm{ideal}}_m).
\]
We define
\[
\mathsf{IDEAL}^{[m]}_{\mathcal F,S_C,H}
(1^\secp,\InputSelector,\btheta)
=\bigl(\hk,\crs,\pk_U,(\val_i)_{i\in[n]},
(\mathsf{View}^{\mathrm{ideal}}_c)_{c\in C},
(\inp_h)_{h\in H},\mathbf{Out}^{\mathrm{ideal}}\bigr),
\]
where the setup, registration values, and user key pair
are sampled as in the real execution.

In the ideal execution, a corrupted party may submit either its
registered input or $\bot$. Indeed, in our construction, adaptive
known-witness soundness ensures that, except with negligible
probability, every accepted reply is consistent with the party's
registered input and randomness.

\paragraph{Security definition.}
We are now ready to define what it means for $\Pi$ to
securely realize the underlying multi-agent protocol $\mathcal F$.

\begin{definition}[Collusion-free multi-agent secure computation]
\label{def:multi-agent-mpc}
Let $\mathcal F$ be a multi-agent protocol as in
\Cref{def:multi-agent-protocol}, and let $\Pi$ be a
connector-mediated protocol with user input-encoding and output-decoding procedures $({\sf Encode},{\sf Decode})$ satisfying \Cref{remark:encoding}.
We say that $\Pi$ \emph{securely realizes $\mathcal F$}
if the following properties hold for the experiments defined above.
\begin{enumerate}
    \item \textbf{Collusion-freeness.}\label{item:coll-free}
    There exist efficient
    local simulators $\Sim_1,\ldots,\Sim_n$ such that when the connector is honest,
    for every $C\subseteq[n]$, every collection of stateful malicious
    poly-size algorithms $\calA_C=(\calA_c)_{c\in C}$,
    every polynomially bounded $m=m(\secp)$,  every polynomial-size input-selection function $\InputSelector$,
    and every polynomial-length
    $\btheta$, writing $H=[n]\setminus C$,
    \[
    \left\{\mathsf{REAL}^{[m]}_{\Pi,\calA_C,H}
      (1^\secp,\InputSelector,\btheta)\right\}_{\secp\in\mathbb N}
    \approx_c
    \left\{\mathsf{IDEAL}^{[m]}_{\mathcal F,S_C,H}
      (1^\secp,\InputSelector,\btheta)\right\}_{\secp\in\mathbb N},
    \]
    where $S_C=(\Sim_c[\calA_c])_{c\in C}$.

    Note that, due to the order of quantification, this indistinguishability holds even against distinguishers who know the inputs $\btheta$ and the user's inputs $u_1,\ldots,u_m$ that would have been selected by $\InputSelector$ in the case that an abort did not occur.

\item \textbf{Security against honest-but-curious connector.}
There exists a
$\PPT$ oracle-aided simulator $\Sim_\Phi$ such that for every
$C\subseteq[n]$, every collection of stateful malicious poly-size
algorithms $\calA_C=(\calA_c)_{c\in C}$, and every polynomially
bounded $m=m(\secp)$, the following holds:
$\Sim_\Phi$ takes as input the public parameters
$(\hk,\crs,\pk_U)$, the number of executions $m$,
the set $C\subseteq[n]$, and
the registered commitments $(\val_c)_{c\in C}$
of the corrupted parties.
It is also given oracle access to stateful executions
of the malicious parties $\calA_c$ on their
registered inputs and randomness, using only the
prescribed message interface, without resets or
access to their internal state. This oracle access is denoted by
$\mathcal{O}_c$. Each oracle is initialized once and retains its
state across all $m$ executions.
$\Sim_\Phi$ produces a simulated accumulated connector view
$\widetilde{\mathsf{View}}_\Phi$ and a sequence of abort bits
$\mathbf{b}=(b_1,\ldots,b_m)$:
\[
(\widetilde{\mathsf{View}}_\Phi,\mathbf{b})
\gets \Sim_\Phi^{(\mathcal O_c)_{c\in C}}
(m,\hk,\crs,\pk_U,C,(\val_c)_{c\in C}).
\]
We require that, for every poly-size input-selector function $\InputSelector$ and polynomial-length $\btheta$,
\[
\left\{(\mathsf{View}^{\mathrm{real}}_\Phi,
\mathbf{Out}^{\mathrm{real}})\right\}_{\secp\in\mathbb N}
\approx_c
\left\{(\widetilde{\mathsf{View}}_\Phi,
\widetilde{\mathbf{Out}})\right\}_{\secp\in\mathbb N},
\]
where $\mathsf{View}^{\mathrm{real}}_\Phi$ consists of everything
that the connector $\Phi$ observes in the real world, including
$(1^\secp,\hk,\crs,\pk_U,(\val_i)_{i\in[n]})$, its private random
tape, and all messages it sends and receives during the $m$
executions. 
Given the abort bits $\mathbf b$ produced by $\Sim_\Phi$, the
experiment computes $\widetilde{\mathbf{Out}}$ sequentially.
For each $j\in[m]$, it sets
\[
u_j=\InputSelector\bigl((u_\ell,\widetilde{\mathsf{Out}}_\ell)_{\ell<j}\bigr)
\]
and
\[
\widetilde{\mathsf{Out}}_j=
\begin{cases}
\mathcal F(u_j,\btheta) & \text{if } b_j=0,\\
\bot & \text{if } b_j=1.
\end{cases}
\]
Let $\widetilde{\mathbf{Out}}
=(\widetilde{\mathsf{Out}}_1,\ldots,\widetilde{\mathsf{Out}}_m)$.

\item \textbf{Security against an honest-but-curious user,
with abort leakage.}  
There exists a $\PPT$ simulator $\Sim_U$ such that
for every $C\subseteq[n]$, every collection of stateful malicious
poly-size algorithms $\calA_C=(\calA_c)_{c\in C}$,
every polynomially bounded $m=m(\secp)$, every polynomial-length $\btheta$, every input-selection procedure $\InputSelector$
satisfying the conditions above,
and letting $\mathbf{u}^{\sf real} = (u_1,\dots,u_m)$ be the sequence selected in the real experiment,
\begin{align*}
&\left\{
        \Bigl(
            (\mathsf{inp}_i)_{i\in[n]},\pk_U,\sk_U,\mathbf{u}^{\sf real},
            \mathbf{Out}^{\mathrm{real}},
            \View_U^{\mathsf{real}}
        \Bigr)
    \right\}_{\secp\in\mathbb N}
   \approx_s\\
&    \left\{
        \Bigl(
            (\mathsf{inp}_i)_{i\in[n]},\pk_U,\sk_U,\mathbf{u}^{\sf real},
            \mathbf{Out}^{\mathrm{real}},
            \Sim_U\bigl(
                1^\secp,\pk_U,\sk_U,\mathbf{u}^{\sf real},
                \mathbf{Out}^{\mathrm{real}}
            \bigr)
        \Bigr)
    \right\}_{\secp\in\mathbb N}.
\end{align*}
Here $\View_U^{\mathsf{real}}$ consists of the user's
initial information, its private randomness used during the
$m$ executions, and all messages it sent and received
throughout these executions.
The registered input information,
the user's key pair, and the entire input and output sequence
$\mathbf{u}^{\sf real}, \mathbf{Out}^{\mathrm{real}}$ are all sampled according to
their joint distribution in the \emph{real} experiment,
and $\Sim_U$ is then run with fresh independent randomness.

We additionally require privacy when different external
participants perform the input-encoding and output-decoding
procedures while sharing the user's key pair.\footnote{In \Cref{sec:protocol-actions}, the user encodes the initial
prompt and decodes the final output, whereas another party, called {\em the actor},
encodes environment answers and decodes queries.
}  
Namely, for any fixed, publicly specified sets $I,J\subseteq[m]$,
let $\View^{\mathsf{real}}_{I,J}$ consist of the user's key pair
and the local views of the input-encoding invocations indexed by $I$
and the output-decoding invocations indexed by $J$, including the
inputs, outputs, and private randomness of these invocations.
Then, there exists a $\PPT$ simulator $\Sim_U$
such that, for every such $I,J$, the statistical
indistinguishability requirement above holds with
$\View_U^{\mathsf{real}}$ replaced by
$\View^{\mathsf{real}}_{I,J}$ and the simulated view
replaced by
\[
\Sim_{U}\bigl(
    1^\secp,\pk_U,\sk_U,I,J,
    (u_i)_{i\in I},
    (\mathsf{Out}^{\mathsf{real}}_j)_{j\in J}
\bigr).
\]
The outcomes supplied to the simulator include $\bot$
when an invocation aborts.

\end{enumerate}
\end{definition}

\begin{remark}[Abort leakage across executions]\label{remark:abort-leakage} 
Note that in the security definition against an honest-but-curious user, the simulator is given access to the {\em actual} sequence of outputs it receives in the real world, including all real abort decisions.  This should be viewed as additional potential leakage on parties' inputs to the user: For example,
in a real execution, a corrupted party $P_c$ may retain a ciphertext it received that encodes information about an honest party's $\theta_i$, and reveal the bits of this ciphertext through its abort decisions in subsequent
executions. The user can then reconstruct the ciphertext and decrypt
it using its secret key, learning additional side information about $\theta_i$.
\end{remark}

\begin{remark}[Joint distributions]
In collusion-freeness, although each local simulator $\Sim_c$ depends only on
$\calA_c$ and its own registered input, the definition
requires indistinguishability of the joint distribution
of all the accumulated simulated views, together with the user's output sequence
and the honest parties' inputs. In particular, this
continues to protect the honest parties even if corrupted entities combine their
views after the final execution.
\end{remark}

\begin{remark}[Malicious connectors]\label{remark-mal-scrambler}
The connector is assumed to follow the prescribed
protocol for collusion-freeness. If it is malicious and
allows the parties to communicate directly, then
collusion-freeness is clearly impossible. One can nevertheless require standard $\MPC$ security with abort
even when the connector colludes with corrupted computing parties.
One approach to obtaining this stronger guarantee in our construction
is to require the connector to prove in zero knowledge that it, too,
followed its prescribed algorithm. Each honest computing party would verify such
a proof before using a message from the connector, and the user would
verify a corresponding proof before accepting the final output.
\end{remark}

%% file: figure-scrambler.tex
\begin{figure}[!t]
  \centering
  \begin{tikzpicture}[
    font=\small,
    party/.style={draw=black!55,fill=black!3,rounded corners=2pt,
                  align=center,inner sep=5pt,minimum width=1.9cm,
                  minimum height=.78cm},
    connector/.style={party,draw=blue!50!black,fill=blue!3,
                      line width=.8pt,minimum width=2.25cm,
                      minimum height=1.05cm},
    link/.style={{Stealth[length=2.1mm]}-{Stealth[length=2.1mm]},
                 draw=black!70,line width=.7pt},
    directed/.style={-{Stealth[length=2.1mm]},
                     draw=black!70,line width=.7pt}
  ]
  \node[party] (user) at (0,0) {\textbf{User}\\[-1pt]$U$};
  \node[connector] (connector) at (3.8,0)
      {\textbf{Connector}\\[-1pt]$\Phi$};
  \node[party] (p1) at (7.6,1.45) {\textbf{Party}\\[-1pt]$P_1$};
  \node[party] (p2) at (7.6,.48) {\textbf{Party}\\[-1pt]$P_2$};
  \node[font=\normalsize] at (7.6,-.31) {$\vdots$};
  \node[party] (pn) at (7.6,-1.30) {\textbf{Party}\\[-1pt]$P_n$};
  \draw[directed] ([yshift=1.7mm]user.east) --
       ([yshift=1.7mm]connector.west);
  \draw[directed] ([yshift=-1.7mm]connector.west) --
       ([yshift=-1.7mm]user.east);
  \draw[link] ([yshift=3.2mm]connector.east) -- (p1.west);
  \draw[link] ([yshift=1.1mm]connector.east) -- (p2.west);
  \draw[link] ([yshift=-3.2mm]connector.east) -- (pn.west);
  \end{tikzpicture}
  \caption{Communication in a connector-mediated protocol.
  The user sends an initial message to the connector and receives
  the final output. All communication between computing parties
  passes through the connector.}
  \label{fig:scrambler-star}
\end{figure}
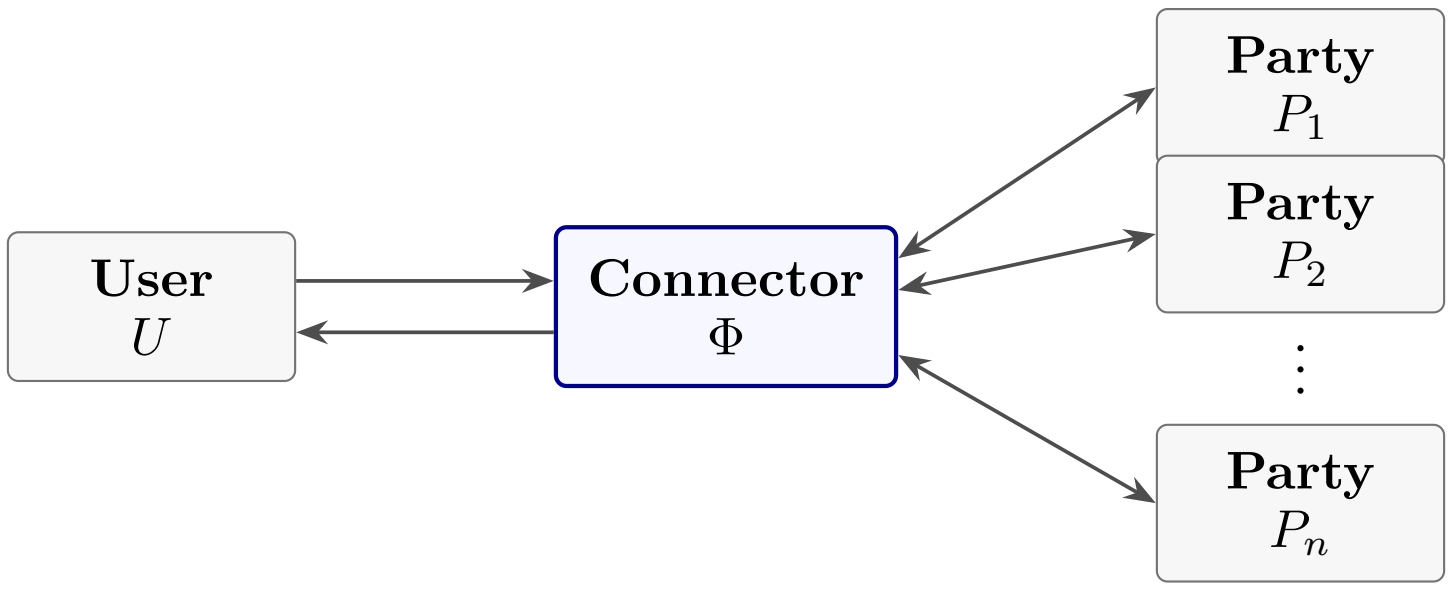

%% file: defitions-with-actions.tex
\subsection{Collusion-free multi-agent secure computation with actions}
\label{sec:collusion-free-actions}

We next extend the definition to computations in which the parties may
take actions (tools), such as writing to an external database or making a
purchase. Such actions may themselves reveal information. Our goal is
to guarantee that each computing party learns only what follows from
its initial information and its prescribed observations of these actions.
We retain the setup, input registration, and corruption model of
\Cref{sec:multi-agent-MPC-def}.

\paragraph{The computation and the world.}
An execution of $\mathcal F$ begins with the user's prompt $u$ and the
parties' registered inputs $\btheta$. The computation proceeds in $T+1$ phases. At the end of each phase
$t\in[T]$, $\mathcal F$ pauses to send a query $q_t$ to the
environment $\mathcal E$, which takes a step
\[
  (e_t,a_t,o_{U,t},o_{1,t},\ldots,o_{n,t})
  \gets \mathcal E(e_{t-1},q_t).
\]
The computation resumes on the answer $a_t$. The user receives the
observation $o_{U,t}$, and each party $P_i$ receives $o_{i,t}$,
with $\bot$ denoting an empty observation. Only $a_t$ enters the
prescribed continuation of $\mathcal F$. In particular, in a round
$r$ following pause $t$ and preceding the next pause, the next-message
circuit of $P_i$ takes as input
$(\theta_i,u,a_1,\ldots,a_t,h_{i,r-1})$, where $h_{i,r-1}$ is its
received-message history from the start of this execution, as in
\Cref{def:multi-agent-protocol}. 

We allow the query $\mathsf{idle}$, defined by
\[
  \mathcal E(e,\mathsf{idle})=(e,\bot,\ldots,\bot)
\]
for every environment state $e$. If $\mathcal F$ finishes early, it
uses $\mathsf{idle}$ for the remaining queries to the environment. The user receives the
final output at the end of the protocol. 

As before, we take $\mathcal F$ and $\mathcal E$ to be deterministic,
with any randomness of $\mathcal E$ included in its initial state
$e_0$. This state may be private and correlated with the user's
prompt and the parties' inputs. The environment and its initial state
are fixed independently of the cryptographic setup and randomness. 
The environment may use arbitrary computation 
and receives only the queries submitted to it. The queries, answers,
and observations have polynomial length.
We write $\mathcal F^{\mathcal E}(u,\btheta,e)$ for the prescribed
output of an execution starting in environment state $e$.

\paragraph{The actor $\actor$.}
In the secure protocol $\Pi$, an honest-but-curious \emph{actor}
$\actor$ carries out the interaction with $\mathcal E$.
It is given the user's key pair $(\pk_U,\sk_U)$. At pause $t$ it decodes
the query $q_t$ received from the connector, sends $q_t$ to $\mathcal E$,
and sends an encoding of the answer $a_t$ to the connector. By
\Cref{remark:encoding}, the actor can decode the query without knowing
the user's prompt or its encoding randomness.  
We use a separate actor so that the connector can mediate communication
between the computing parties without learning the queries and answers.
In our $\FHE$-based construction, the connector receives an
encryption of the user's prompt $u$. Giving it $\sk_U$ to decode the
queries would therefore allow it to decrypt $u$ as well. We give
$\sk_U$ to the actor, which receives only the encoded queries from
the connector.
See Figure~\ref{fig:actor}.

\input{figure-actor}

\paragraph{The real execution.}
Fix $C\subseteq[n]$, write $H=[n]\setminus C$, and let
$\mathcal A_C=(\mathcal A_c)_{c\in C}$ be the corrupted parties.
As in \Cref{sec:multi-agent-MPC-def}, we consider $m$ sequential
executions with one setup, registration, and user key pair. Before
each execution $j$, a poly-size input selector function $\InputSelector$ computes the prompt~$u_j$ given the
user's preceding prompts and outputs. Within each execution, at each pause, the environment
$\mathcal E$ is given a query and it supplies an answer. The environment is
initialized once with $e_0$ and retains its state across executions.
The user, connector, and actor follow their prescribed algorithms.\footnote{For a variant providing security against a malicious
user, see \Cref{remark:malicious-users}.}

An abort is permanent across the $m$ executions. If the first failure
occurs in phase $t$ of execution $j$, the actor submits $\mathsf{idle}$ 
at every remaining pause of that execution, and all
pauses of later executions. The user receives $\bot$ at the
scheduled output time of every execution $k\ge j$. All $m$ executions
follow the public message schedule. The computing parties receive no
separate abort notification.

\begin{remark}[Aborts across executions]
In \Cref{sec:multi-agent-MPC-def} (without actions), later executions were allowed to proceed after an abort. 
In that setting, the user learns the leakage of abort patterns, as captured within the security against an honest-but-curious user. 
User prompts in later executions may depend on earlier aborts through
the user's output history, but the reduction can compute each prompt
using the polynomial-size function $\InputSelector$. 

With actions, an abort also affects which queries reach $\mathcal E$, and thus the abort patterns may be revealed to all parties through their observations from the environment. 
This would create a side channel between parties. If the environment $\mathcal E$ is polynomially bounded, then one can design the protocol to ensure that this party-to-party communication still computationally hides the prompt and honest inputs $\theta_i$ (but may depend on corrupt parties' inputs $\theta_c$). However, if the environment $\mathcal E$ is not polynomially bounded, then there could even be situations where it could be leveraged to reveal information on honest $\theta_i$ values as well. For example, a corrupt party could encode a public key and an encoding that depends on honest parties' $\theta_i$ in its abort schedule. An unbounded
$\mathcal E$ could then potentially recover the plaintext and return it to a
party as an observation.
For these reasons, in the setting with actions, the first failure makes
every remaining query $\mathsf{idle}$ across all $m$ executions,
while communication continues on the public schedule.

\end{remark}

We denote by $\mathbf{Out}^{\mathrm{real}}$ the user's outputs during these $m$ executions.
Let $\boldsymbol\Gamma^{\mathrm{real}}_{\mathcal E}$ denote the
interaction with the environment over all $m$ executions, namely
\[
  \boldsymbol\Gamma^{\mathrm{real}}_{\mathcal E}
  = \bigl(q_\ell,a_\ell,o_{U,\ell},o_{1,\ell},\ldots,o_{n,\ell}\bigr)_
    {\ell\in[m]\times[T]},
\]
in chronological order. Here $q_\ell$ is the query actually submitted
to $\mathcal E$, including $\mathsf{idle}$ when prescribed. As in \Cref{sec:multi-agent-MPC-def}, we let
\[
\mathsf{REAL}^{\mathcal E,[m]}_{\Pi,\mathcal A_C,H}
       (1^\secp,\InputSelector,\btheta,e_0)=\bigl(\hk,\crs,\pk_U,(\val_i)_{i\in[n]},
      (\mathsf{View}^{\mathrm{real}}_c)_{c\in C},(\inp_h)_{h\in H},
      \mathbf{Out}^{\mathrm{real}},\boldsymbol\Gamma^{\mathrm{real}}_{\mathcal E}\bigr).
\]
Each corrupted party's accumulated view includes its own observations. This extends the real-world distribution from \Cref{sec:multi-agent-MPC-def} by including the parties' observations of actions.

\paragraph{The ideal execution.}
In the ideal world, a trusted party runs $\mathcal F$ and interacts
directly with the environment~$\mathcal E$. Setup and registration
are as in the real execution, and $\mathcal E$ is initialized once
with $e_0$. Each corrupted party $P_c$ is represented by a local
simulator $\Sim_c[\mathcal A_c]$, initialized once with $\inp_c$,
which may retain state across all $m$ executions.

At the start of execution $j$, the user applies $\InputSelector$ to
its preceding prompts and ideal outputs and sends the resulting
prompt $u_j$ to the trusted party. Each simulator $\Sim_c[\mathcal A_c]$
submits either its registered input $\theta_c$ or $\bot$. The trusted
party keeps a single failure flag, initialized to $0$ before the first
execution. A submission of $\bot$, either at the start of an execution
or during a phase, sets the flag to $1$. Once set, the
flag remains $1$ through the end of execution $m$.

\begin{itemize}
\item In the beginning of each phase $t\in[T+1]$, 
each $\Sim_c[\mathcal A_c]$ sends $b_{c,t}\in\{1,\bot\}$ to the
trusted party.
It does so using its local information and the observations delivered
to it so far. A missing or invalid submission is treated as $\bot$.

\item 
At phase $t\in[T]$, the trusted party sends $\mathcal E$ the query
prescribed by $\mathcal F$ on $(u_j,\btheta)$ and the preceding
answers if the flag is $0$, and sends $\mathsf{idle}$ otherwise. The environment returns $a_t$ to the
trusted party and delivers $o_{U,t}$ to the user, $o_{h,t}$ to each
honest party $P_h$, and $o_{c,t}$ to each simulator
$\Sim_c[\mathcal A_c]$. These observations are delivered before the
next phase. 
If the flag is $0$, the trusted party
resumes $\mathcal F$ on $a_t$.

\item After the submissions in phase $T+1$, the trusted party gives
the user the prescribed final output if the flag is $0$, and $\bot$
otherwise. The computing parties and their simulators receive
no additional output or abort notification.
\end{itemize}
Let $\mathsf{View}^{\mathrm{ideal}}_c$ denote the accumulated view
generated by $\Sim_c[\mathcal A_c]$, and write
$S_C=(\Sim_c[\mathcal A_c])_{c\in C}$. Let
\[
 \mathbf{Out}^{\mathrm{ideal}}
 =(\mathsf{Out}^{\mathrm{ideal}}_1,\ldots,
   \mathsf{Out}^{\mathrm{ideal}}_m)
\]
be the user's ideal outputs, and let
$\boldsymbol\Gamma^{\mathrm{ideal}}_{\mathcal E}$ record the queries,
answers, and observations in the ideal execution.
We define
\[
 \mathsf{IDEAL}^{\mathcal E,[m]}_{\mathcal F,S_C,H}
       (1^\secp,\InputSelector,\btheta,e_0)=\bigl(\hk,\crs,\pk_U,(\val_i)_{i\in[n]},
      (\mathsf{View}^{\mathrm{ideal}}_c)_{c\in C},(\inp_h)_{h\in H},
      \mathbf{Out}^{\mathrm{ideal}},
      \boldsymbol\Gamma^{\mathrm{ideal}}_{\mathcal E}\bigr),
\]
where the setup, registration values, and user key pair are sampled
as in the real execution.  This mirrors the $\mathsf{IDEAL}$ distribution from \Cref{sec:multi-agent-MPC-def}, where the views of the parties include their observations from actions to the environment.

\begin{definition}[Collusion-free multi-agent secure computation with actions]
\label{def:collusion-free-actions}
Let $\mathcal F$ be a multi-agent protocol with actions as above,
and let $\Pi$ be a protocol mediated by a connector $\connector$ and
an actor $\actor$, with input-encoding and output-decoding procedures
satisfying \Cref{remark:encoding}. We say that $\Pi$
\emph{securely realizes $\mathcal F$ with actions} if the following
properties hold for the experiments defined above.
\begin{enumerate}
\item \textbf{Collusion-freeness.}
There exist efficient local simulators $\Sim_1,\ldots,\Sim_n$ such
that, when the connector and actor are honest,
for every $C\subseteq[n]$, every collection of stateful malicious
poly-size algorithms $\mathcal A_C=(\mathcal A_c)_{c\in C}$, every
polynomially bounded $m=m(\secp)$, every polynomial-size input-selection
function $\InputSelector$, every environment $\mathcal E$ as above,
every polynomial-length $\btheta$, and every initial state $e_0$,
letting
$H=[n]\setminus C$,
\[
\bigl\{\mathsf{REAL}^{\mathcal E,[m]}_{\Pi,\mathcal A_C,H}
 (1^\secp,\InputSelector,\btheta,e_0)\bigr\}_{\secp\in\mathbb N}\approx_c
 \bigl\{\mathsf{IDEAL}^{\mathcal E,[m]}_{\mathcal F,S_C,H}
 (1^\secp,\InputSelector,\btheta,e_0)\bigr\}_{\secp\in\mathbb N},
\]
where $S_C=(\Sim_c[\mathcal A_c])_{c\in C}$.

\item \textbf{Security against an honest-but-curious connector.}
There exists a $\PPT$ oracle-aided simulator $\Sim_\Phi$ such that
for every $C\subseteq[n]$, every collection of stateful malicious
poly-size algorithms $\mathcal A_C=(\mathcal A_c)_{c\in C}$, and
every polynomially bounded $m=m(\secp)$, the following holds.
The simulator~$\Sim_\Phi$ takes as input $(\hk,\crs,\pk_U)$, the number of
executions $m$, the corrupted set $C$, and the registered commitments
$(\val_c)_{c\in C}$. It is also given oracle access to each
$\mathcal A_c$ running on its registered input and randomness.
Each oracle $\mathcal O_c$ is initialized once and retains its state
across all phases and executions. The simulator interacts with each
oracle through the prescribed message interface, without resets or
access to its internal state. For every execution~$j$, at the beginning of each phase $t\in[T+1]$,
$\Sim_\Phi$ submits the participation decisions $(b_{c,t})_{c\in C}$
to 
the trusted party, indicating whether the malicious $\calA$ would like to continue or abort.  If there exists $c\in C$ such that $b_{c,t}=\bot$, the trusted party sets the flag to~$1$, and is kept at~$1$ from that point on, across all $m$ executions. At each pause, the environment delivers
$o_{c,t}$ directly to $\mathcal O_c$. The simulator receives no query, answer, or observation from the trusted party. 

We denote by $\widetilde{\mathbf{Out}}$
the final outputs delivered to the user in this experiment and
$\widetilde{\mathsf{View}}_\Phi$ for the accumulated view produced
by $\Sim_\Phi$. The real connector view includes its private randomness
and all messages it sends and receives. 
We require that for every polynomial-size input-selection function
$\InputSelector$, every environment $\mathcal E$ as above, 
every
polynomial-length $\btheta$, and every initial state $e_0$,
\[
 \left\{\bigl(\mathsf{View}^{\mathrm{real}}_\Phi,
              \mathbf{Out}^{\mathrm{real}}\bigr)\right\}_{\secp\in\mathbb N}
 \approx_c
 \left\{\bigl(\widetilde{\mathsf{View}}_\Phi,
              \widetilde{\mathbf{Out}}\bigr)\right\}_{\secp\in\mathbb N}.
\]

\item \textbf{Security against an honest-but-curious actor.}
There exists a $\PPT$ simulator $\Sim_\actor$ such that for every
$C\subseteq[n]$, every collection of stateful malicious poly-size
algorithms $\mathcal A_C=(\mathcal A_c)_{c\in C}$, every polynomially
bounded $m=m(\secp)$, every polynomial-size input-selection function
$\InputSelector$, every environment $\mathcal E$ as above, 
every
polynomial-length $\btheta$, and every initial state $e_0$, the following holds.
Let $\mathbf u^{\mathrm{real}}$ be the actual sequence of prompts,
and let
\[
 Z^{\mathrm{real}}=
 \bigl((\inp_i)_{i\in[n]},\pk_U,\sk_U,\mathbf u^{\mathrm{real}},
       \mathbf{Out}^{\mathrm{real}},
       \boldsymbol\Gamma^{\mathrm{real}}_{\mathcal E}\bigr).
\]
The actor's leakage is the sequence of queries it submits and answers
it receives, denoted by 
$L_\actor^{\mathrm{real}}=(q_\ell,a_\ell)_{\ell\in[m]\times[T]}$.
We require that 
\[
\left\{\bigl(Z^{\mathrm{real}},\View_\actor^{\mathrm{real}}\bigr)
     \right\}_{\secp\in\mathbb N}\approx_s
 \left\{\bigl(Z^{\mathrm{real}},
       \Sim_\actor(\pk_U,\sk_U,L_\actor^{\mathrm{real}})\bigr)
       \right\}_{\secp\in\mathbb N}.
\]
Here $\View_\actor^{\mathrm{real}}$ is the actor's complete view,
including its shared key pair, its private randomness, and all messages
it sends and receives across the $m$ executions.

\item \textbf{Security against an honest-but-curious user, with abort leakage.}

There exists a $\PPT$ simulator $\Sim_U$ such that for every
$C\subseteq[n]$, every collection of stateful malicious poly-size
algorithms $\mathcal A_C=(\mathcal A_c)_{c\in C}$, every polynomially
bounded $m=m(\secp)$, every polynomial-size input-selection function
$\InputSelector$, every environment $\mathcal E$ as above, 
every
polynomial-length $\btheta$, and every initial state $e_0$, the following holds.
Let  $L_U^{\mathrm{real}}=
((o_{U,\ell})_{\ell\in[m]\times[T]},\mathbf{Out}^{\mathrm{real}})$
be the user's actual observations and final outputs. 
We require that
\[
\left\{\bigl(Z^{\mathrm{real}},\View_U^{\mathrm{real}}\bigr)
       \right\}_{\secp\in\mathbb N}\approx_s
 \left\{\bigl(Z^{\mathrm{real}},
       \Sim_U(\pk_U,\sk_U,\mathbf u^{\mathrm{real}},
                    L_U^{\mathrm{real}})\bigr)
       \right\}_{\secp\in\mathbb N}.
\]
The user's view includes its initial information, private randomness,
and all messages and observations it sends or receives across the $m$
executions. In both statistical comparisons, the quantities on the
right are sampled jointly in the real experiment and the simulator
uses fresh independent randomness.
\end{enumerate}
\end{definition}

\begin{remark} [Statistical indistinguishability of abort pattern]
For fixed $\btheta$, $\InputSelector$, $\mathcal E$, and $e_0$,
the user's ideal output sequence has at most $m+1$ possible values,
one for each possible first failed execution and one for the case
of no failure. A polynomial-size distinguisher can test membership
in any subset of these values by hardwiring the subset. Thus Item~1, while guaranteeing only computational indistinguishability of real and ideal distributions, in fact 
implies {\em statistical} indistinguishability of the real and ideal output sequences for fixed choices of $\btheta,\InputSelector,\mathcal E, e_0$. 
\end{remark}

\begin{remark}[Information revealed by actions]
The definition permits information revealed by the prescribed
observations, including observable consequences of an abort. For
example, a party may observe that a purchase was made, or that a later
purchase did not occur. The actor may likewise draw inferences from
the queries it submits, including idle queries. The guarantee is that
the cryptographic interaction reveals no additional information.
\end{remark}

%% file: figure-actor.tex
\begin{figure}[t]
\centering
\begin{tikzpicture}[
  font=\small,
  party/.style={
    draw=black!55,
    fill=black!3,
    rounded corners=2pt,
    align=center,
    inner sep=5pt,
    minimum width=1.9cm,
    minimum height=.78cm
  },
  connector/.style={
    party,
    draw=blue!50!black,
    fill=blue!3,
    line width=.8pt,
    minimum width=2.25cm,
    minimum height=1.05cm
  },
  actor/.style={
    connector,
    minimum height=.92cm
  },
  environment/.style={
    party,
    minimum width=10.6cm,
    minimum height=.82cm
  },
  link/.style={
    {Stealth[length=2.1mm]}-{Stealth[length=2.1mm]},
    draw=black!70,
    line width=.7pt
  },
  directed/.style={
    -{Stealth[length=2.1mm]},
    draw=black!70,
    line width=.7pt
  },
  observation/.style={
    directed,
    dash pattern=on 3pt off 2.4pt,
    line cap=round,
    draw=black!55,
    line width=.65pt
  }
]

\node[party] (user) at (0,0)
  {\textbf{User}\\[-1pt]$U$};

\node[connector] (connector) at (3.8,0)
  {\textbf{Connector}\\[-1pt]$\Phi$};

\node[party] (p1) at (7.6,1.45)
  {\textbf{Party}\\[-1pt]$P_1$};
\node[party] (p2) at (7.6,.48)
  {\textbf{Party}\\[-1pt]$P_2$};
\node[font=\normalsize] at (7.6,-.31) {$\vdots$};
\node[party] (pn) at (7.6,-1.30)
  {\textbf{Party}\\[-1pt]$P_n$};

\node[actor] (actor) at (3.8,1.75)
  {\textbf{Actor}\\[-1pt]$\Psi$};

\node[environment] (environment) at (3.8,3.35)
  {\textbf{Environment} $\mathcal{E}$};

\draw[directed] ([yshift=1.7mm]user.east) --
  ([yshift=1.7mm]connector.west);
\draw[directed] ([yshift=-1.7mm]connector.west) --
  ([yshift=-1.7mm]user.east);
\draw[link] ([yshift=3.2mm]connector.east) -- (p1.west);
\draw[link] ([yshift=1.1mm]connector.east) -- (p2.west);
\draw[link] ([yshift=-3.2mm]connector.east) -- (pn.west);

\draw[link] (connector.north) -- (actor.south);

\draw[directed] ([xshift=-2.1mm]actor.north) --
  node[midway,left=2pt] {$q_t$}
  ([xshift=-2.1mm]environment.south);
\draw[directed] ([xshift=2.1mm]environment.south) --
  node[midway,right=2pt] {$a_t$}
  ([xshift=2.1mm]actor.north);

\coordinate (obsU) at
  ($(environment.south west)!0.14!(environment.south east)$);
\coordinate (obsOne) at
  ($(environment.south west)!0.78!(environment.south east)$);
\coordinate (obsTwo) at
  ($(environment.south west)!0.86!(environment.south east)$);
\coordinate (obsN) at
  ($(environment.south west)!0.94!(environment.south east)$);

\draw[observation]
  (obsU)
  .. controls +(-.65,-.75) and ([xshift=-6.5mm,yshift=5.5mm]user.north) ..
  node[pos=.52,left=2pt,fill=white,inner sep=1pt] {$o_{U,t}$}
  (user.north);
\draw[observation]
  (obsOne)
  .. controls ($(obsOne)+(1.80,-.30)$)
       and ($(p1.east)+(.90,0)$) ..
  node[pos=.30,left=2.5pt,fill=white,
       inner xsep=1.2pt,inner ysep=.8pt,font=\normalsize] {$o_{1,t}$}
  (p1.east);
\draw[observation]
  (obsTwo)
  .. controls ($(obsTwo)+(1.60,-.40)$)
       and ($(p2.east)+(1.20,0)$) ..
  node[pos=.58,below=7pt,fill=white,
       inner xsep=1.2pt,inner ysep=.8pt,font=\normalsize] {$o_{2,t}$}
  (p2.east);
\draw[observation]
  (obsN)
  .. controls ($(obsN)+(1.35,-.60)$)
       and ($(pn.east)+(1.60,0)$) ..
  node[pos=.55,right=3pt,fill=white,
       inner xsep=1.5pt,inner ysep=.8pt,font=\normalsize] {$o_{n,t}$}
  (pn.east);

\end{tikzpicture}
  \caption{Communication structure through the connector $\Phi$, actor $\actor$, and environment $\mathcal{E}$. The actor $\actor$ communicates directly with the connector $\connector$ and executes all protocol-determined queries $q_t$ to the environment $\mathcal{E}$, for each time step $t$. For each such action, $\actor$ receives back the answer $a_t$, and each party receives its corresponding observation $o_{U,t}, o_{1,t},\dots,o_{n,t}$.
  }
  \label{fig:actor}
\end{figure}
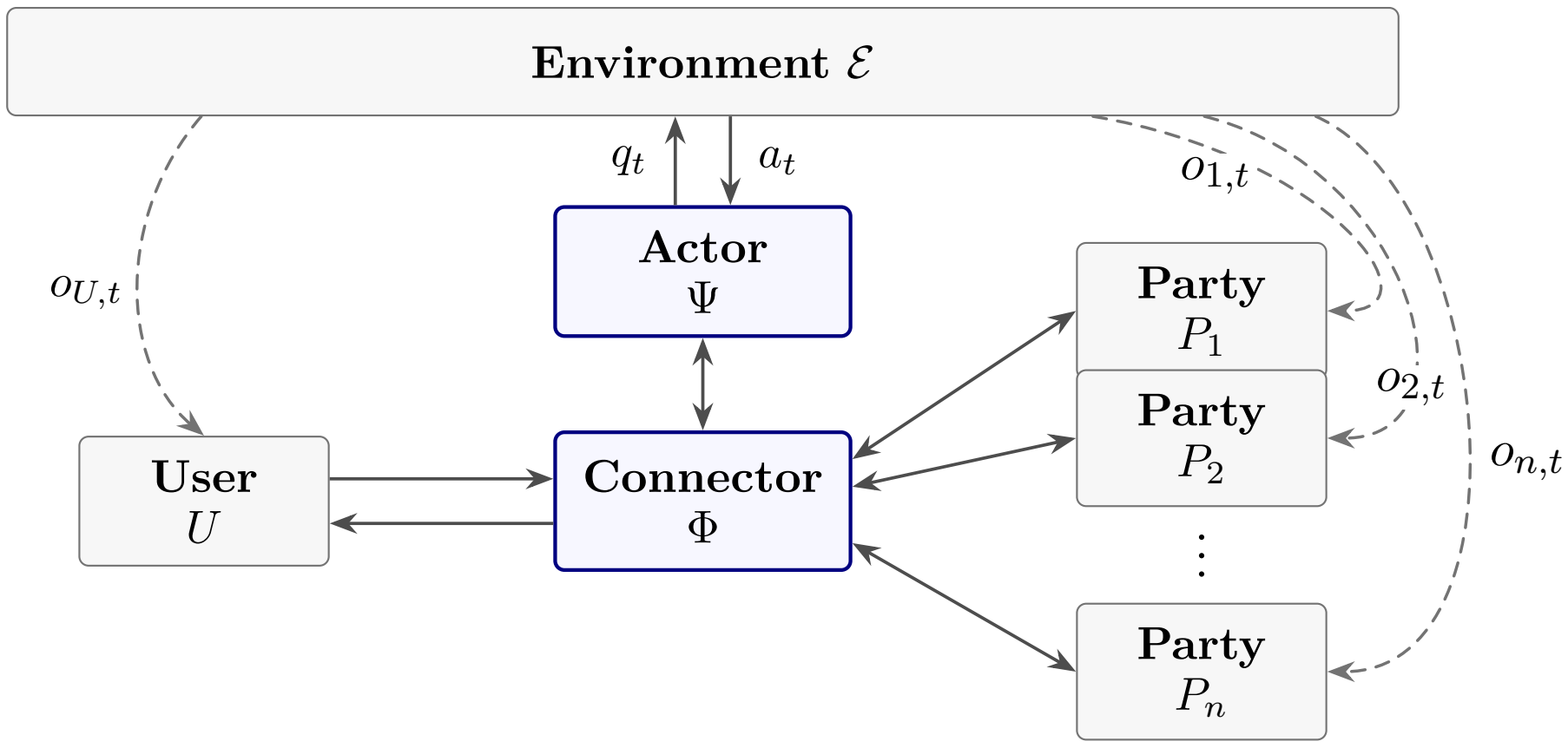

%% file: FHE-construction.tex
\section{Securing Protocols Without Actions}
\label{sec:secure-protocol-no-actions}

In this section, we show how to secure any multi-agent protocol
without external actions.  Namely we show how to convert any prescribed multi-agent protocol into one that  achieves \Cref{def:multi-agent-mpc}.

\paragraph{High-level overview of the protocol.} The user $U$ encrypts its input (the prompt), and the
parties carry out the prescribed computation on encrypted data, using fully homomorphic encryption ($\FHE$). At each
step, each party sends the connector an evaluated ciphertext
and a zero-knowledge succinct argument ($\ZKSNARG$; Section~\ref{sec:SNARG}) that the ciphertext was computed correctly with respect to its registered input. The
connector verifies each proof, rerandomizes the corresponding ciphertext, and sends
only the rerandomized ciphertext to the designated party.

We use $\FHE$ that is both circuit private and rerandomizable. Circuit
privacy will protect an honest party's input $\theta_i$ from the (honest-but-curious) connector, which
sees the evaluated ciphertext, where the function evaluated depends on $\theta_i$.
Adaptive known-witness soundness ensures that each accepted ciphertext
is the prescribed evaluation on the party's registered input and randomness.
Zero knowledge hides the witness used to prove this.
The connector then rerandomizes the ciphertext
using fresh private randomness, which ensures that the resulting ciphertext is statistically
close to a fresh canonical sample, even given the sender's
evaluation randomness and original ciphertext. This property
allows the parties' views to be simulated independently and
hides whether a delivered ciphertext comes from an accepted
evaluation or from the dummy traffic used after a failure.

We assume that the user $U$ and connector $\connector$ are honest-but-curious. Any subset of the parties $P_i$ may be malicious, and the user alone
holds the $\FHE$ decryption key $\sk_U$.

All the parties and the connector receive  $(\hk,\crs)\gets\mathsf{Setup}(1^\secp)$  where $\crs$ is the common reference string corresponding to the  $\ZKSNARG$.  The connector also receives $\val_i=\Hash(\hk,(\theta_i,s_i);r_i)$ for every $i\in[n]$, where $\theta_i$ is the input of $P_i$, $s_i$ is the private randomness registered for $P_i$'s homomorphic evaluations,\footnote{Randomness is needed in order to achieve circuit privacy.} and $r_i$ is randomness that ensures that the hash value $\val_i$ does not leak any information about  $(\theta_i,s_i)$.  Party $P_i$ is given $(\theta_i,s_i,r_i)$.

\subsection{The protocol}\label{sec:protocol}

Before describing the secure protocol, let us first specify the underlying (insecure) protocol.

\paragraph{The prescribed computation.}
We use the syntax of \Cref{def:multi-agent-protocol}. Fix a common
padded schedule for all $m$ executions. We denote the number of rounds by~$T$. In each round $t<T$, party $P_i$ sends one message
to each other party, with dummy messages in unused slots. In round $T$
it sends its prescribed final message to the user. All lengths are
padded according to the public schedule. 

Let $h_{i,t-1}$ be the sequence of messages received by $P_i$ from
the other computing parties before round $t$ of this execution. In
particular, $h_{i,0}$ is empty. With $\theta_i$ fixed, let
$C_{i,t,\theta_i}$ denote the circuit obtained by hardwiring $\theta_i$
in $P_i$'s public next-message circuit. Its input is $(u,h_{i,t-1})$.
Its output is the tuple of messages $P_i$ sends in round $t$, in the
order specified by the public schedule. In round $T$ this tuple
consists of a single message.
Let $\mathsf{Out}$ denote the user's public circuit that computes
$\mathcal F(u,\btheta)$ from $u$ and the $n$ final messages.
We reserve $\bot$ for an abort.

We next show how to compile the protocol above into a secure protocol.

\subsubsection{The Secure Protocol}\label{subsec:secure-protocol-no-actions}

\paragraph{Ingredients.}
The protocol uses the following ingredients:
\begin{itemize}
    \item A rerandomizable circuit-private $\FHE$ scheme (\Cref{thm:FHE}).
    \item A committed-witness $\ZKSNARG$ for $\NP$ (\Cref{thm:SNARG}).
    \item A randomized hash function $\Hash$ satisfying Assumption~\ref{assumption:hash}.
\end{itemize}

\paragraph{Setup.}  The following is done in the setup stage before the protocol begins. $\mathsf{Setup}(1^\secp)$ is defined as follows:
\begin{enumerate}
    \item Sample a hash-key $\hk\gets \{0,1\}^\secp$.
    \item  Generate $\crs\gets\ZKSNARG.\Gen(1^\secp)$.
    \item Output $(\hk,\crs)$.
\end{enumerate}
\paragraph{Input registration.}

\begin{enumerate}

\item For each party $P_i$ with input~$\theta_i$, run
$(s_i,r_i,\val_i)\gets\mathsf{Register}(\hk,\crs,\theta_i)$.
Registration samples $s_i=(s_{i,j,t})_{j\in[m],\,t\in[T]}$,
where each $s_{i,j,t}$ is an independent uniform string of the
length needed for $P_i$'s homomorphic evaluations in round~$t$
of execution~$j$.\footnote{Alternatively, $s_i$ can be a seed for a pseudorandom function, from which $P_i$ derives each round tape by evaluating the
PRF on $(j,t,1),(j,t,2),\ldots$ until it has enough bits.}
It independently samples $r_i\gets\{0,1\}^\secp$ and sets
$\val_i=\Hash(\hk,(\theta_i,s_i);r_i)$.

\item Each user $U$ samples a pair $(\pk,\sk)\gets\FHE.\Gen(1^\secp,1^{2T+2})$.
\end{enumerate}

\begin{remark}
The $\FHE$ key pair is generated with a hop bound of $2T+2$:
initialization uses one rerandomization,
each round uses one evaluation and one rerandomization,
and the final evaluation of $\mathsf{Out}$ uses one
additional hop.
For the leveled scheme, key generation also receives
a public bound $1^D$ on the total homomorphic
evaluation depth, including the depth consumed
by rerandomization.
We suppress this additional parameter in the notation.

All $m$ executions use the same key pair. Since each execution starts
with a fresh encryption of its prompt, the hop and depth bounds at
key generation need only cover the longest single execution.

\end{remark}

Each party $P_i$ is initialized with
$\mathsf{inp}_i=(\hk,\crs,\pk_U,\theta_i,s_i,r_i)$.
The connector is initialized with $(\hk,\crs,\pk_U,(\val_i)_{i\in[n]})$.
The user is initialized with its key pair $(\pk_U,\sk_U)$.

\paragraph{Execution.}
For the execution below, fix a user $U$ and write
$(\pk,\sk)=(\pk_U,\sk_U)$.
All communication is through private authenticated channels between each party to
the connector, according to a fixed public schedule.
The current round number is known to the parties and the connector. Ciphertext levels are determined by the public schedule
and are omitted from transmitted messages. We retain
them in the notation for calls to the $\FHE$ algorithms;
each receiver reconstructs the required level locally.

In what follows, we describe execution $j$ and write $u=u_j$. We denote by $\bot$ the fixed padded abort message, which
the user can distinguish from any successful output encoding.

\begin{enumerate}
\item \textbf{Initialization.}
The user $U$ samples
\[
    (\ct_{0},0)
    \gets
    \FHE.\Enc(\pk,u)
\]
and sends $\ct_{0}$ to the connector.
For every computing party $i\in[n]$, the connector computes
\[
    (\ct_{i,0},1)
    \gets
    \FHE.\Rerand\bigl(\pk,(\ct_{0},0)\bigr),
\]
using fresh independent randomness.
It stores $\ct_{i,0}$ and sends it to $P_i$.
The connector initializes a private failure flag to zero.

\item \textbf{Round $t\in[T]$.}

Let $X_{i,t}$ denote the tuple consisting of $\ct_{i,0}$ followed by
the ciphertexts delivered to $P_i$ in rounds $1,\ldots,t-1$ of this
execution, in the prescribed order. At $t=1$ it consists only of
$\ct_{i,0}$. By the tuple convention in
\Cref{def:multi-hop-fhe}, its level is the maximum component level,
namely $2t-1$. Both $P_i$ and the connector form $X_{i,t}$ locally.

At the beginning of round~$t$, the connector samples a fresh independent
uniform mask $k_{i,t}$ of the same length as $s_{i,j,t}$ and sends
it to $P_i$, including after a failure. The evaluation coins for
this round round are $s_{i,j,t}\oplus k_{i,t}$.

\begin{remark}
Since the connector samples $k_{i,t}$ after $X_{i,t}$ is fixed,
the evaluation coins $s_{i,j,t}\oplus k_{i,t}$ are uniform even
given the registered tapes and the preceding history.
\end{remark}

    Each party $P_i$ does the following:
    \begin{enumerate}

\item Homomorphic evaluation: Compute the tuple of outgoing ciphertexts
\begin{equation}\label{eq:sec5-outgoing-ciphertexts}
 (\widehat{\ct}_{i,t},2t)=
 \FHE.\Eval\bigl(\pk,C_{i,t,\theta_i},
              (X_{i,t},2t-1);s_{i,j,t}\oplus k_{i,t}\bigr).
\end{equation}
Here and below, when a circuit outputs a tuple of messages, we evaluate
the circuit for each output message separately on the same encrypted
input, using the corresponding block of coins. Thus
$\widehat{\ct}_{i,t}$ contains one ciphertext per message.

        \item Setting the $\NP$ relation $R$: Let
\begin{equation}\label{eq:yit}
 y_{i,t}=(\pk,\hk,j,i,t,\val_i,X_{i,t},k_{i,t},\widehat{\ct}_{i,t}).
\end{equation}

        We use the following $\NP$ relation $R$.
        \begin{definition}
            We say that $(\theta_i,s_i,r_i)$ is a valid witness
            for $y_{i,t}$ under the relation $R$ if and only if
            \[
                \val_i=\Hash(\hk,(\theta_i,s_i);r_i)
            \]
            and the tuple $\widehat{\ct}_{i,t}$ satisfies
            \eqref{eq:sec5-outgoing-ciphertexts}, where 
            $s_{i,j,t}$ is derived from $s_i$.

        \end{definition}

        \item $\ZKSNARG$ for correct evaluation (the relation $R$): Generate a $\ZKSNARG$ for the above relation, asserting correct computation within this round. Namely, compute
        \[
            \pi_{i,t}\gets
            \mathsf{P}\bigl(
                \crs,\hk,y_{i,t},
                (\theta_i,s_i,r_i)
            \bigr)
        \]
        for the relation $R$.
        \item Send
        $(\widehat{\ct}_{i,t},\pi_{i,t})$ to the connector.
    \end{enumerate}

    At the end of round $t$, the connector does the following:
    \begin{enumerate}
        \item Verify $\ZKSNARG$s: If the failure flag is zero, collect the replies
        $(\widehat{\ct}_{i,t},\pi_{i,t})$ from all parties,
        check that each reply is well-formed and that
        \[
            \mathsf{V}\bigl(
                \crs,\hk,y_{i,t},\val_i,\pi_{i,t}
            \bigr)=1
            \qquad\text{for every }i\in[n].
        \]
The connector forms $y_{i,t}$ using its own $X_{i,t}$, the mask
$k_{i,t}$ it sent to $P_i$, the registered $\val_i$, and the received
$\widehat{\ct}_{i,t}$. A missing or malformed reply, or a failed
verification, sets the failure flag to one.

\item Rerandomize $\FHE$ ciphertexts: If the failure flag is zero, rerandomize each ciphertext in
each outgoing tuple independently. If the flag is one, sample an
independent ciphertext from $\mathcal D_{2t+1}(\pk,0^\ell)$ for
each scheduled message of public length $\ell$, as in
\Cref{def:multi-hop-fhe}. In either case the resulting ciphertexts
have level $2t+1$.

If $t<T$, forward each ciphertext to the party designated by
the schedule. The connector and that party both append the ciphertext
to their copy of the party's history. If $t=T$, the connector keeps
the $n$ final ciphertexts for the output step.

    \end{enumerate}
All parties continue through the remaining rounds.
        The connector gives them no verification result or
        failure notification.
    \item \textbf{Output.}

If the flag is zero, let $X_{\mathsf{out}}$ consist of the stored
prompt ciphertext $\ct_{1,0}$ and the $n$ final ciphertexts
in party order. Compute
\[
 (\ct_{\mathsf{out}},2T+2)\gets
     \FHE.\Eval\bigl(\pk,\mathsf{Out},(X_{\mathsf{out}},2T+1)\bigr)
\]
using fresh randomness, and send $\ct_{\mathsf{out}}$ only to the
user. The user decrypts it at level $2T+2$. On failure, send
$\bot$ to the user at the same scheduled time. In the notation of
\Cref{remark:encoding}, $\mathsf{Encode}$ is the encryption function, and
$\mathsf{Decode}$ is the decryption function, which on input $\bot$ returns $\bot$.

    Each party has empty output, as in the functionality.
\end{enumerate}

The next execution starts with an empty received-message history for
each party and a new failure flag, which is initialized to zero. The user applies $\InputSelector$
to its actual preceding prompts and outputs, including any aborts.
Corrupted parties may retain their entire views.

\subsection{Analysis}\label{sec:FHE-analysis}

\begin{theorem}\label{thm:FHE-security}
The compiler presented in \Cref{sec:protocol} securely realizes every
multi-agent protocol of \Cref{def:multi-agent-protocol} according to
\Cref{def:multi-agent-mpc}, for polynomially many sequential executions
with the same setup, registration, and user key pair. We assume that
the user and connector are honest-but-curious and that the following hold.

\begin{itemize}
    \item The underlying $\FHE$ scheme is multi-hop rerandomizable statistically circuit-private, as defined in Definition~\ref{def:multi-hop-fhe}.
\item The underlying
$\ZKSNARG$ scheme is a zero-knowledge $\SNARG$ with committed witnesses
as defined in Section~\ref{sec:SNARG}.  We assume that this $\ZKSNARG$ has adaptive completeness.\footnote{Perfect completeness suffices.
}

\item
The underlying hash function, $\Hash$, satisfies Assumption~\ref{assumption:hash}.
\end{itemize}

\end{theorem}

\begin{proof}
Fix $C\subseteq[n]$, let $H=[n]\setminus C$, and fix
stateful adversaries $\{\mathcal A_C\}_{c\in C}$, a polynomial-size
selector $\InputSelector$, and registered inputs $\btheta$.
We denote by $y_{i,t}$ the statement of $P_i$ in round $t$.

\paragraph{Consistency with the original computation.}

We first prove the following lemma.

\begin{lemma}\label{lemma:correctness}
Except with negligible probability, in every execution $j$ the user
receives $\mathcal F(u_j,\btheta)$ if the failure flag is zero and
$\bot$ otherwise. If all parties are honest, all $m$ executions
succeed except with negligible probability.

\end{lemma}

\paragraph{Proof of Lemma~\ref{lemma:correctness}.}

By adaptive known-witness soundness (\Cref{def:committed-witness-snarg}),
except with negligible probability, every accepted reply satisfies~\Cref{eq:sec5-outgoing-ciphertexts} for the
party's registered input and tape. Since the connector samples a fresh
uniform $k_{i,t}$ after $X_{i,t}$ is fixed, the evaluation coins
$s_{i,j,t}\oplus k_{i,t}$ are uniform even given the registered tapes
and the preceding history.

Initially, each party receives an encryption of $u_j$. In each
successful round, the connector rerandomizes the outgoing
ciphertexts and routes them to their recipients. By multi-hop correctness
(\Cref{def:multi-hop-fhe}) and induction on the rounds, except with
negligible probability each party thus receives encryptions of its
prescribed messages. If the failure flag stays zero, evaluating
$\mathsf{Out}$ on the encrypted prompt and the $n$ encrypted final
messages therefore gives an encryption of $\mathcal F(u_j,\btheta)$.
On failure, the connector sends $\bot$.

If all parties are honest, completeness and a union bound over all
checks imply that all $m$ executions succeed except with negligible
probability. 

\qed

In the hybrids below, whenever a corrupted reply passes verification,
we also check it against the party's registered witness and set the
failure flag if it is inconsistent. In execution~$j$, we set the user's
output to $\bot$ if the flag is set in that hybrid, and to
$\mathcal F(u_j,\btheta)$ otherwise. We then apply the polynomial-size
input selector $\InputSelector$ to the resulting history of prompts
and outputs to obtain the next prompt. By adaptive known-witness soundness, except with negligible probability
every reply accepted in the real experiment passes the additional check.
By \Cref{lemma:correctness}, the outputs computed above agree with the
user's actual outputs in all executions except with negligible probability. 

\paragraph{Collusion-freeness.}
For each $c\in C$, we define a local simulator $\Sim_c[\mathcal A_c]$.
Letting $S_C=(\Sim_c[\mathcal A_c])_{c\in C}$, we show that
\begin{equation}\label{eqn:real-ideal}
\mathsf{IDEAL}^{[m]}_{\mathcal F,S_C,H}(1^\secp,\InputSelector,\btheta)
 \approx_c
\mathsf{REAL}^{[m]}_{\Pi,\calA_C,H}(1^\secp,\InputSelector,\btheta).
\end{equation}
Write $\pk=\pk_U$. Recall that $\mathcal D_q(\pk,x)$ is the
distribution of a fresh encryption of $x$ rerandomized $q$ times
using fresh independent coins.

\paragraph{The local simulator $\Sim_c[\mathcal A_c]$.}
Initialize $\mathcal A_c$ once on
$\mathsf{inp}_c=(\hk,\crs,\pk_U,\theta_c,s_c,r_c)$ with its private
coins as in the real experiment. Retain its state across executions.
In each execution $j$, the simulator proceeds as follows.
\begin{enumerate}
\item Set $b_c=0$. Sample the initial ciphertext from
$\mathcal D_1(\pk,0^{|u_j|})$ and deliver it to $\mathcal A_c$.
All message lengths are given by the public schedule.

\item In each round $t\in[T]$, send $\mathcal A_c$ a fresh uniform
mask $k_{c,t}$. If $b_c=0$, check its reply using the ciphertexts
delivered to it so far and the mask $k_{c,t}$, as in~\eqref{eq:yit}.
Set $b_c=1$ if the reply is missing or malformed, its proof fails
verification, or its statement is inconsistent with the registered
witness $(\theta_c,s_c,r_c)$.

If $t<T$, deliver an independent sample from
$\mathcal D_{2t+1}(\pk,0^\ell)$ for each scheduled incoming message
of length $\ell$. Continue all scheduled deliveries even if $b_c=1$.

\item Submit $\theta_c$ if $b_c=0$ and $\bot$ otherwise. After the
last execution, output the accumulated view of $\mathcal A_c$.
\end{enumerate}

\paragraph{Proof of~\Cref{eqn:real-ideal}.}
Starting from the modified real experiment above, replace the
ciphertexts delivered by the connector to the computing parties one
at a time, working backwards through executions $j=m,\ldots,1$.
In execution~$j$, replace the ciphertexts delivered in rounds $T-1,\ldots,1$
and then the ciphertext encrypting the initial prompt. Whenever we replace a ciphertext delivered to $P_i$, the
connector sends the new dummy ciphertext to $P_i$ and stores it for use in
all subsequent checks of $P_i$'s replies.

Fix a ciphertext of an $\ell$-bit message at level $q$. If the
connector's failure flag is set, the ciphertext is  already distributed from the dummy distribution
$\mathcal D_q(\pk,0^\ell)$, and hence indistinguishability holds trivially. Otherwise the connector rerandomizes a
ciphertext whose prescribed plaintext $x$ is known to the reduction (since the reduction knows $u_j$ and $\btheta$).
By multi-hop rerandomization (\Cref{def:multi-hop-fhe}), we may
first replace the delivery by a fresh sample from $\mathcal D_q(\pk,x)$
with negligible statistical change, jointly with the preceding history.
By semantic security of the fresh encryption underlying this sample,
we may then replace it by a sample from $\mathcal D_q(\pk,0^\ell)$.
Indeed, given a challenge encryption of either $x$ or $0^\ell$,
the reduction rerandomizes it $q$ times and uses the result for
this delivery. The reduction can run the remaining checks on the stored ciphertexts and compute each execution's output from its prompt,
$\btheta$, and the failure flag, as above. It can therefore apply
$\InputSelector$ and continue without decryption.  

For each $c\in C$, in the last hybrid and in $\Sim_c[\mathcal A_c]$, the party $P_c$ receives the
independent dummy ciphertexts and fresh masks. We may therefore use the same samples for $P_c$ in both experiments, keeping the samples independent across parties. With the same initial
state and private coins, $\mathcal A_c$ then sends the same replies in both experiments.
Until the first failure, the connector and the local simulators
apply the same checks to the same corrupted replies. By adaptive
completeness, honest replies pass verification except with
negligible probability, even on dummy histories. Thus the connector
sets its failure flag exactly when some local simulator submits
$\bot$, except with negligible probability.
The trusted party therefore gives the
same output as the last hybrid, and $\InputSelector$ chooses the same
next prompt. This proves~\Cref{eqn:real-ideal} over all $m$ executions.

\paragraph{The connector simulator $\Sim_{\connector}$.}
Fix $C\subseteq[n]$ and let $H=[n]\setminus C$.

The simulator $\Sim_{\connector}$ receives $(m,\hk,\crs,\pk_U,C,(\val_c)_{c\in C})$, where $m=m(\secp)$ is the number of rounds, 
and oracle access to the stateful corrupted parties
$(\mathcal O_c)_{c\in C}$, as in \Cref{def:multi-agent-mpc}. Denote by
$\pk=\pk_U$. It does the following:

\begin{enumerate}
    \item For every $h\in H$, do the following:
    \begin{enumerate}
        \item Set
$\widetilde{\theta}_h=0^{|\theta_h|}$.
\item Independently sample
    $(\widetilde{s}_h,\widetilde{r}_h)$ according to
    the distribution of the tapes in input registration.
    \item  set
   $\widetilde{\val}_h
        =
        \Hash\bigl(
            \hk,
            (\widetilde{\theta}_h,\widetilde{s}_h);
            \widetilde{r}_h
        \bigr)$.

    Here $|\theta_h|$ is the public padded input length
    of $P_h$. Use $\widetilde{\val}_h$ as the registered
    value of each honest party and retain the supplied
    $\val_c$ for each corrupted party.
\end{enumerate}

\item For each execution $j$, reset the connector's failure flag to $0$,
clear its encrypted histories, and emulate the user sending
$\ct_0\gets\FHE.\Enc(\pk,0^{|u_j|})$, suppressing the level $0$.
The length $|u_j|$ is specified by the public schedule. Carry out
the initial rerandomizations exactly as in the protocol.

    In this execution, emulate the connector and every honest party
    according to the protocol, using the dummy
    registered information
    \[
        (\hk,\crs,\pk_U,
         \widetilde{\theta}_h,
         \widetilde{s}_h,
         \widetilde{r}_h)
    \]
    for each $h\in H$. In particular, each emulated
    honest party performs the prescribed homomorphic
    evaluations and generates its proofs using the
    honest prover $\mathsf{P}_h$ with the registered information \((\hk,\crs,\pk_U,
         \widetilde{\theta}_h,
         \widetilde{s}_h,
         \widetilde{r}_h)\).

    For each corrupted party, deliver the messages
    prescribed by the emulated connector to
    $\mathcal O_c$ and pass its replies unchanged
    to the emulated connector. Maintain a single
    stateful interaction with each oracle, without
    resets or access to its internal state.

This emulation continues across all $m$ executions. In particular,
sample and record the connector's masks, keep its copies of the
encrypted histories, verify using \Cref{eq:yit}, and record every
scheduled reply, including those received after a failure. 
On success, homomorphically evaluate $\mathsf{Out}$ on
$X_{\mathsf{out}}$ using $\pk_U$ and fresh randomness, and record
the resulting ciphertext as the message sent to the user. On abort, record $\bot$. Let $b_j$ be the final flag of execution $j$.

\item Return the accumulated view $\widetilde{\mathsf{View}}_{\connector}$
and the bits $(b_j)_{j\in[m]}$. The view includes the connector's
initial information, its random tape, and all messages sent and
received.

\end{enumerate}

The experiment computes $\widetilde{\mathbf{Out}}$ sequentially.
Given the preceding prompts and outputs, let
$u_j=\InputSelector((u_k,\widetilde{\mathsf{Out}}_k)_{k<j})$.
Set $\widetilde{\mathsf{Out}}_j=\mathcal F(u_j,\btheta)$ if $b_j=0$
and $\widetilde{\mathsf{Out}}_j=\bot$ otherwise. The experiment computes these outputs without giving the simulator
the selector or the private inputs. We next prove  that
\[
 (\View_{\connector}^{\mathsf{real}},\mathbf{Out}^{\mathsf{real}})
 \approx_c (\widetilde{\mathsf{View}}_{\connector},
             \widetilde{\mathbf{Out}}).
\]
We prove this my applying the following transformations to both experiments, until we are left with identical experiments. In each of the following steps, the outputs are computed from the original inputs and the current
experiment's failure bits. This may change the output distribution only by a negligible factor, since by \Cref{lemma:correctness}, except with negligible probability,
the user's output in every execution~$j$ is
$\mathcal F(u_j,\btheta)$ if the failure flag is zero and $\bot$
otherwise.

\paragraph{Step~1.}
For every corrupted party $P_c$, let
\[
    w_c=(\theta_c,s_c,r_c)
\]
be its registered witness.
In each of the two experiments, whenever the failure flag is zero
and a reply from a corrupted party $P_c$ passes the connector's
verification, also check that $R(y_{c,t},w_c)=1$, where $w_c$ is
$P_c$'s registered witness. If this additional check fails, set
the failure flag to one.

By adaptive known-witness soundness
(\Cref{def:committed-witness-snarg}) and a union bound,
this changes either experiment only negligibly.
Indeed, the reduction generates the registrations and
knows $w_c$, so an accepted inconsistent reply yields
$(y_{c,t},w_c,\pi_{c,t})$ violating known-witness soundness.
By completeness we may also treat honest replies as
accepted.  We retain this convention in the
later hybrids, where simulated honest proofs may be produced for
statements that no longer have the original witness.

\paragraph{Step~2.}\label{step:sim}
In each experiment, generate
\[
    (\crs,\mathsf{td})
    \gets \mathsf{SimGen}(1^\secp)
\]
in place of the honestly generated $\crs$, and generate
each honest proof as
\[
    \pi_{h,t}
    \gets
    \mathsf{SimP}
    (\crs,\mathsf{td},\hk,y_{h,t},\val_h).
\]
The entire experiment, including the corrupted parties'
initialization, uses the resulting $\crs$.

At this stage, every honest proof query in either
experiment has a valid registered witness, even after
a failure. Thus, adaptive zero knowledge
(\Cref{def:zk-snarg}) preserves the joint
distribution up to computational indistinguishability.
We use $\mathsf{SimP}$ in all subsequent hybrids.

Note that simulated proofs are never given to the parties from whom we are leveraging soundness of the proof system, so stronger notions of simulation soundness are not required.

\paragraph{Step~3.}
For each honest party $P_h$, replace its registered
commitment in both experiments by
\[
    \val_h
    =
    \Hash\bigl(\hk,0^{|(\theta_h,s_h)|};r'_h\bigr),
    \qquad
    r'_h\gets\{0,1\}^\secp.
\]
The dummy inputs and tapes on the simulated side have the same public
lengths. The private inputs and evaluation tapes used
in the homomorphic computations remain unchanged.

After Step~2, the original opening randomness is used
only in the commitments and is absent from the
connector's view. Therefore, statistical hiding
(Assumption~\ref{assumption:hash}), applied jointly with
the retained private inputs and evaluation tapes,
justifies this replacement.

At this point the simulated honest proofs do not use the registered
inputs and randomness, and the honest commitments are independent of them. We may
therefore sample each honest round random tape $s_{h,j,t}$ when it is
first used. Its blocks are independent.\footnote{ If $s_h$ is a seed for a PRF then after Steps~2 and~3 the experiment uses $s_h$ only to evaluate
the PRF. By PRF security, we may replace each honest party's PRF
by a random function, one party at a time, with only a negligible
change in distinguishing advantage.}

\paragraph{Step~4.}
Let $\mathsf{Sim}$ be the circuit-privacy simulator for the $\FHE$ scheme
from \Cref{def:multi-hop-fhe}. Take the honest evaluations in reverse
chronological order over all executions. Within a round, take the
honest parties in any fixed order and replace the ciphertexts in each
outgoing tuple one at a time. For a message of public length $\ell$,
replace its ciphertext by a fresh sample from
$\mathsf{Sim}(\pk,0^\ell,2t-1)$. 

Fix one of the ciphertexts sent by $P_h$ in round~$t$.
Let $m'$ be the message it encrypts, and let $q=2t-1$ be the
level of the input ciphertext tuple $X_{h,t}$. 
The reduction computes $m'$ by evaluating $P_h$'s next-message
circuit on the plaintexts underlying $X_{h,t}$, using $\theta_h$
on the real side and $\widetilde{\theta}_h$ on the simulated side.
It knows these plaintexts from the preceding rounds, including the
zeros in any dummy deliveries.
By Step~3, this ciphertext uses
an independent uniform tape block, so its evaluation coins are uniform
even given the connector's mask. Circuit privacy therefore lets us
replace the ciphertext by $\mathsf{Sim}(\pk,m',q)$ with negligible
statistical change.

Let $Z$ contain the preceding history needed for the continuation,
including the connector's random tape. This history and $m'$ can be
generated without decryption. For an independent
$\ct_x\gets\mathcal D_q(\pk,x)$, circuit privacy for the identity
circuit and semantic security give
\[
\begin{aligned}
 (\pk,Z,\mathsf{Sim}(\pk,m',q))
 &\approx_s (\pk,Z,\FHE.\Eval(\pk,\mathsf{Id},\ct_{m'}))\\
 &\approx_c (\pk,Z,\FHE.\Eval(\pk,\mathsf{Id},\ct_{0^\ell}))\\
 &\approx_s (\pk,Z,\mathsf{Sim}(\pk,0^\ell,q)).
\end{aligned}
\]
The middle comparison uses the fresh encryption underlying $\ct_x$.
All later honest evaluated messages have already been replaced.
Further checks use the stored ciphertexts, masks, and registered
witnesses, and further proofs use $\mathsf{SimP}$. The connector
can perform its output step on the ciphertexts it holds. The
experiment can compute the next prompt from the failure bits so far.
This gives efficient postprocessing in each hybrid.

\paragraph{Step~5.}

One execution at a time, replace the user's prompt ciphertext by
a fresh encryption of~$0^{|u_j|}$. On the simulated side the prompt
already has this distribution. The connector performs the prescribed
rerandomizations on the given ciphertext. Semantic security applies
since honest evaluations and proofs have already been replaced and
the experiment computes subsequent prompts and outputs without
decryption.

The two final experiments now have the same distribution, as desired.

\paragraph{The user simulator $\Sim_U$.}
We prove security against an honest-but-curious user
with abort leakage. The simulator $\Sim_U$ receives the key pair $(\pk,\sk)=(\pk_U,\sk_U)$ and the
sequences $\mathbf u^{\mathsf{real}},\mathbf{Out}^{\mathsf{real}}$
from \Cref{def:multi-agent-mpc}. 
For each $j$, let $u=u_j$ and
$y=\mathsf{Out}^{\mathsf{real}}_j$. For each invocation, do the following.

\begin{enumerate}

    \item Sample
    \[
        (\ct_0,0)
        \gets
        \FHE.\Enc(\pk,u)
    \]
    using fresh randomness. Record this randomness
    as the user's private random tape, and record
    $\ct_0$ as its message to the connector.

\item If $y=\bot$, record $\bot$ as the message received from the
connector. Otherwise sample
\[
 (\ct_{\mathsf{out}},2T+2)\gets\mathsf{Sim}(\pk,y,2T+1),
\]
where $\mathsf{Sim}$ is the circuit-privacy simulator of
\Cref{def:multi-hop-fhe}, and record $\ct_{\mathsf{out}}$ as the received message. Emulate $\mathsf{Decode}$ on this
message and the supplied secret key.

\end{enumerate}
Return the user's accumulated view. 

Let
$Z=((\mathsf{inp}_i)_{i\in[n]},\pk_U,\sk_U,
\mathbf u^{\mathsf{real}},\mathbf{Out}^{\mathsf{real}})$.
We prove that
\[
 (Z,\View_U^{\mathsf{real}})\approx_s
 \bigl(Z,\Sim_U(\pk_U,\sk_U,
                 \mathbf u^{\mathsf{real}},\mathbf{Out}^{\mathsf{real}})\bigr).
\]
Start from the real experiment, and in chronological order, make the
following statistical replacements in each execution.

For every $i\in[n]$, one at a time, replace the
connector's initial rerandomized ciphertext by
an independently sampled
\[
    (\ct_{i,0},1)
    \gets
    \mathcal D_1(\pk,u).
\]
Use this sample both in the delivery to $P_i$
and in the connector's stored copy.
By multi-hop rerandomization, each replacement
has negligible statistical effect, jointly with
the user's key pair, its original ciphertext
$\ct_0$ and encryption randomness, and all
registered information.

All later messages and internal checks can
now be generated independently of the user's original encryption coins given its prompt.
If the failure flag is zero, the consistency
checks ensure that all accepted replies are
prescribed evaluations. The connector's final
evaluation therefore has plaintext output
$\mathcal F(u,\btheta)$.
Since this evaluation uses fresh randomness,
multi-hop circuit privacy allows us to replace
it by
\[
    (\ct_{\mathsf{out}},2T+2)
    \gets
    \mathsf{Sim}
    (\pk,\mathcal F(u,\btheta),2T+1),
\]
with negligible statistical change, jointly
with the user's secret key, its initialization
randomness and message, the registered information,
and the preceding history, including the failure
flag. If the failure flag is one, retain the
final message $\bot$.

In the last hybrid, the parties' ciphertexts can be generated from
the prompt independently of the user's encryption coins. Moreover,
$\InputSelector$ uses only the preceding prompts and outputs. We can
therefore generate all prompts and outputs first, and then generate
the user's view from its key pair and those values, exactly as
$\Sim_U$ does, up to negligible decryption error. The replacements
change the joint distribution of $Z$ and the user's view by negligible
statistical distance. Hence using the real keys, prompts, and outputs
as inputs to $\Sim_U$ gives the claimed bound.\\

It remains to prove the guarantee in Item~3 of
\Cref{def:multi-agent-mpc} for a participant that encodes the inputs
in executions $I\subseteq[m]$ and decodes the outputs in executions
$J\subseteq[m]$.  To this end, note that the simulator needs
only $u_j$ to generate the input encoding and its coins, and only
the key pair and the output to generate the received message and its
decoding view. Given the key pair, it can thus simulate the input
encodings for $j\in I$ and the decoding views for $j\in J$, even
when $I$ and $J$ overlap.

\end{proof}

\subsection{Securing Protocols with Intermediate Inputs}
\label{sec:pausing-compiled-protocol}
In this section we consider multi-agent protocols in which inputs
arrive over the course of an execution. The user supplies its prompt
$u$ at the beginning, and an external input holder supplies an
additional input $a_t$ at each publicly scheduled pause $t\in[T]$.
The parties then resume the computation using $a_t$ and their
histories so far.

For the sake of simplicity, in what follows we define a multi-agent protocol with intermediate inputs for a single execution, writing $u$ for the user's prompt
and $a_t$ for the intermediate input supplied at pause $t$.
\begin{definition}[Multi-agent protocols with intermediate inputs]
\label{def:protocol-intermediate-inputs}
A multi-agent protocol $\mathcal F$ with intermediate inputs is a
protocol as in \Cref{def:multi-agent-protocol} with an external input
holder and $T$ publicly scheduled pauses dividing each execution into
$T+1$ phases. In the beginning of the protocol the user sends its prompt $u$ to
the parties. After phase $t\in[T]$, the external input holder receives
$a_{t}$ and sends it to the parties before phase $t+1$ begins.
Each party $P_i$'s messages may depend on its private input $\theta_i$,
the prompt $u$, the intermediate inputs received so far, and its
received-message history. After phase $T+1$, the user computes
$\mathcal F(\btheta,u,a_{1},\ldots,a_{T})$ from the parties'
final messages.

\end{definition}

\paragraph{Connector-mediated protocols.}
In a connector-mediated protocol $\Pi$ with intermediate inputs, the
user encodes its prompt and decodes the connector's final message, as
in \Cref{remark:encoding}. At pause~$t$, the external
input holder sends $\mathsf{Encode}(\pk_U,a_{t})$ to the connector.

\begin{definition}[Security with intermediate inputs]
\label{def:security-intermediate-inputs}
Let $\mathcal F$ be as in \Cref{def:protocol-intermediate-inputs},
and let $\Pi$ be a connector-mediated protocol with intermediate
inputs. Assume that the external input holder is honest-but-curious.
Consider $m$ sequential executions with the same setup, registration,
and user key pair, where $m$ is polynomially bounded. In execution
$j$, the input selector $\InputSelector$ chooses the prompt $u_j$
from the preceding prompts and outputs, and $a_{j,t}$ denotes the
intermediate input supplied at pause $t$.

We say that $\Pi$ \emph{securely realizes} $\mathcal F$ if it satisfies
\Cref{def:multi-agent-mpc} with the modifications below, where the simulators are universal, in the sense that the same simulators must work for every
polynomial-size input selector $\InputSelector$ and every sequence
$(a_{j,t})_{j\in[m],\,t\in[T]}$ fixed before setup independently
of the cryptographic randomness.
\begin{itemize}
    \item For collusion-freeness and security against a semi-honest connector, the simulators run phase by phase, interacting with the same stateful adversaries through the prescribed message interface.
At the end of
phase $t\in[T+1]$ of execution $j$, each local simulator $\Sim_c$ for collusion-freeness
submits $b_{c,j,t}\in\{1,\bot\}$ to the ideal functionality. The
connector simulator $\Sim_\Phi$ (for security against semi-honest connector) submits the vector
$(b_{c,j,t})_{c\in C}$. These decisions are submitted before
$a_{j,t}$ is supplied if $t\le T$, and before the user's output is
delivered if $t=T+1$. 
An initial submission of $\bot$ by a local simulator counts as $b_{c,j,1}=\bot$.
 
Let $R_j$ be the first phase in which the real connector detects a
failure in execution $j$. In each simulated experiment, let
\[
  \widetilde R_j
  = \min\{t\in[T+1] : b_{c,j,t}=\bot \text{ for some } c\in C\}.
\]
In either experiment the value is $\infty$ if no phase fails.
The simulated experiment delivers
$\mathcal F(\btheta,u_j,a_{j,1},\ldots,a_{j,T})$ to the user if
$\widetilde R_j=\infty$, and $\bot$ otherwise. All phases run on
the public schedule, and the computing parties receive no abort
notification. As in \Cref{def:multi-agent-mpc}, each execution starts
with a fresh failure flag that is set to zero.

For both collusion-freeness and connector security, require the
computational indistinguishability comparison of
\Cref{def:multi-agent-mpc} with $(R_j)_{j\in[m]}$ appended to the
real distribution and $(\widetilde R_j)_{j\in[m]}$ appended to the
corresponding simulated distribution.

\item For user and input-holder privacy, write $x_{j,0}=u_j$ and
$x_{j,t}=a_{j,t}$ for $t\in[T]$. Apply the statistical privacy
requirement of \Cref{def:multi-agent-mpc} to any publicly specified
set of encoding invocations $I\subseteq[m]\times\{0,\ldots,T\}$ and
decoding invocations $J\subseteq[m]$. Given the key pair and $I,J$,
the simulator receives only $(x_{j,t})_{(j,t)\in I}$ and
$(\mathsf{Out}^{\mathrm{real}}_j)_{j\in J}$. The comparison holds
jointly with the real registered information, key pair, inputs,
outputs, and $(R_j)_{j\in[m]}$.
\end{itemize}
\end{definition}

\paragraph{The compiler.} We compile $\mathcal F$ into a protocol $\Pi$ by running the compiled protocol defined in \Cref{sec:protocol} across all phases, with the following addition.
At the $t$-th pause, the external input holder sends the connector
an encoding $\mathsf{Encode}(\pk_U,a_t)$, sampled using $\FHE.\Enc(\pk_U,a_t)$.
If the failure flag is zero, the connector independently rerandomizes this
encoding for each $P_i$. If the flag is set, it instead samples an independent
ciphertext from $\mathcal{D}_1(\pk, 0^{|a_t|})$ for each $P_i$. In either
case, it sends each party its ciphertext and keeps a copy.
In each subsequent round, $P_i$ includes this
ciphertext in the input tuple for its next-message circuit, and the
connector uses the same tuple to verify $P_i$'s proof while the flag is zero. The hop and depth bounds cover
all communication rounds across the $T$ pauses.

\begin{theorem}[Intermediate inputs]
\label{lem:pausing-compiled-protocol}
Under the assumptions of \Cref{thm:FHE-security}, the compiler above
securely realizes every multi-agent protocol $\mathcal F$ with
polynomially many publicly scheduled pauses in the sense of
\Cref{def:security-intermediate-inputs}. This holds for polynomially
many sequential executions with the same setup, registration, and
user key pair. If all parties are honest, then except with negligible
probability, every execution $j\in[m]$ succeeds and the user receives
$\mathcal F(\btheta,u_j,a_{j,1},\ldots,a_{j,T})$ in that execution.
\end{theorem}

\begin{proof}
Since each new input is added to the encrypted history just as the
initial prompt is, correctness follows by the same induction as in
\Cref{lemma:correctness}.

The security proof follows from that of \Cref{thm:FHE-security}, with
the following modifications. In both the collusion-freeness and the
connector-security hybrids, we record, for each execution $j$, the
first phase in which the connector's failure flag is set. We record
$\infty$ if the flag is never set in that execution.

For collusion-freeness, we include the ciphertexts delivered at the
pauses in the reverse chronological order of replacements. While the
failure flag is~$0$, the same argument as for the initial prompt
allows us to replace each party's ciphertext for $a_t$ by an
independent sample from $\mathcal{D}_1(\pk,0^{|a_t|})$. Once the flag
is set to~$1$, the compiler already samples each such ciphertext independently
from this distribution.
At the start of each execution, each local simulator $\Sim_c$ submits
its registered input~$\theta_c$. At the end of each phase, before the
next intermediate input or the final output is supplied, $\Sim_c$
submits $\bot$ if its local failure flag is set, and $1$ otherwise.
In the final hybrid, up to the first failure, the connector and each
$\Sim_c$ apply the same checks to the same replies from $P_c$.
Except with negligible probability, all honest replies pass.
Consequently, in each execution the first phase in which the connector
sets its failure flag is also the first phase in which some local
simulator submits $\bot$.

For connector security, apply Step~5 also to the input holder's encoding of
each $a_t$, replacing it by a fresh encryption of $0^{|a_t|}$. At the end of
phase~$t$, $\mathsf{Sim}_{\Phi}$ submits $b_{c,j,t} = \bot$ for each $P_c$
whose reply failed a check in that phase, and $1$ for every other $P_c$.
A missing or malformed reply counts as a failed check. 
Since honest replies pass except with negligible probability,
the first phase in which the emulated connector sets its failure
flag agrees with the first phase in which $\Sim_\Phi$ reports
an abort, with both values equal to $\infty$ if all phases succeed.
Thus the connector hybrids preserve the joint comparison.

For user and input-holder privacy, apply the statistical
rerandomization argument for the prompt to each intermediate input.
After these replacements, the checks determining $(R_j)_{j\in[m]}$
can be generated independently of the holders' encoding coins given
the inputs. The user proof therefore applies jointly with
$(R_j)_{j\in[m]}$, and projecting onto the invocations in $I$ and
$J$ gives the stated guarantee.

\end{proof}

\begin{remark}[Outputs at the pauses]
\label{cor:intermediate-outputs}
The compiler of \Cref{lem:pausing-compiled-protocol} can also deliver
an intermediate output $q_{j,t}$ at pause~$t$ of execution~$j$.
It treats $q_{j,t}$ as the output of the computation up
to that pause and sends its encoding to a designated honest-but-curious recipient who holds the user's key pair $(\pk_U,\sk_U)$. The recipient uses $\sk_U$ to recover $q_{j,t}$ before the computation resumes on the next intermediate input $a_{j,t}$.
The privacy guarantee of \Cref{def:security-intermediate-inputs} extends to these outputs by including the pauses among the recipient's decoding invocations.

In \Cref{sec:actions}, the recipient is the actor, who submits the
query it decodes to the environment and supplies the answer as
$a_{j,t}$. Once a failure occurs, the actor receives an encoding
of $\mathsf{idle}$ at every remaining pause, and the user receives
$\bot$ at the end of that execution and every later execution.
\end{remark}

%% file: protocol-with-actions-new.tex
\section{Securing Protocols with Actions}
\label{sec:actions}
\newcommand{\calF}{\mathcal{F}}
\newcommand{\calFc}{\Pi^\connector}
\newcommand{\Fact}{\Pi^{\connector,\actor}}

In \Cref{sec:pausing-compiled-protocol}, we showed how to securely
execute a multi-agent protocol in which intermediate inputs arrive
at publicly scheduled pauses. We now use this compiler to obtain a
secure protocol with actions. 

Let $\calF$ be a protocol with actions that makes $T$ publicly
scheduled queries to an external environment (see \Cref{sec:collusion-free-actions}). We compile its $T+1$ phases as one computation
with intermediate inputs. At the end of phase $t\in[T]$,
we treat the query~$q_t$ as the output of the computation so far
and deliver it to the \emph{actor} $\actor$, which is the honest-but-curious
participant who interacts with the environment on the parties'
behalf. The actor submits $q_t$ to the environment and supplies
its answer $a_t$ as the intermediate input to phase~$t+1$.
The parties then continue from their histories (prior transcript and maintained state). After phase~$T+1$,
the user receives the final output.

The main difference from the setting of
\Cref{sec:pausing-compiled-protocol} is that, at each pause, the
user and each party also receive their own observations from the
environment. Only $a_t$ enters the prescribed computation, but a
corrupted party may use its observations when choosing its subsequent
replies. Intuitively, these additional observations do not harm security because,
once the inputs, the environment, and its initial state are fixed,
the observations in the prescribed execution without failures are
also fixed independently of the cryptographic randomness, and thus the reduction
can hardwire the observations. The only way a corrupted party can affect these
observations is by causing a failure, in which case the 
query from the first failure onward is $\mathsf{idle}$.  However, the timing of the first failure is already accounted for
in the security guarantee of \Cref{sec:pausing-compiled-protocol}.

\subsection{Protocol description}
\label{sec:protocol-actions}

In what follows we describe the protocol obtained by compiling
$\calF$ with connector $\connector$ and actor $\actor$.  We denote this protocol by $\Fact$.

\paragraph{Inputs.}
The user holds the prompt $u$, the parties hold $\btheta$, and the
environment starts in state $e_0$.

\paragraph{Setup and input registration.}
Before the first execution, run the setup and registration procedures of
\Cref{sec:secure-protocol-no-actions}. All phases of all
executions use the same public parameters, registration values, and
user key pair.
Specifically:
    \begin{itemize}
        \item Setup: \((\hk,\crs) \gets
        \mathsf{Setup}(1^\kappa)\).
       
        \item User registration: 
        The user runs the user key-registration procedure, generating a
        public and secret key pair \((\pk_U,\sk_U)\), and registers its
        public key \(\pk_U\).
        
        \item Party registration: For each party \(P_i\) with private input
        \(\theta_i\), registration performs
\[
(s_i,r_i,\val_i)\gets
\mathsf{Register}(\hk,\crs,\theta_i),
\qquad
\val_i=\Hash(\hk,(\theta_i,s_i);r_i).
\]
The blocks of $s_i$ are indexed by execution $j$ and communication
round $r$, counting rounds across all $T+1$ phases of an execution.    \end{itemize}
    Each party $P_i$  is initialized with input \[\mathsf{inp}_i=(\hk,\crs,\pk_U,\theta_i,s_i,r_i),\]
    where $\pk_U$ is the registered public key.
    The connector $\Phi$ is initialized with input \[\mathsf{inp}_\Phi=(\hk,\crs,\pk_U,\val_1,\ldots,\val_n),\]   the user $U$ is initialized with its key pair $(\pk_U,\sk_U)$ and its input $u$, and the {\em actor} $\actor$ is initialized with the user's key pair, $(\pk_U,\sk_U)$.  The connector initializes its private failure flag to zero before the first execution.

\paragraph{Execution.}
In execution $j$, the user supplies its prompt $u_j$. 
The parties run the compiler of \Cref{lem:pausing-compiled-protocol} with intermediate inputs $a_1,\ldots,a_T$. At pause~$t$, use \Cref{cor:intermediate-outputs} to deliver the query computed so far to the actor $\actor$. The user receives the final output. The connector keeps the failure flag across all $m$ executions. Namely:

\begin{enumerate}
\item \textbf{At pause $t\in[T]$.}\label{item:action}
Let $q_t$ be the query the actor decodes at this pause. By
\Cref{cor:intermediate-outputs}, this is the prescribed query if
the failure flag is zero, and $\mathsf{idle}$ otherwise. The actor submits
$q_t$ to the environment.
The environment computes
\[
 (e_t,a_t,o_{U,t},o_{1,t},\ldots,o_{n,t})
 \gets \mathcal E(e_{t-1},q_t),
\]
returns $a_t$ to the actor, and delivers each observation to its
designated recipient. The actor supplies $a_t$ as
the next intermediate input, and the parties resume from their
histories. They do so also after an idle query. Only the answer
enters the prescribed continuation.

\item \textbf{Final output.}
After phase $T+1$, the user receives the prescribed
output if no failure has occurred, and $\bot$ otherwise. The next
execution starts with its own prompt and fresh message histories.
Once a failure has occurred, every remaining query is
$\mathsf{idle}$ and every remaining user output is $\bot$.
All phases run on the public schedule.
\end{enumerate}

\subsection{Analysis}
\label{sec:compiled-actions-analysis}

\begin{theorem}[Security of the protocol with actions]
\label{thm:black-box-actions}
Let $\calF$ be a polynomial-time multi-agent protocol with actions
that makes polynomially many publicly scheduled queries to the
environment in each execution. Under the assumptions of
\Cref{thm:FHE-security}, the protocol $\Fact$, defined in 
\Cref{sec:protocol-actions}, securely realizes $\calF$ according to
\Cref{def:collusion-free-actions} for polynomially many sequential
executions with the same setup, registration, and user key pair.
\end{theorem}

\begin{proof}
For the sake of clarity, in what follows we prove \Cref{thm:black-box-actions}
for a single execution. At the end of this section, we explain
why the same argument applies to multiple executions
with a single setup and registration.
Fix the registered inputs
$\btheta$, the environment $\mathcal E$, and its initial state $e_0$.
Let
\begin{equation}\label{eq:T}
  \mathcal T =
  \Bigl(\bigl(q_t,a_t,o_{U,t},(o_{i,t})_{i\in[n]}\bigr)_{t\in[T]},y\Bigr)
\end{equation}
be the interaction with the environment and the user's output in the
prescribed execution without failures. This transcript has polynomial length and is fixed before setup.\footnote{Recall that we assume that the randomness of $\mathcal E$ is
included in $e_0$.}  A reduction can therefore hardwire $\mathcal T$ (as nonuniform advice)
even if computing a transition of $\mathcal E$ takes unbounded time.

\paragraph{Correctness.}
Note that if all the parties are honest then the real execution is statistically close to the hybrid execution that uses the answers and observations
in $\mathcal T$, until the failure flag is set to~$1$, after which it sends empty answers and observations. Correctness of the
hybrid execution follows from \Cref{lem:pausing-compiled-protocol} and  \Cref{cor:intermediate-outputs}.
If all parties are honest, \Cref{lem:pausing-compiled-protocol} also implies that all phases succeed except with negligible probability.

\paragraph{Collusion-freeness.}
Consider the hybrid execution from the correctness proof, and give
it the same random coins as the real execution. As long as the two
executions agree, they reach the same failure decision. If the flag
is still zero, the consistency argument of \Cref{lemma:correctness}
implies that the actor decodes the prescribed query except with
negligible probability, even when some parties are corrupted. If
the flag is set, the actor submits $\mathsf{idle}$. Thus, except
with negligible probability, the real environment supplies the same
answers and observations as the hybrid at every pause. It therefore
suffices to prove collusion-freeness for the hybrid execution.

To apply
\Cref{lem:pausing-compiled-protocol}, fix
$r\in[T+1]\cup\{\infty\}$. For each corrupted party $P_c$,
let $\widehat{\mathcal A}_c$ be the adversary that has $\mathcal T$
and $r$ hardwired and runs $\mathcal A_c$, forwarding all protocol
messages and replies. After each phase $t\in[T]$, it gives $\mathcal A_c$
the observation $o_{c,t}$ from $\mathcal T$ if $t<r$, and $\bot$
otherwise. Likewise, take the intermediate input at pause $t$ to be
$a_t$ from $\mathcal T$ if $t<r$, and $\bot$ otherwise. These
intermediate inputs are fixed before setup. Hence, by
\Cref{lem:pausing-compiled-protocol}, the local simulators
$\widehat{\Sim}_c[\widehat{\mathcal A}_c]$ jointly simulate the
views of these adversaries, together with the first failed phase.

We use $\widehat{\Sim}_c$ to define the simulator $\Sim_c$ for the
protocol with actions. $\Sim_c$ first submits  $\theta_c$  to the ideal functionality.  %
Then $\Sim_c$ runs $\widehat{\Sim}_c$ with $\mathcal A_c$, forwarding
its phase decisions $b_{c,t}$
to the trusted party. After each phase $t\in [T]$, it gives
$\mathcal A_c$ the observation received from the ideal functionality
and resumes $\widehat{\Sim}_c$ with the same stateful $\mathcal A_c$.
It outputs the accumulated view of $\mathcal A_c$. In particular,
$\Sim_c$ uses neither $\mathcal T$ nor $r$.

Suppose for contradiction that a polynomial-size distinguisher $D$
distinguishes the hybrid and ideal executions with non-negligible
advantage $\epsilon$. Since there are $T+2$ possible values for the
first failed phase, there exists $r\in[T+1]\cup\{\infty\}$ such that
the probability that the first failed phase is $r$ and $D$ outputs~$1$
differs by at least $\epsilon/(T+2)$ between the two executions.
Fix this $r$. We construct a distinguisher for the joint real and
simulated distributions for
the adversaries $(\widehat{\mathcal A}_c)_{c\in C}$, that does the following:
\begin{enumerate}
    \item If the recorded
first failed phase differs from $r$, it outputs~$0$.
\item Otherwise, it
extracts the view of each $\mathcal A_c$ from the corresponding
wrapped view, appends the environment transcript and user output
determined by $\mathcal T$ and $r$, and returns the output of $D$ on the resulting
tuple and the honest parties’ registered information.
\end{enumerate} 
It remains to observe that, in each world, the test above has the
same acceptance probability, up to negligible error, as the test
on the corresponding action execution that outputs~$1$ precisely
when the first failed phase is $r$ and $D$ outputs~$1$. To see this,
couple the two executions using the same coins. If a failure occurs
before $r$, it occurs in both executions and both tests output~$0$.
Otherwise, the executions reach phase $r$ with the same histories
and make the same phase decision before receiving the next
observation. If $r$ is the first failed phase, the observations
also agree thereafter, since every remaining observation is empty.
For $r=\infty$, the observations agree throughout any execution
without a failure.

Thus the resulting distinguisher has advantage at least
$\epsilon/(T+2)$ up to negligible error, contradicting
\Cref{lem:pausing-compiled-protocol}.

\paragraph{Security against the connector.}
Let $\widehat{\Sim}_\Phi$ be the connector simulator of
\Cref{lem:pausing-compiled-protocol}. Our simulator $\Sim_\Phi$
runs $\widehat{\Sim}_\Phi$ on its prescribed inputs, with access
to the same stateful corrupted-party oracles throughout.  In
phase $t$, it forwards the decisions $(b_{c,t})_{c\in C}$ returned
by $\widehat{\Sim}_\Phi$ to the trusted party before the query is
issued, or before the final output is delivered if $t=T+1$.
At each pause, the environment gives each oracle its own observation
directly, and the simulation resumes with these same oracles.
To complete the connector's view, $\Sim_\Phi$ applies the output
procedure of \Cref{cor:intermediate-outputs} to each simulated
prefix, using the prescribed $\mathsf{idle}$ output once a failure
has occurred. It records the message sent to the actor and the
coins used to produce it.

Suppose that a polynomial-size distinguisher $D$ distinguishes the
connector's real and simulated views, jointly with the user's output,
with non-negligible advantage $\epsilon$. Then there exists
$r\in[T+1]\cup\{\infty\}$ such that the probability that the first
failed phase is $r$ and $D$ outputs~$1$ differs by at least
$\epsilon/(T+2)$ between the real and ideal action executions.

Fix this $r$ and use the intermediate inputs and adversaries
$(\widehat{\mathcal A}_c)_{c\in C}$ from the collusion-freeness
proof. By \Cref{lem:pausing-compiled-protocol}, the real connector's
view with these adversaries and the view generated by
$\widehat{\Sim}_\Phi$ with access to the same adversaries are
computationally indistinguishable jointly with the user's output
and the first failed phase. This remains true when we include in
each view the messages sent to the actor and the coins used to
generate them, since the output procedure uses only the connector's
prefix view and fresh coins.

Define $D'$ on input $(v,y,s)$, where $v$ is the resulting
connector view, $y$ is the user's output, and $s$ is the recorded
first failed phase. If $s=r$, it outputs $D(v,y)$.
Otherwise, it outputs~$0$.
 
It remains to notice that $D'$ has distinguishing advantage at
least $\epsilon/(T+2)-\negl(\secp)$, contradicting
\Cref{lem:pausing-compiled-protocol}. 
To see this, as in the collusion-freeness proof, run the fixed-$r$ hybrid experiment
and the corresponding action execution with the same random coins.
Then, except with negligible probability, they agree on whether
the first failed phase is $r$.
When they agree, they also agree on the connector's
view and the user's output, since the hardwired answers and
observations agree with the actual ones throughout. This holds in
both the real and the simulated worlds, including when $r=\infty$.

\paragraph{Security against the actor and the user.}
Fix a candidate first failed phase $r\in[T+1]\cup\{\infty\}$ and
consider the fixed-$r$ hybrid experiment from the collusion-freeness proof.
Since its intermediate inputs are fixed before setup, we may apply
the statistical privacy guarantee of \Cref{lem:pausing-compiled-protocol}
separately to the actor and the user, with the outputs at the pauses
covered by \Cref{cor:intermediate-outputs}.

The actor's simulator uses the shared key pair and the actual
query-answer pairs $(q_t,a_t)_{t\in[T]}$ to simulate receiving each
query and supplying its answer. It records these same pairs as the
actor's interaction with the environment. The user's simulator uses
the key pair, prompt, and actual final output to simulate supplying
the prompt and receiving the output. It inserts the user's actual
observations at the corresponding pauses. The same simulators work
for every $r$.

The statistical privacy guarantee holds jointly with the actual
first failed phase $R$. On the event $R=r$, the environment
transcript is determined by $\mathcal T$ and $r$, so we may append
it to both distributions. By the same argument as in the
collusion-freeness proof, these distributions agree, up to negligible
error, with the corresponding real and simulated distributions in
the action experiment restricted to $R=r$. Summing over $r$ proves that, for the actor and the user separately,
the real and simulated views are statistically indistinguishable
jointly with the parties' registered inputs and the real environment
transcript, as required by \Cref{def:collusion-free-actions}.

\end{proof}

\begin{remark}[Multiple executions]
\label{rem:multiple-action-executions}
So far we have proved security for a single execution. Security for
$m$ sequential executions follows by the same argument, since
\Cref{lem:pausing-compiled-protocol} covers all $m$ executions
jointly. Take $\mathcal T$ to be the no-failure transcript across
all $m$ executions. In the proof, fix the first failed phase
$r=(j,t)$ in chronological order, or $r=\infty$ if no phase fails.
Since the failure flag persists across executions, every query from
$r$ onward is $\mathsf{idle}$ and every remaining user output is
$\bot$. The same argument now sums over the $m(T+1)+1$ choices of $r$.
\end{remark}